\documentclass[11pt]{article}
\usepackage[colorlinks=true,linkcolor=blue,citecolor=blue,urlcolor=blue]{hyperref}
\usepackage{multirow}
\usepackage[english]{babel}
\usepackage{nomencl}
\makenomenclature
\usepackage{verbatim,amsmath,amssymb}
\usepackage{epsfig,float,color}
\usepackage{enumitem}
\usepackage[font=small,labelfont=bf]{caption}
\usepackage{subcaption}
\usepackage{geometry}
\usepackage{amsmath}
\usepackage{booktabs}  
\usepackage{titlesec}
\usepackage{natbib}
\usepackage[utf8]{inputenc}
\usepackage[T1]{fontenc}
\usepackage{refcount}  
\usepackage{graphicx}
\usepackage [english]{babel}
\usepackage [autostyle, english = american]{csquotes}
\usepackage{hyperref,url}
\usepackage{setspace}   

\usepackage{tikz}
\usetikzlibrary{arrows.meta,positioning,fit}
\newcommand{\bigA}{%
    \mathop{\vcenter{\hbox{\scalebox{1.5}{\textnormal{A}}}}}\limits}

\DeclareUnicodeCharacter{0301}{\'{e}}
\usepackage[labelfont=bf]{caption}
\usepackage{array}
\usepackage{makecell}
\usepackage{xcolor}

\definecolor{darkblue}{rgb}{0,0,1}
\definecolor{col1}{rgb}{1,0,1}
\definecolor{col2}{rgb}{0,0.5,0}
\definecolor{col3}{rgb}{0.5,0,1}
\definecolor{col4}{rgb}{0.1,.75,0}

\definecolor{col1}{rgb}{1,0,1}
\definecolor{col2}{rgb}{0,.7,0}
\definecolor{col3}{rgb}{0,0,1}
\definecolor{col4}{rgb}{0.9,.6,0}  
\definecolor{col5}{rgb}{0.42,0.45,0.16}

\hypersetup{colorlinks=true, breaklinks=true, linkcolor=darkblue, menucolor=darkblue, citecolor=darkblue, urlcolor=darkblue}

\newcommand{\bitm}{\begin{itemize}}
\newcommand{\eitm}{\end{itemize}}
\newcommand{\bnumr}{\begin{enumerate}}
\newcommand{\enumr}{\end{enumerate}}

\newcommand{\mrT}{\mathrm{T}}

\newcommand {\eqb}[1]{\begin{equation}\begin{array}{#1}}
\newcommand {\eqe}{\end{array}\end{equation}}

\newcommand {\esb}[1]{\begin{equation*}\begin{array}{#1}}
\newcommand {\ese}{\end{array}\end{equation*}}
\newcommand {\ds}{\displaystyle}

\newcommand {\II}{{I\kern-.3em I}}
\newcommand {\III}{{I\kern-.3em I\kern-.3em I}}

\newcommand {\mra}{\mathrm{a}}
\newcommand {\mrb}{\mathrm{b}}
\newcommand {\mrc}{\mathrm{c}}
\newcommand {\mrd}{\mathrm{d}}
\newcommand {\mre}{\mathrm{e}}

\newcommand {\mrg}{\mathrm{g}}

\newcommand {\mrm}{\mathrm{m}}

\newcommand {\mro}{\mathrm{o}}
\newcommand {\mrp}{\mathrm{p}}

\newcommand {\mrs}{\mathrm{s}}

\newcommand {\mf}{\mathbf{f}}

\newcommand {\mk}{\mathbf{k}}

\newcommand {\muu}{\mathbf{u}}

\newcommand {\mx}{\mathbf{x}}

\newcommand {\ba}{\boldsymbol{a}}

\newcommand {\bg}{\boldsymbol{g}}

\newcommand {\bn}{\boldsymbol{n}}

\newcommand {\br}{\boldsymbol{r}}

\newcommand {\bt}{\boldsymbol{t}}
\newcommand {\bu}{\boldsymbol{u}}

\newcommand {\bx}{\boldsymbol{x}}

\newcommand {\mK}{\mathbf{K}}

\newcommand {\mM}{\mathbf{M}}
\newcommand {\mN}{\mathbf{N}}

\newcommand {\mR}{\mathbf{R}}

\newcommand {\mX}{\mathbf{X}}

\newcommand {\bA}{\boldsymbol{A}}

\newcommand {\bE}{\boldsymbol{E}}

\newcommand {\bT}{\boldsymbol{T}}

\newcommand {\bX}{\boldsymbol{X}}

\newcommand {\IR}{{\rm\kern.24em
   \vrule width.02em height1.53ex depth-.05ex
   \kern-.3em R}}
\newcommand {\ic}{{\rm\kern.20em
   \vrule width.02em height1.0ex depth-.05ex
   \kern-.22em c}}
\newcommand {\ia}{{\rm\kern.20em
   \vrule width.02em height1.05ex depth-.0ex
   \kern-.25em a}}
\newcommand {\IC}{{\rm\kern.24em
   \vrule width.02em height1.4ex depth-.05ex
   \kern-.26em C}}
\newcommand {\ID}{{\rm\kern.34em
   \vrule width.02em height1.5ex depth-.05ex
   \kern-.36em D}}
\newcommand {\IS}{{\rm\kern.24em
   \vrule width.02em height1.6ex depth.05ex
   \kern-.26em S}}
\newcommand {\IT}{{\rm\kern.50em
   \vrule width.02em height1.55ex depth-.05ex
   \kern-.52em T}}

\newcommand {\IE}{{\rm\kern.24em
   \vrule width.02em height1.55ex depth-.05ex
   \kern-.33em E}}
\newcommand {\IEa}{{\rm\kern.24em
   \vrule width.02em height1.55ex depth-.05ex
   \kern-.33em E}^{1}_{ijkl}}
\newcommand {\IEb}{{\rm\kern.24em
   \vrule width.02em height1.55ex depth-.05ex
   \kern-.33em E}^{2}_{ijkl}}

\newcommand {\sS}{\mathcal{S}}

\newcommand {\Ass}[2]{\kern 0.9ex \vrule width0.45em height0.2ex depth0ex \kern -2.1ex \bigwedge_{#1}^{#2}}
\newcommand {\ASS}[2]{\kern 1.45ex \vrule width0.5em height0.2ex depth0ex \kern -2.65ex \bigwedge_{#1}^{#2}}

\graphicspath{ {images/} }

\usepackage{hyperref}

\begin{document}

\begin{center}
\Large{\bf{An isogeometric boundary element--finite element coupling for carbon nanotube-based electromechanical switches} }\\

\end{center}

\renewcommand{\thefootnote}{\fnsymbol{footnote}}

\begin{center}
\large{Gourav Yadav$^{\mra,\mrb }$, Roger A.~Sauer$^{\mrb,\mrc,\mrd}$\footnote[1]{Corresponding author, email: roger.sauer@rub.de} and Shakti S.~Gupta$^{\mra}$}\\
\vspace{4mm}

\small{\textit{
$^\mra$Department of Mechanical Engineering, Indian Institute of Technology Kanpur, UP 208016, India \\[1.1mm]
$^\mrb$Institute for Structural Mechanics, Ruhr University Bochum, 44801 Bochum, Germany \\[1.1mm]
$^\mrc$Department of Structural Mechanics, Gda\'{n}sk University of Technology, 80-233 Gda\'{n}sk, Poland \\[1.1mm]
$^\mrd$Department of Mechanical Engineering, Indian Institute of Technology Guwahati, Assam 781039, India
\\
}}
\end{center}

\vspace{1mm}

\renewcommand{\thefootnote}{\arabic{footnote}}

\vspace{-5mm}

\vspace{2mm}

\vspace{-1mm}

\rule{\linewidth}{.15mm}
\textbf{Abstract}
\newline
This work presents a coupled isogeometric boundary element--finite element (BE--FE) framework for the nonlinear electro-elastostatic analysis of carbon nanotube-based nanoelectromechanical switches. These switches exhibit strong coupling between structural deformation, electrostatic loading, and van der Waals (vdW) interactions, making accurate prediction of their switching behavior particularly challenging. The geometrically nonlinear mechanical response of the CNT is described using a Kirchhoff--Love shell formulation, while the electrostatic problem is treated using a boundary element formulation based solely on surface discretization, thereby avoiding volumetric meshing of the surrounding unbounded domain. The main methodological contribution lies in the singularity-aware treatment of the electrostatic boundary integral equation within a fully coupled isogeometric BE--FE formulation employing field-specific approximation spaces. The displacement field is represented using higher-order basis functions, whereas the charge-density approximation is enriched to reproduce its distinct edge-singularity. This physical edge singularity is incorporated through an edge-weighted approximation combined with Chebyshev quadrature, while the numerical kernel singularity is treated using the Duffy transformation. Electrostatic convergence studies demonstrate improved mesh robustness of the singular-basis Duffy collocation formulation, which is subsequently adopted for the coupled electromechanical simulations. The proposed formulation is validated against available molecular dynamics results and is then used to investigate the influence of CNT geometry, boundary conditions, electrode gap, and vdW interactions on pull-in, pull-off, hysteresis, switching behavior, and adhesion-induced stiction. The results provide insight into the mechanisms governing CNT switch operation and failure and establish a computational framework for the analysis of electrostatically actuated nanoelectromechanical systems.

$\bf{Keywords}$: Carbon nanotube switches, electromechanical coupling, electrostatic singularities, nano-electromechanical systems, pull-in instability, van der Waals stiction.

\vspace{-5mm}
\rule{\linewidth}{.15mm}

\tableofcontents

\vspace{2mm}
\section{Introduction}\label{sec. 1}

\begin{figure}[H]
\begin{center} \unitlength1cm
\begin{picture}(0,3.5)
\put(-7.5,0){\includegraphics[height=3cm]{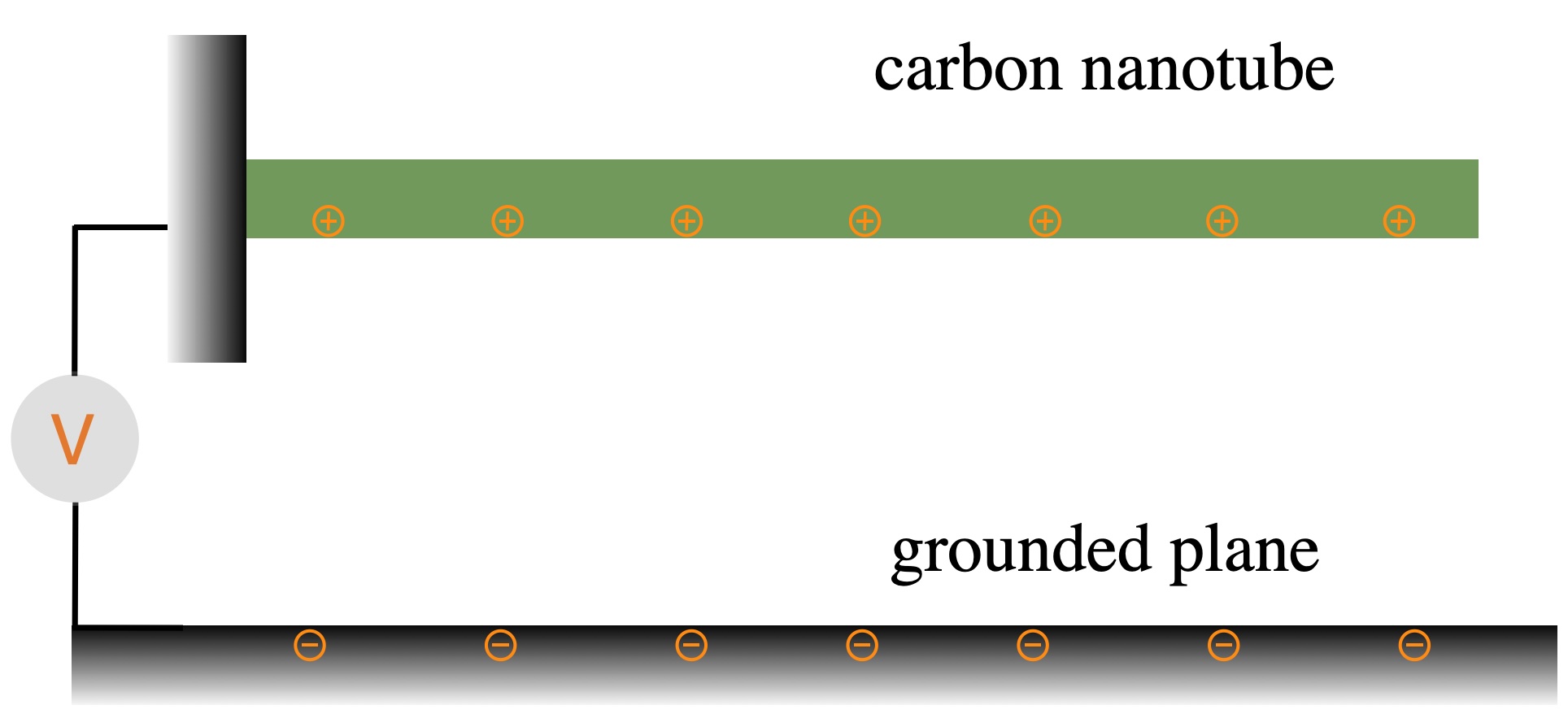}}
\put(0.5,0){\includegraphics[height=3cm]{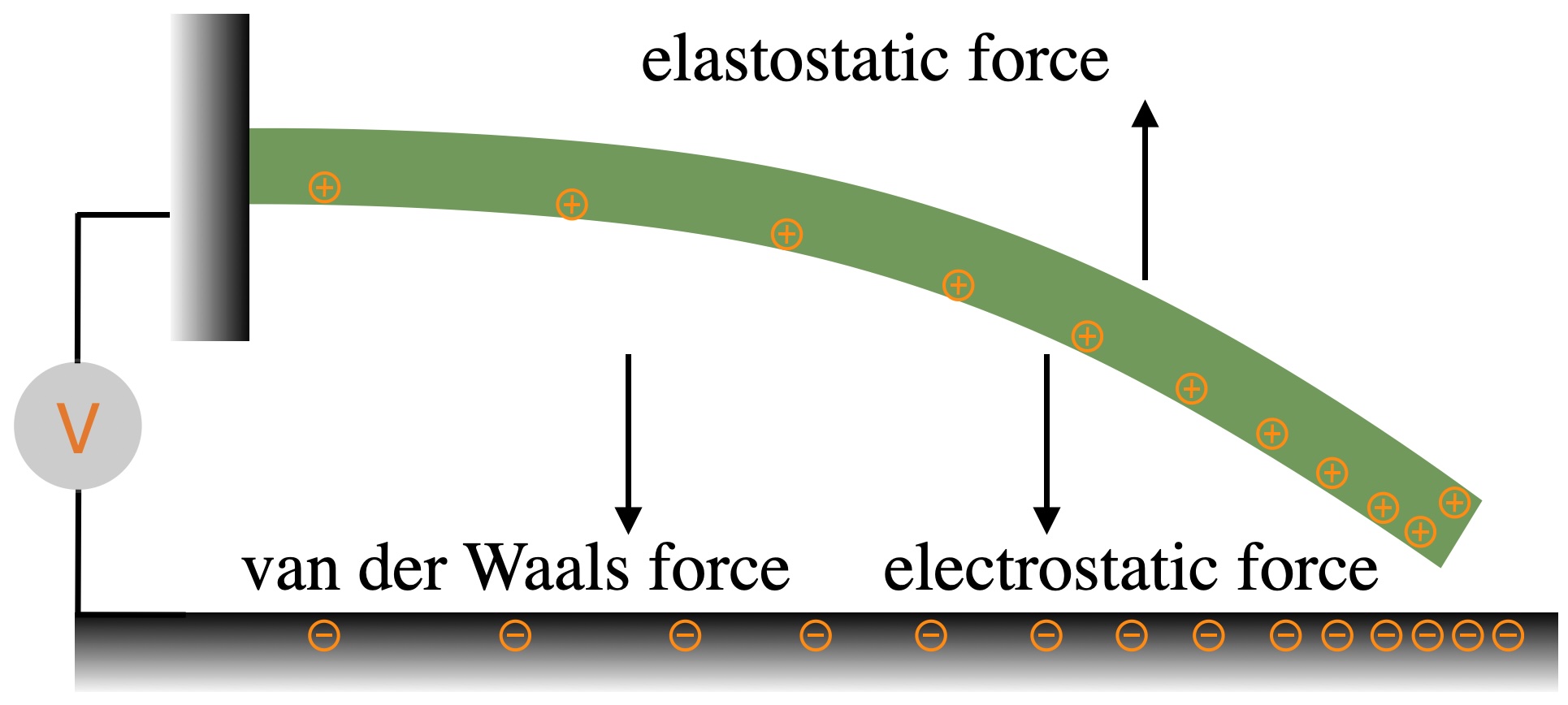}}
\put(-7.75,0){(a)}
\put(0.25,0){(b)}
\end{picture}
\caption{Schematic of a carbon nanotube (CNT)-based switch: (a) undeformed configuration and (b) deformed configuration. Adapted from \citet{dequesnes2002calculation}.}
\label{SWCNT based switch}
\end{center}
\end{figure}

Microelectromechanical systems (MEMS) and
Nanoelectromechanical systems (NEMS) devices are widely used in inertial, chemical, and biological sensors, and radio-frequency (RF) switches \citep{gupta1997pull, tilmans2003mems, Dequesnes2004, Batra2007, Zhang2014, rana2020nanoelectromechanical}. Among different actuation mechanisms, electrostatic actuation is one of the most widely used owing to its favorable scaling, low power consumption, and compatibility with integrated circuit fabrication \citep{varadan2000microsensors, judy2001microelectromechanical, pelesko2002modeling}. A typical capacitive MEMS/NEMS device consists of a deformable conducting structure and a fixed electrode, as shown in Fig.~\ref{SWCNT based switch}. When a potential difference is applied between them, charges redistribute over the conducting surfaces and generate electrostatic attraction, causing the deformable structure to move toward the fixed electrode and thereby reducing the local gap. As the gap decreases, the electrostatic attraction increases and competes increasingly with the mechanical restoring force. Beyond a critical voltage, the stable equilibrium is lost and the structure undergoes the characteristic pull-in instability \citep{pelesko2002modeling,nathanson1967resonant}. The corresponding critical voltage is referred to as the pull-in voltage, \(V_{\mathrm{pi}}\). In switching applications, pull-in initiates the transition toward the ON state, whereas release of the structure during voltage reduction corresponds to pull-off and recovery toward the OFF state. Accurate prediction of \(V_{\mathrm{pi}}\) is therefore essential for reliable device design and operation \citep{kim1999nanotube,gabbay2000computer,dequesnes2002calculation,hung2002generating}.

A central challenge in nanoelectromechanical switches is the simultaneous control of the actuation voltage, electrode gap, leakage current, and structural integrity. Reducing the initial gap generally facilitates electrostatic actuation at lower voltages and is therefore desirable for low-power operation. However, as the electrode separation approaches the nanometer scale, electron tunneling can contribute to the off-state leakage current. The tunneling current $I$ varies strongly with the electrode gap $g$, approximately as $I\propto\exp(-2\kappa g$), where $\kappa$ is the decay constant \citep{simmons1963generalized,akkerman2007electron,niroui2015tunneling}. Thus, low-voltage operation and careful control of the electrode gap are desirable for limiting leakage while reducing the energy required for switching. A low structural stiffness can substantially reduce the pull-in voltage, but the resulting lower restoring force can also make the suspended structure more susceptible to permanent adhesion following pull-in due to van der Waals (vdW) interactions \citep{kim2013ultra}. Nanoswitch designs, therefore, employ carefully controlled gaps and small contact areas \citep{lee20093}, together with mechanically robust materials such as CNTs, graphene, and SiC to improve durability and cycling performance \citep{rueckes2000carbon,sun2014low}. Alternatively, tunneling-based switching concepts can avoid direct mechanical contact altogether and thereby reduce contact-related stiction \citep{niroui2015tunneling}.

Adhesion-induced stiction constitutes an important failure mechanism in nanoelectromechanical contact switches, as the restoring forces may become insufficient to detach the structure from the substrate during unloading. \citet{wagner2013switch} presented a theoretical quasi-static analysis of stiction in NEMS switches by incorporating geometrically nonlinear deformation and finite beam thickness, thereby elucidating the hysteresis associated with closing and opening cycles. \citet{batra2022analysis} investigated stiction under surface forces, including Casimir and vdW interactions, using both molecular dynamics (MD) simulations and continuum theory. In addition, \citet{pamunuwa2022theory} established design guidelines and identified critical dimensions governing adhesion forces. These studies demonstrate that reliable device operation cannot be assessed solely from pull-in characteristics; the unloading response, pull-off behavior, and resistance to permanent stiction are equally important.

The present work focuses on the electromechanical behavior of the switch; quantum charge-transport effects, including electron tunneling, are not considered explicitly. Within this scope, CNTs are particularly attractive as movable elements in NEMS switches. Their nanoscale diameter and high attainable aspect ratio enable highly compliant suspended structures and low electrostatic actuation voltages, while their exceptional mechanical strength allows such slender structures to sustain large deformations. Their electrical conductivity further enables the CNT to serve simultaneously as the mechanical and conducting component of the switch \citep{kim1999nanotube,Akita2001,Li2008,Khivrich2019}. These combined characteristics make CNTs well suited to the competing requirements of low-voltage actuation, nanometer-scale electrode separation, reliable switching, and mechanical robustness. Experimental realizations have explored several CNT configurations for electromechanical operation. For example, \citet{sani2012using} investigated switches based on bent CNTs using CNT forests. Vertically aligned CNT architectures have also been explored for switching and electronic applications \citep{il2017memristive,li2012vertically}, while the electrostatically induced morphological deformation of CNT forests has been investigated by \citet{ya2016strain}. Beyond electromechanical switching, CNTs have been extensively investigated in field-effect transistors, where their potential for energy-efficient operation at sub-volt supply voltages has been demonstrated relative to conventional complementary metal–oxide–semiconductor (CMOS) technologies \citep{ding2012cmos}.

Modeling CNT-based electrostatic switches is challenging due to the strong coupling between structural deformation, electrostatic interactions, contact, and surface forces. Reduced-order models, such as lumped-parameter and one-dimensional beam formulations, have been widely employed owing to their computational efficiency and ability to provide valuable physical insight into device behavior. Semi-analytical reduced-order approaches, often based on Galerkin projection using assumed mode shapes, provide a more detailed representation of the electromechanical response and have contributed significantly to the understanding of pull-in instability \citep{nayfeh2007dynamic,krylov2008pull,ouakad2022snap}.

To extend the understanding of underlying physics, continuum-based formulations have been developed for electrostatically actuated MEMS/NEMS systems. For CNT-based switches, \citet{dequesnes2002calculation} proposed a beam-theory-based model in which the electrostatic interaction between the CNT and a conducting substrate was represented through a capacitance formulation based on the twin-lead transmission-line model \citep{hayt2006engineering}. The vdW interaction was evaluated by integrating the Lennard-Jones (LJ) potential over the interacting surfaces. Comparison with molecular dynamics predictions demonstrated the significant influence of vdW forces on CNT switching behavior and highlighted the importance of incorporating such surface interactions into continuum-scale device models. Subsequent studies extended these formulations by accounting for dynamic effects, end-charge accumulation, and geometrically nonlinear deformation \citep{Dequesnes2004,Ke2005a,Ke2005b}. Beam- and Galerkin-based continuum models have also been employed for CNT nanotweezers, resonators, and related nanoscale devices \citep{Fakhrabadi2014,SeyyedFakhrabadi2014,SeyyedFakhrabadi2015,Bornassi2017,Farokhi2018,Mokhalingam2024charge}. Collectively, these developments have established continuum mechanics as an effective framework for investigating the coupled electromechanical response of nanoscale systems.

Among higher-fidelity continuum approaches, numerical formulations based on the finite element method (FE) and boundary element (BE) methods are particularly attractive for electromechanical problems. The structural response is naturally described using FE method because it readily accommodates complex geometries, nonlinear deformation, and general boundary conditions. The electrostatic problem, in contrast, is posed in the surrounding air or vacuum domain, which is typically unbounded or semi-infinite. A conventional FE method treatment, therefore, requires discretization of the surrounding domain together with an appropriate truncation of the far field. BE methods avoids this additional volume discretization by reformulating the electrostatic problem in terms of boundary quantities, such that only the conducting surfaces need to be discretized while the far-field behavior is inherently represented through the fundamental solution \citep{liu2009fast}. These characteristics make BE methods particularly suitable for the electrostatic analysis of MEMS/NEMS devices.

The complementary strengths of BE and FE methods have motivated the development of coupled BE--FE formulations for electromechanical systems. \citet{senturia2002computer} discussed hybrid numerical strategies for microsystem modeling, while \citet{Mukherjee2005} developed a Lagrangian BE--FE framework for the coupled electromechanical analysis of MEMS plates. A related approach was applied by \citet{Das2009} to arched-beam MEMS, capturing both snap-through and pull-in behavior. \citet{vu20123} presented a coupled BE--FE framework for nearly incompressible electro-elastic solids immersed in free space. Reviews of BE methods-based formulations for coupled electrostatic--structural problems are provided by \citet{Liu2011,Loh2012,Mukherjee2013}. Subsequent developments have included electromechanical shell formulations with surface tractions \citep{rajski2019coupled}, as well as monolithic FE methods formulations for coupled electromechanical problems \citep{dutta2023monolithic,dutta2024monolithic}. A broader review of coupling strategies for deformable continua is provided by \citet{torbati2022coupling}.

Although analytical, atomistic, and continuum models have been developed for CNT-based electromechanical systems, the consistent treatment of nonlinear structural deformation, electrostatic interactions, surface forces, and contact within a computationally tractable framework remains challenging. Isogeometric analysis (IGA), introduced by \citet{hughes2005isogeometric}, provides a convenient setting for such problems through an accurate geometric description and smooth higher-order basis functions. In particular, it enables the structural response of the CNT to be described using geometrically nonlinear shell formulations, such as that of \citet{GHAFFARI201837}, while providing a compatible surface representation for boundary-integral discretization. Isogeometric BE formulations have previously been applied to a range of boundary-value problems, including Stokes flow \citep{harmel2023new}, elasticity, and potential problems \citep{beer2020isogeometric}.
%

CNTs exhibit a characteristic nonuniform charge distribution, with MD and density-functional-theory studies reporting pronounced charge accumulation near open ends and a comparatively uniform distribution over the interior region \citep{Keblinski2002,li2006electrostatic,Mokhalingam2024charge}. Reproducing this behavior within continuum electrostatic models is challenging because finite conducting geometries with open edges generally give rise to nonuniform and locally singular charge fields \citep{jackson2012classical}. Analytical solutions are available only for a limited class of idealized geometries, while finite conductors typically require approximate, asymptotic, or numerical treatment \citep{griffiths1996charge,jackson2012classical,jackson2000charge,ong2005three,ciftja2018coulomb}. Consequently, several models have introduced end-charge corrections to account for this charge accumulation in the prediction of pull-in behavior \citep{dequesnes2002calculation,Bianchi2020,Mokhalingam2024charge}.

Determining the equilibrium charge distribution on finite conductors with sharp geometric features is generally challenging, since the equipotential condition gives rise to a nonlocal electrostatic problem for which closed-form solutions are available only in special cases. Consequently, analytical descriptions typically rely on simplifying geometric assumptions or asymptotic approximations. For a slender straight conductor, \citet{jackson2000charge} derived an approximate expression for the equilibrium linear charge density by asymptotically solving the electrostatic integral equation associated with the equipotential condition. In the limit of large slenderness, the linear charge density approaches an almost uniform distribution over most of the conductor, with increasingly pronounced variations toward the ends. The approximation is, however, intended for the interior region of a long cylinder conductor and does not resolve the immediate neighborhood of the ends, where the local electrostatic behavior is governed by edge asymptotics.

For more general finite conducting geometries, the charge distribution must therefore typically be determined numerically. Boundary-integral formulations are particularly attractive for this purpose because the unknown charge density is defined directly on the conductor surface. Their accurate numerical treatment, however, is complicated by two distinct sources of singular behavior. The first singularity is associated with the surface charge density itself. For conductors with sharp edges or corners, enforcement of the equipotential condition can produce an unbounded electric field at these geometric features and, consequently, a singular surface charge density as the edge is approached. Local wedge solutions of Laplace's equation show that the corresponding singularity exponent depends on the local geometry \citep{ong2005three, jackson2012classical}. For example, a right-angled conducting corner exhibits a charge-density singularity of order $s^{-1/3}$, whereas the open edge of an ideal thin conducting sheet exhibits the inverse-square-root behavior
\begin{equation}
\sigma
\sim
\frac{C_\mrc}{\sqrt{s}},
\qquad
s\rightarrow 0^{+},
\label{eq:edge_charge_singularity}
\end{equation}
where $s$ denotes the distance from the edge and $C_\mrc$ is a finite coefficient determined by the geometry and electrostatic loading. Although the pointwise surface charge density is unbounded at the ideal sharp edge, the singularity is integrable and the corresponding total charge remains finite. A second singularity arises from the fundamental solution: when the source and observation points coincide, the electrostatic Green's function becomes singular. Accurate evaluation of the resulting singular integrals therefore requires specialized quadrature techniques, such as the Duffy transformation \citep{duffy1982quadrature}.

One effective strategy in numerical methods is to incorporate the known local asymptotic behavior directly into the approximation space, leading to singular boundary-element formulations \citep{ong2005three}. Such techniques have been developed for a range of potential problems \citep{martinez1984use,jia1989three,lesnic1994treatment,ong2005three,ong2005accurate}, while specialized quadrature is generally required for accurate treatment of singular kernels. In the present work, these ideas are incorporated within a fully coupled isogeometric BE--FE framework for the nonlinear electromechanical analysis of deformable CNT switches, including vdW interactions. The principal contributions are summarized as follows:
\begin{itemize}
\item Development of a monolithic isogeometric BE--FE formulation combining a geometrically nonlinear Kirchhoff--Love (KL) shell model with a boundary-integral electrostatic formulation and field-specific approximation spaces.

\item Treatment of the kernel singularity using Duffy quadrature and of the physical edge singularity through a singularly weighted charge-density approximation combined with Chebyshev--Gauss quadrature.

\item Consistent incorporation of electrostatic loading and vdW contact interactions within the coupled CNT-switch formulation.

\item Comparison of three boundary-integral discretization schemes -- constant-basis Duffy collocation (CBDC), higher-order-basis Duffy collocation (HODC), and singular-basis Duffy collocation (SBDC) -- in terms of electrostatic convergence and charge-density prediction.

\item Validation of the electrostatic and electromechanical predictions against available molecular dynamics results \citep{Dequesnes2004,Mokhalingam2024charge}.

\item Investigation of the influence of CNT geometry, boundary conditions, switch operating gap, and vdW interactions on pull-in, pull-off, hysteresis, switching behavior, and adhesion-induced stiction.

\end{itemize}

The remainder of this paper is organized as follows. Section~\ref{sec. 2} introduces a one-dimensional electrostatic switch model. Section~\ref{sec. 3} presents the continuous electromechanical formulation, while Section~\ref{sec. 4} develops the isogeometric BE--FE framework discretization and coupled solution procedure. Section~\ref{sec. 5} presents the numerical validation, electrostatic convergence, and electromechanical response of CNT-based switches. Finally, Section~\ref{sec. 6} summarizes the main conclusions.

\section{One-dimensional illustrative electrostatic switch problem}\label{sec. 2}
\begin{figure}[H]
\begin{center}
\unitlength1cm
\begin{picture}(0,4.5)
\put(-7,0.2){\includegraphics[height=4cm]{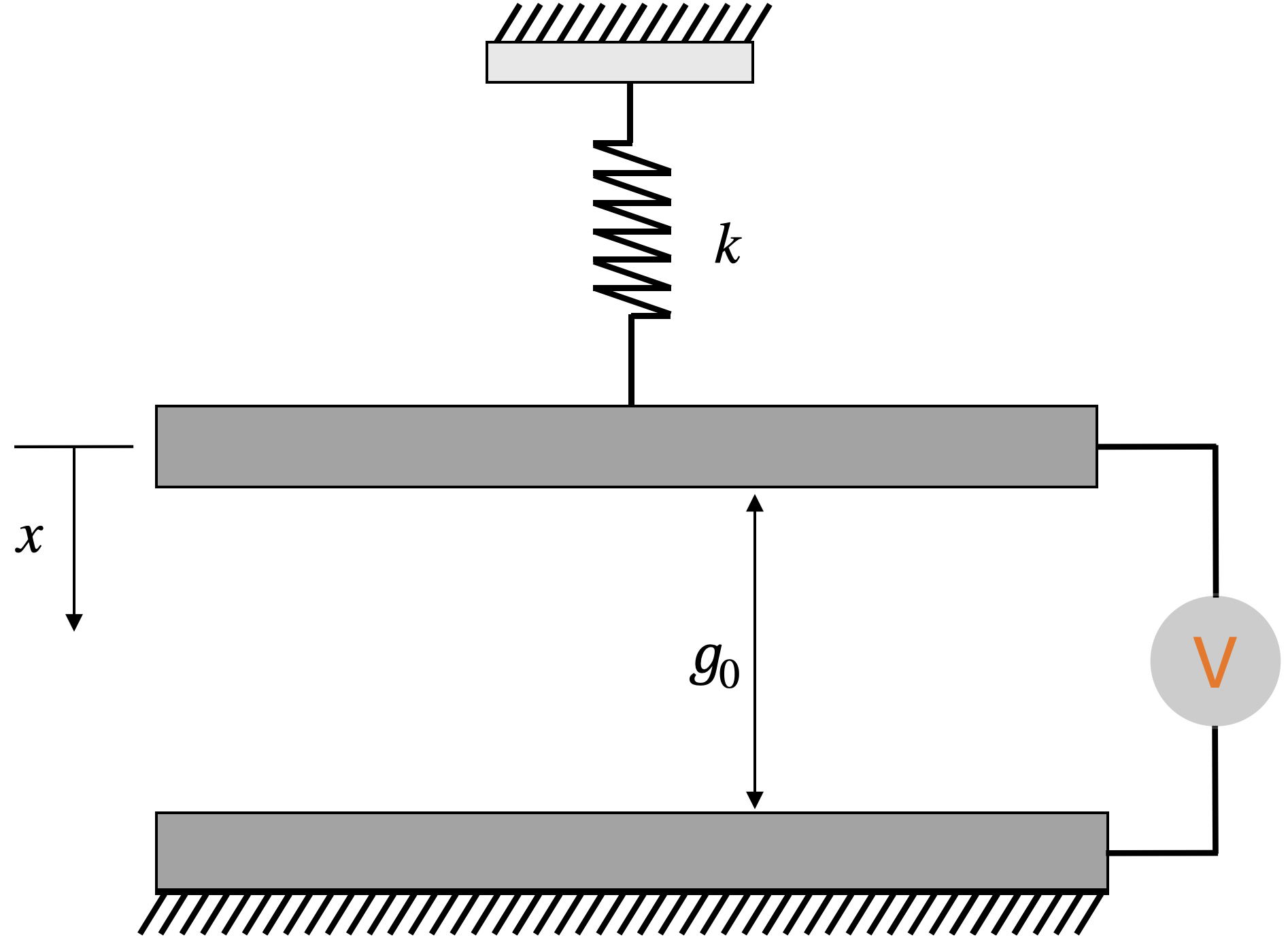}}
\put(-0.25,-0.25){\includegraphics[height=4.5cm]{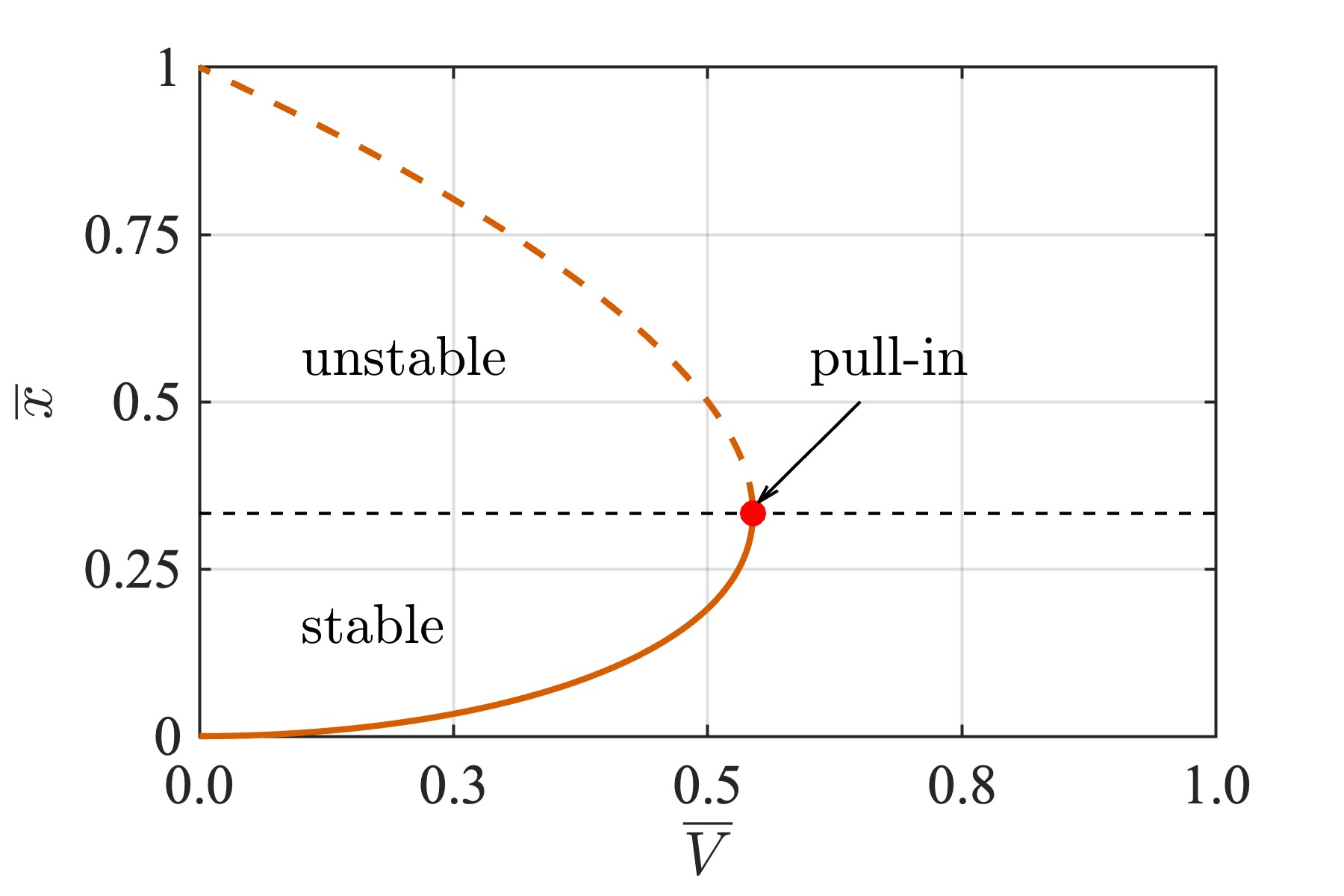}}
\put(-7.2,0){(a)}
\put(-0.2,0){(b)}
\end{picture}
\caption{1D electrostatic switch: (a) 1-dof parallel-plate capacitor model. (b) Equilibrium curve of the parallel-plate capacitor, Eq.~\eqref{Equillibrium curve 1D capacitor}, plotted as a function of the applied voltage and electrode gap. The black dashed line separates the stable branch from the unstable one.}
\label{1D MEMS switch}
\end{center}
\end{figure}

To illustrate the fundamental mechanism underlying voltage-induced pull-in instabilities, a reduced 1D parallel-plate model is considered, as shown in Fig.~\ref{1D MEMS switch}a. The system consists of a movable electrode and a fixed electrode, each having area $\mathcal{A}$, separated initially by gap $g_0$. The response is assumed to be quasi-static, and boundary effects are neglected. The displacement of the movable electrode toward the fixed electrode is denoted by $x$, such that the instantaneous gap is given by
\begin{equation}
    g=g_0-x~.
    \label{1D gap equation}
\end{equation}
The total potential energy of the system can be written as
\begin{equation}
\Pi(x, q) = \frac{1}{2}k \,x^2 + \frac{1}{2}\frac{\epsilon_0 \mathcal{A}}{g}V^2 - q\,V~,
\label{total potential of a parallel plate capacitor}
\end{equation}
where $k$ denotes the spring stiffness, $q$ is the electric charge supplied by the voltage source at potential $V$, and $\epsilon_0=5.5262\times10^{-2}\,\mathrm{e/(nm\cdot V)}$ is the vacuum permittivity. Throughout this work, electric charge is expressed in units of the elementary charge, $\mathrm{e}=1.6022\times10^{-19}\,\mathrm{C}$, while lengths and electric potentials are expressed in nanometers (nm) and volts (V), respectively. Since the system is voltage controlled, the charge $q$ on the movable electrode varies as the gap $g$ changes. Using the capacitance formula $q=C\,V$, with  capacitance $C=\epsilon_0 \mathcal{A}/g$, Eq.~\eqref{total potential of a parallel plate capacitor} can be expressed in the normalized form
\begin{equation}
\bar{\Pi}(\bar{x}) = \frac{1}{2}\bar{x}^2 - \frac{1}{2}\frac{\bar{V}^2}{(1-\bar{x})}~,
\end{equation}
with
\begin{equation}
\bar{x}= \frac{x}{g_0}, \qquad
\bar{\Pi} = \frac{\Pi}{k g_0^2}, \qquad
\bar{V}^2 = \frac{\epsilon_0 \mathcal{A}}{k g_0^3}V^2~.
\end{equation}

The equilibrium configuration follows from the stationarity condition
\begin{equation}
\frac{\partial \bar{\Pi}}{\partial \bar{x}}
=
\bar{x}
-
\frac{1}{2}
\frac{\bar{V}^2}{(1-\bar{x})^2}
=0~,
\label{Equillibrium curve 1D capacitor}
\end{equation}
which gives the equilibrium relation
\begin{equation}
\bar{V}^2
=
2\bar{x}(1-\bar{x})^2~.
\label{equilibrium voltage displacement 1D}
\end{equation}
The stability of an equilibrium configuration requires the potential energy to be locally convex, i.e.,
\begin{equation}
\frac{\partial^2 \bar{\Pi}}{\partial \bar{x}^2}
=
1-
\frac{\bar{V}^2}{(1-\bar{x})^3}
>0~.
\label{stability condition 1D}
\end{equation}
The pull-in point corresponds to the limiting equilibrium state at which the system loses stability. It is therefore obtained by imposing the critical condition
\begin{equation}
\frac{\partial^2 \bar{\Pi}}{\partial \bar{x}^2}=0~,
\end{equation}
which yields
\begin{equation}
\bar{V}_{\mathrm{pi}}^2
=
(1-\bar{x}_{\mathrm{pi}})^3~.
\label{critical condition 1D}
\end{equation}
Combining Eqs.~\eqref{equilibrium voltage displacement 1D} and \eqref{critical condition 1D} gives the pull-in point
\begin{equation}
\bar{x}_{\mathrm{pi}}=\frac{1}{3},
\qquad
\bar{V}_{\mathrm{pi}}^2=\frac{8}{27}~,
\end{equation}
or equivalently,
\begin{equation}
x_{\mathrm{pi}}=\frac{g_0}{3},
\qquad
V_{\mathrm{pi}}
=
\sqrt{\frac{8k g_0^3}{27\epsilon_0 \mathcal{A}}}~.
\label{Critical voltage equation 1D}
\end{equation}

Fig.~\ref{1D MEMS switch}b shows the normalized displacement of the movable electrode as a function of the applied voltage. For $\bar{V}<\bar{V}_{\mathrm{pi}}$, a stable equilibrium configuration exists, and the displacement increases continuously with increasing voltage. As the pull-in point is approached, the electrostatic attraction progressively reduces the effective stiffness of the system. At $\bar{x}=1/3$ and $\bar{V}=\bar{V}_{\mathrm{pi}}$, the equilibrium state loses stability. Beyond this critical voltage, no stable equilibrium exists within the ideal parallel-plate model, and the movable electrode snaps to the fixed electrode. This corresponds to the classical pull-in instability of electrostatically actuated MEMS devices.

\begin{figure}[H]
\begin{center}
\unitlength1cm
\begin{picture}(0,5)
\put(-7.5,0){\includegraphics[height=5cm]{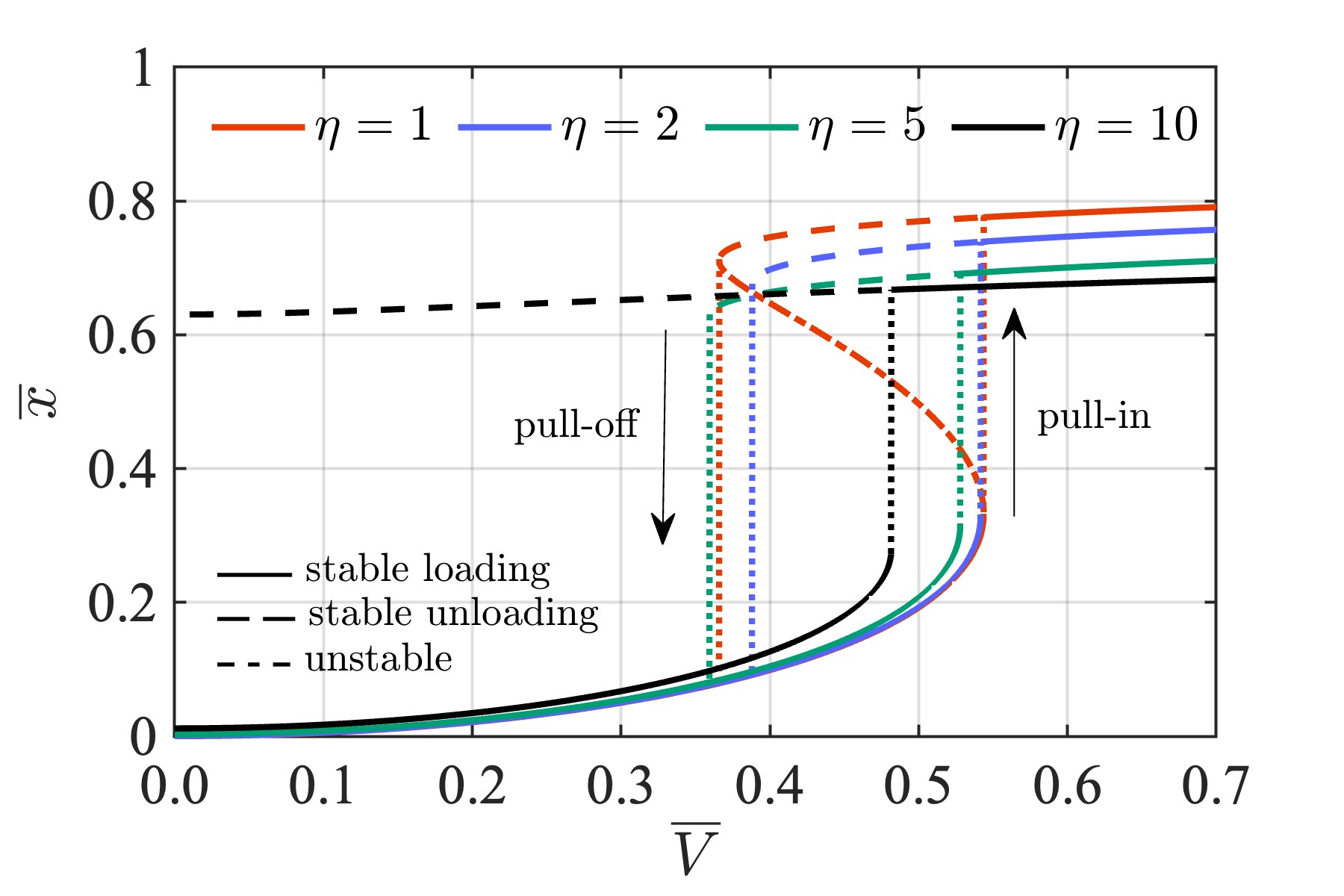}}
\put(0.25,0){\includegraphics[height=5cm]{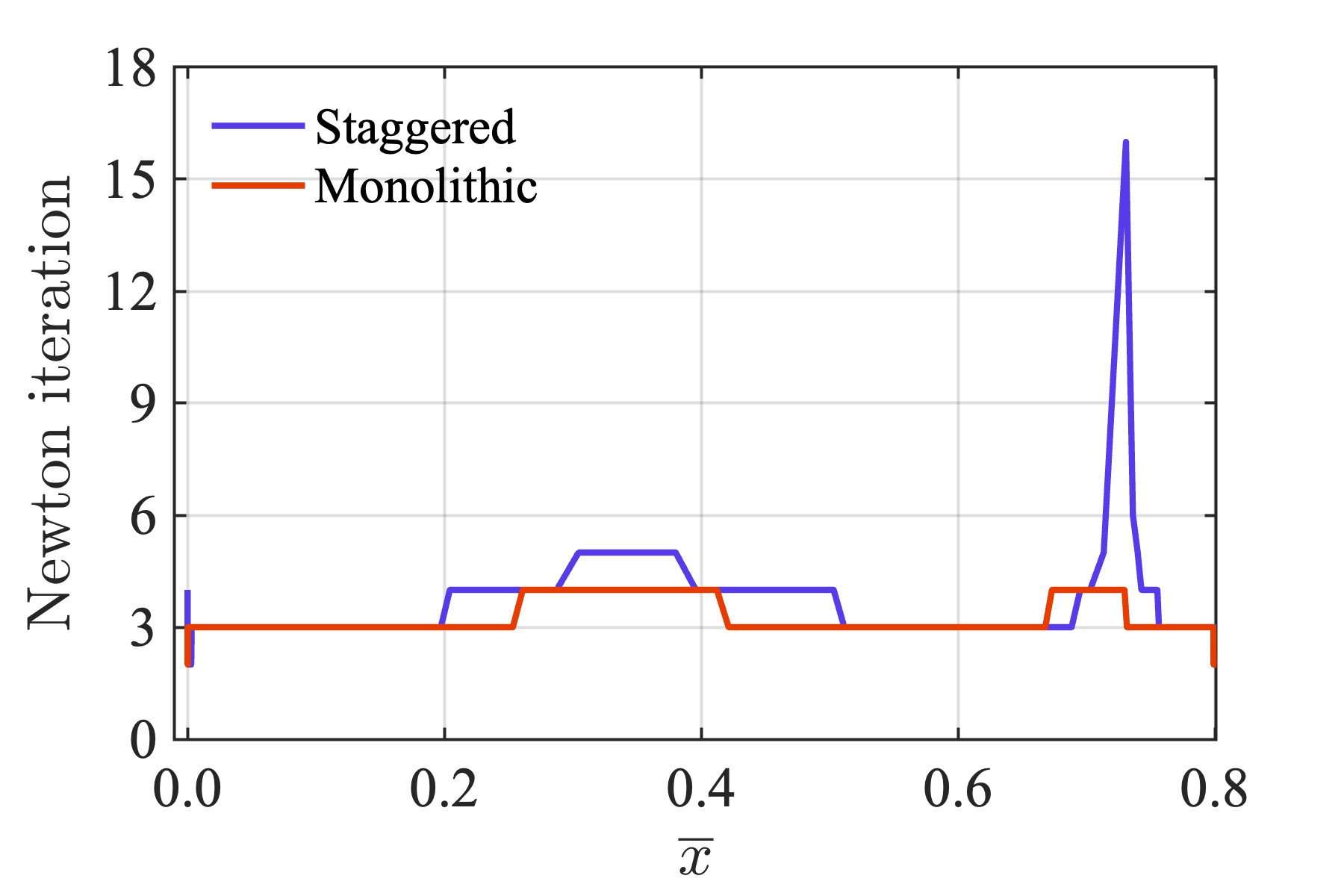}}
\put(-7.7,0){(a)}
\put(0,0){(b)}
\end{picture}
\caption{1D electrostatic switch including vdW interactions: (a) effect of particle number density $\eta$ on the voltage loading and unloading curve of the reduced system; and (b) comparison of monolithic and staggered solution schemes, demonstrating the improved convergence behavior of the monolithic formulation. The model parameters are $\mathcal{A} = 10 \,\,\text{nm}^2$, $k = 10 \,\,\text{eV nm}^{-2}$, $g_0 =1 \,\,\text{nm}$, $\epsilon = 2.84 \,\, \text{meV}$, and $r_0 =0.34 \,\, \text{nm}$. Note: For the current model parameters, the initial displacement due to LJ attraction alone is $\approx$ 5e--6 nm. Although this value is extremely small, the LJ interaction can still have a significant influence on the overall electromechanical response.}
\label{1D model LJ stiction example and iteration comparison}
\end{center}
\end{figure}

Nanoscale devices are additionally influenced by short-range surface forces. To illustrate this, the electromechanical formulation is extended to include vdW interactions. This is captured by the Lennard-Jones (LJ) interaction potential between the plates, \citep{girifalco2000carbon, yadav2026survey}
\begin{equation}
\phi_{\text{LJ}} = 4\pi \eta_1\eta_2\epsilon \mathcal{A}\Big[\frac{r_0^{12}}{5g^{10}} - \frac{r_0^6}{2g^4}\Big]~,
\label{LJ equation}
\end{equation}
where $g$ is given in \eqref{1D gap equation} and $\epsilon$ and $r_0$ are the LJ parameters characterizing the interaction strength and equilibrium separation, respectively. The parameters $\eta_1$ and $\eta_2$ denote the particle number densities of the two interacting surfaces. Adding this potential contribution to Eq.~\eqref{total potential of a parallel plate capacitor} and enforcing stationarity of $\Pi(x, q)$ with respect to the displacement $x$ and charge $q$ yields the coupled mechanical and electrical equilibrium equations
\begin{equation}
\begin{aligned}
R_x &=
kx-\frac{1}{2}\frac{q^2}{\epsilon_0 \mathcal{A}}-F_{\textrm{LJ}}=0~,\\[4pt]
R_q &=
\frac{q\,g}{\epsilon_0 \mathcal{A}}-V=0~,
\end{aligned}
\end{equation}
where $F_{\mathrm{LJ}} = -\partial \phi_{\mathrm{LJ}}/\partial x$, is the corresponding LJ force. Linearization about the equilibrium state leads to the coupled system
\begin{equation}
\begin{bmatrix}
k-F_{\textrm{LJ}}' & -\dfrac{q}{\epsilon_0 \mathcal{A}} \\[8pt]
-\dfrac{q}{\epsilon_0 \mathcal{A}} & \dfrac{g}{\epsilon_0 \mathcal{A}}
\end{bmatrix}
\begin{bmatrix}
\Delta x \\[8pt]
\Delta q
\end{bmatrix}
=
-
\begin{bmatrix}
R_x \\[8pt]
R_q
\end{bmatrix}~,
\label{coupled linearised equation 1D}
\end{equation}
where $F_{\textrm{LJ}}'=\partial F_{\textrm{LJ}}/\partial x$. The coupled system is solved for different values of the particle number density $\eta=\eta_1=\eta_2$, which controls the magnitude of the LJ interaction. The resulting loading and unloading curves are shown in Fig.~\ref{1D model LJ stiction example and iteration comparison}a. As the pull-in voltage is approached, the gap decreases abruptly but does not collapse to zero, unlike the case without LJ interactions. Instead, the short-range repulsive component of the LJ potential in Eq.~\eqref{LJ equation}, associated with Pauli repulsion, prevents further approach and establishes a finite equilibrium separation of approximately $0.3$ to $0.4~\mathrm{nm}$ for the adopted carbon--carbon LJ parameters, $\epsilon=2.84~\mathrm{meV}$ and $r_0=0.34~\mathrm{nm}$. Consequently, switch closure in the present 1D model or CNT-based device should not be interpreted as a zero-gap geometrical contact. Instead circuit closure may be represented by a contact gap  $g_c \approx 0.34~\mathrm{nm}$.

Following pull-in, the movable electrode remains trapped in a stable small-gap configuration due to the attractive vdW interaction, even as the applied voltage is reduced. Consequently, the unloading path does not retrace the loading path. As the voltage is decreased further to a critical value, referred to as the pull-off voltage, the elastic restoring force becomes dominant and causes the movable electrode to snap back toward the separated state. For sufficiently large values of $\eta$, however, permanent stiction occurs, and the electrodes remain attached even after complete removal of the applied voltage. The vdW interaction therefore introduces pull-off, hysteresis, and, under sufficiently strong adhesion, permanent stiction to the fixed electrode; see Fig.~\ref{1D model LJ stiction example and iteration comparison}a.

 The off-diagonal terms in Eq.~\eqref{coupled linearised equation 1D} represent the electromechanical coupling between the displacement and charge fields. In a monolithic solution scheme, these coupling terms are retained in the tangent matrix, allowing the displacement and charge increments to be solved simultaneously within each Newton-Raphson iteration. In contrast, a staggered procedure updates the two fields sequentially, with each subproblem evaluated using the most recently available state of the other field. The resulting effect on numerical convergence is illustrated in Fig.~\ref{1D model LJ stiction example and iteration comparison}b. The monolithic scheme converges more rapidly and requires fewer iterations than the staggered scheme for the same convergence tolerance, an advantage that becomes increasingly relevant for large coupled systems. Although simplified, the present 1D model captures the essential electromechanical coupling mechanisms that are subsequently examined within the proposed isogeometric BE--FE formulation for CNT-based switches.

\section{Governing equations for electromechanical CNT interaction}\label{sec. 3}
This section establishes the governing field equations for coupled CNT--substrate interaction. The CNT is modeled as a deformable shell interacting with a rigid substrate; consequently, the mechanical degrees-of-freedom are associated solely with the CNT, while the substrate enters the formulation through its fixed geometry. The electrostatic problem is described through a boundary-integral representation in which the surface charge density of the CNT constitutes the unknown field. The current CNT surface and the associated geometric quantities required for the electrostatic and mechanical descriptions are then introduced, followed by the interaction between the CNT and the substrate. Finally, the mechanical equilibrium of the CNT is expressed in weak form, providing the continuum mechanical basis for the coupled BE--FE discretization developed in Section~\ref{sec. 4}.
\subsection{Electrostatic boundary integral equation}\label{sec. 3.1}
\begin{figure}[H]
    \centering
    \includegraphics[width=0.6\linewidth]{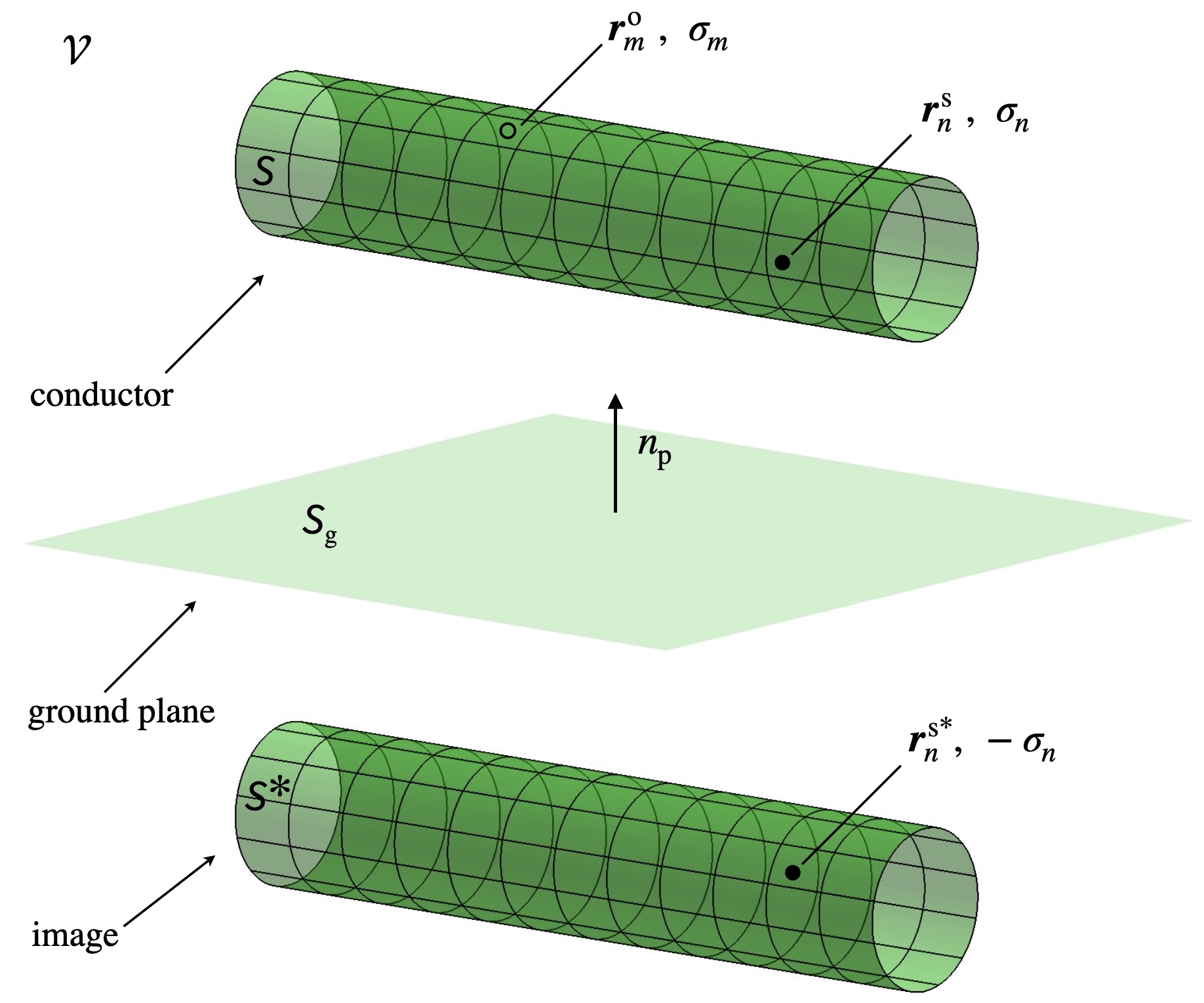}
    \caption{Schematic of a conductor $\mathcal{S}$ and its mirror image $\sS^\ast$ with respect to the grounded plane $\mathcal{S}_\mrg$. The quantities $\br_{(.)}^{(.)}$ and $\sigma_{(.)}$ denote the positions and the charge densities of the surface points, respectively. }
    \label{method of images}
\end{figure}

The electrostatic interaction between the CNT and the conducting substrate, illustrated in Fig.~\ref{SWCNT based switch}, is described using a boundary integral formulation. The substrate is modeled as an infinite grounded conducting plane, such that the electrostatic problem is defined in the half-space above it, as illustrated in Fig.~\ref{method of images}. When a potential difference is applied between the CNT surface $\mathcal{S}$ and the grounded substrate $\mathcal{S}_\mrg$, electric charges redistribute on the conducting surfaces and establish an electric field within the surrounding vacuum domain $\mathcal{V}$. This electric field generates distributed electrostatic tractions that act on the CNT and deform it. The electric field is related to the electrostatic potential $\psi$ through
\begin{equation}
\bE
=
-\nabla\psi~.
\end{equation}
For a homogeneous, charge-free medium, the electric potential $\psi$ satisfies Laplace's equation,
\begin{equation}
\nabla^2 \psi = 0
\qquad \text{in } \mathcal{V}~,
\label{Laplace equation}
\end{equation}
subject to the Dirichlet boundary conditions
\begin{equation}
\ds \psi =
\begin{cases}
V, & \text{on } \mathcal{S}~, \\[3pt]
0, & \text{on } \mathcal{S}_{\mathrm g}~.
\end{cases}
\end{equation}
Using the three-dimensional free-space Green’s function, the electrostatic potential generated by a surface charge distribution can be represented as \citep{ruehli2003efficient}
\begin{equation}
\ds \psi(\br^{\mro}) = \frac{1}{4\pi\epsilon_0} \int_{\mathcal{S}\cup\mathcal{S}_\mrg} \sigma(\br^{\mrs}) \frac{1}{\|\br^{\mro}-\br^{\mrs}\|} \,\mathrm{d}\mathcal S(\br^{\mrs})~,
\label{Full BIE}
\end{equation}
where $\br^{\mro}$ and $\br^{\mrs}$ are the observer and source points on the conducting surface $\sS$, denoted by an unfilled and filled circle, respectively, in Fig.~\ref{method of images}.

A direct representation of the CNT–substrate system using the free-space Green’s function would require the grounded plane to be included explicitly in the boundary discretization; see \eqref{Full BIE}. To avoid discretization of this infinite surface, the method of images (MoI) is employed \citep{thomson1872reprint}. The grounded plane is replaced by an image CNT reflected about the ground plane at $z=0$, with the opposite electrostatic contribution, thereby satisfying $\psi=0$ on $\mathcal{S}_\mrg$ automatically. The resulting Green’s function for the half-space problem is
\begin{equation}
\ds G(\br^{\mro};\br^{\mrs}) = \frac{1}{\|\br^{\mro}-\br^{\mrs}\|} - \frac{1}{\|\br^{\mro}-\br^{\mrs\ast}\|}~,
\label{image Green function}
\end{equation}
where
\begin{equation}
\ds \br^{\mrs\ast} = \mathbf{R}\,\br^{\mrs}, \qquad \text{with}\qquad\mathbf{R}\,\hat{=}\operatorname{diag}(1,1,-1) 
\end{equation}
defines the reflected source point. The electrostatic boundary-integral equation can therefore be written solely over the CNT surface as
\begin{equation}
\ds \frac{1}{4\pi\epsilon_0} \int_{\mathcal S} \sigma(\br^{\mrs}) G(\br^{\mro};\br^{\mrs}) \,\mathrm{d}\mathcal S(\br^{\mrs}) = \psi(\br^{\mro})~, \qquad \br^{\mro}\in\mathcal S~.
\label{Boundary integral equation}
\end{equation}
Thus, the grounded substrate is accounted for through the modified Green's function without requiring its explicit discretization.
\subsection{CNT surface kinematics}\label{sec. 3.2}
The parametric description of a point $\boldsymbol{x}$ on the surface of a CNT in deformed configuration is given by
\begin{equation}
\boldsymbol{x} = \boldsymbol{x}(\xi^{\alpha}), \qquad \alpha = 1,2,
\end{equation}
where $\xi^{\alpha}$ denote the convective curvilinear coordinates. The corresponding covariant surface tangent vectors are defined as
\begin{equation}
\ba_{\alpha} = \frac{\partial \boldsymbol{x}}{\partial \xi^{\alpha}} .
\end{equation}
The associated contravariant basis vectors $\ba^{\alpha}$ are given by
\begin{equation}
\ba^{\alpha} = a^{\alpha\beta}\ba_{\beta}~,
\end{equation}
where $a^{\alpha\beta}$ is the contravariant surface metric, defined from the inverse of the covariant metric $a_{\alpha\beta} = \ba_{\alpha}\cdot\ba_{\beta}$. 

The current surface area vector, surface Jacobian, and unit normal are defined as
\begin{equation}
\ds \ba = \ba_1\times\ba_2, \qquad J = \frac{g_\mathrm{s}}{G_\mathrm{s}}, \qquad \bn = \frac{\ba}{g_\mathrm{s}}~,
\label{surface area vector defination}
\end{equation}
where
\begin{equation}
\ds g_\mathrm{s}:=\|\ba_1\times\ba_2\|=\|\ba\|, \qquad G_\mathrm{s}:=\|\bA_1\times\bA_2\|
\end{equation}
are the surface area measures in the current and reference configurations, respectively, with $\bA_\alpha$ denoting the reference covariant surface tangent vectors.

For the parametric derivatives $\ba_{\alpha,\beta} = \partial \ba_{\alpha}/\partial \xi^{\beta}$, the covariant components of the curvature tensor $\boldsymbol{b} = b_{\alpha\beta}\ba^{\alpha}\otimes\ba^{\beta}$ follow from the Gauss–Weingarten relations as
\begin{equation}
b_{\alpha\beta} = \bn \cdot \ba_{\alpha,\beta}
= -\bn_{,\beta}\cdot\ba_{\alpha}~.
\label{Weingarten equation}
\end{equation}
With the Christoffel symbols defined by $\Gamma_{\alpha\beta}^{\gamma} = \ba^{\gamma}\cdot\ba_{\alpha,\beta}$, the covariant derivatives of the surface tangent vectors are written as
\begin{equation}
\ba_{\alpha;\beta} := \ba_{\alpha,\beta} - \Gamma_{\alpha\beta}^{\gamma}\ba_{\gamma}
= (\bn \otimes \bn)\ba_{\alpha,\beta}~.
\end{equation}
The variation of the above quantities required for the weak form in Section\,\ref{sec. 3.4} can be found in \citet{sauer2017theoretical}.

The surface gradient of the normal vector is defined as
\begin{equation}
\nabla_\mathrm{s} \bn = \bn_{,\alpha} \otimes \ba^{\alpha}~.
\label{surface normal gradient 1}
\end{equation}
Using the identity $\bn_{,\alpha} = -b_{\alpha}^{\beta}\ba_{\beta}$ from Eq.~\eqref{Weingarten equation}, Eq.~\eqref{surface normal gradient 1} leads to
\begin{equation}
\nabla_\mathrm{s} \bn = -b_{\alpha}^{\beta}\ba_{\beta}\otimes\ba^{\alpha}.
\label{normal vector gradient}
\end{equation}

A detailed description of the resulting thin-shell kinematics and corresponding constitutive equations is provided by \citet{sauer2017theoretical}.

\subsection{Surface interactions}\label{sec. 3.3}
Under the perfect-conductor assumption, the electric field inside the CNT vanishes, while its tangential component on the CNT surface is zero. Consequently, the electric field immediately outside the CNT surface is purely normal and can be written as
\begin{equation}
\bE
=
E_n \bn
=
\frac{\sigma}{\epsilon_0}\bn~,
\label{eq:normal_electric_field}
\end{equation}
where $E_n$ denotes the normal component of the electric field and $\bn$ is the outward unit normal on the CNT surface. The resulting electrostatic traction acting on the CNT surface is obtained from the Maxwell stress tensor
\begin{equation}
\bT_\mrm = \epsilon_0\left(\bE\otimes\bE - \frac{1}{2}\|\bE\|^2\boldsymbol{1}\right)~,
\end{equation}
as 
\begin{equation}
\ds    \bt_{\mre\mrs}  = \bT_\mrm \bn = p_{\mathrm{es}}\bn~,
    \label{electrostatic tractions}
\end{equation}
where the electrostatic pressure $p_{\mathrm{es}}$ defined as
\begin{equation}
\ds  p_{\mathrm{es}}
    := \frac{\sigma^2}{2\epsilon_0}~.
    \label{electrostatic pressure}
\end{equation}

The vdW interaction between the CNT and the substrate is modeled using the LJ potential introduced in Eq.~\eqref{LJ equation}. The local interaction gap is determined from the current CNT configuration relative to the substrate surface, which is considered to be graphite. Since the substrate is assumed to the rigid, the corresponding gap kinematics depend solely on the CNT deformation. For the interaction between the CNT and a rigid half-space, integration of the pairwise LJ potential over the substrate yields the interaction energy per unit CNT surface area \citep{sauer2006,israelachvili2011intermolecular}
\begin{equation}
\ds \Psi_{\mathrm{vdW}}
= \pi \eta \epsilon r_0^3
\left[
\frac{1}{45}\left(\frac{r_0}{\tilde{g}}\right)^9
- \frac{1}{3}\left(\frac{r_0}{\tilde{g}}\right)^3
\right],
\end{equation}
where $\eta$ is the atomic number density of the half-space and $\tilde{g}$ denotes the local normal separation between the CNT and the substrate. Introducing the equilibrium separation $h_0 = r_0/5^{1/6}$ and defining the adhesion energy $\gamma = \pi\beta\epsilon r_0^3 (2\sqrt{5}/9)$, the interaction energy can be written as
\begin{equation}
\ds \Psi_{\mathrm{vdW}}
= -\gamma
\left[
\frac{3}{2}\left(\frac{h_0}{\tilde{g}}\right)^3
- \frac{1}{2}\left(\frac{h_0}{\tilde{g}}\right)^9
\right]~.
\label{half space vdW interaction energy}
\end{equation}
Here, $h_0 = 0.34~\mathrm{nm}$ is the equilibrium gap, while $\gamma = 1.5605~\mathrm{eV nm^{-2}}$ is adopted from \citet{yadav2025investigating} 
consistent with the values reported by \citet{koren2015adhesion} and \citet{wang2016atomic}.

The vdW traction acting on a point $\bx$ of the CNT surface follows from the gradient of the interaction energy
\begin{equation}
\bt_{\mathrm{vdW}}
:= -\frac{\partial \Psi_{\mathrm{vdW}}}{\partial \bx}
= -\frac{\partial \Psi_{\mathrm{vdW}}}{\partial \tilde{g}}
\frac{\partial \tilde{g}}{\partial \bx}
= t_{\mathrm{vdW}}\,\bn_\mrp~,
\label{vdW tractions}
\end{equation}
here $t_{\mathrm{vdW}}:=-\partial\Psi_{\mathrm{vdW}}/\partial\tilde{g}$ captures the sign and magnitude of the vdW traction, while $\bn_\mrp=\partial \tilde{g}/\partial \bx$ is its direction, which is given by the fixed unit normal of the rigid substrate directed toward the CNT. The spatial gradient of the vdW traction in Eq.~\eqref{vdW tractions} is given by
\begin{equation}
    \ds \frac{ \partial \bt_{\mathrm{vdW}}}{\partial \bx} = \frac{\partial t_{\mathrm{vdW}}}{\partial \tilde{g}}
\bn_\mrp\otimes\bn_\mrp = t_{\mathrm{vdW}}^\prime  \, \bn_\mrp\otimes\bn_\mrp~,
    \label{gradient of vdW traction}
\end{equation}
for $t_{\mathrm{vdW}}^\prime:= \partial t_{\mathrm{vdW}}/\partial\tilde{g}$.

\subsection{Mechanical weak form}\label{sec. 3.4}
The weak form of the quasi-static mechanical equilibrium of the CNT is described by the principle of virtual work. For an admissible variation $\delta \bx$ of the current position $\bx$, this weak form can be written as \citep{sauer2017theoretical}
\begin{equation}
G_{\mathrm{int}}  + G_{\mathrm{c}} - G_{\mathrm{ext}}=0~,~\qquad
\forall\,\delta\bx \in \mathcal{V}~,
\label{mechanical weak form}
\end{equation}
where $G_{\mathrm{int}}$, $G_{\mathrm{c}}$, and $G_{\mathrm{ext}}$ denote internal, interaction (contact), and externally applied virtual work contributions respectively. 

For Kirchhoff-Love shells, the internal virtual work is given by
\begin{equation}
\ds G_{\mathrm{int}} = \int_{\mathcal{S}_0}\frac{1}{2}\delta a_{\alpha \beta}\,\tau^{\alpha\beta} \,\mrd A + \int_{\mathcal{S}_0}\delta b_{\alpha \beta}\,M_0^{\alpha\beta}\, \mrd A~,
    \label{internal virtual work}
\end{equation}
where $\tau^{\alpha\beta}$ and $M_0^{\alpha\beta}$ denote the membrane stress resultants and bending moment resultants, respectively, see \citet{duong2017new}. The interaction traction acting on the CNT is composed of the electrostatic and vdW
contributions,
\begin{equation}
    \ds \bt_\mrc=\bt_{\mathrm{es}}+\bt_{\mathrm{vdW}}~.
    \label{net traction}
\end{equation}
Accordingly, the corresponding contact virtual work contribution becomes
\begin{equation}
\ds G_{\mathrm{c}} = -\int_{ \mathcal{S}} \delta \bx \cdot \bt_\mrc \,\mrd a~.
    \label{contact virtual work}
\end{equation}
The external virtual work contribution $G_{\mathrm{ext}}$, associated with prescribed mechanical loading can be found in \citet{sauer2017theoretical}.

\section{Isogeometric BE--FE discretization}\label{sec. 4}
This section presents the spatial discretization of the continuous electromechanical formulation introduced in Section~\ref{sec. 3}. The CNT geometry, displacement field, and surface charge density are approximated using isogeometric basis functions. The electrostatic boundary integral equation is discretized using a collocation-based BE method, and the different electrostatic discretization schemes considered in this work are introduced. The mechanical weak form is discretized by FE, with particular attention on the electrostatic and vdW contact contributions. The resulting coupled nonlinear system is solved iteratively using the Newton--Raphson method, for which the consistent linearization of the coupled residual equations is also derived.
\subsection{CNT geometry discretization and fields approximation}\label{sec. 4.1}
The CNT surface $\mathcal{S}$ is discretized into $n_{\mathrm{el}}$ surface elements $\mathcal{S}^e$ using the isogeometric analysis framework by \citet{hughes2005isogeometric}. Each surface element is associated with $n^e$ control points (nodes). 

The geometry within an undeformed element $\mathcal{S}_0^e$
and the corresponding deformed element $\mathcal{S}^e$ is interpolated as
\begin{equation}
    \ds \bX \approx \bX^h = \mN\mX_e~,\quad \bx \approx \bx^h =  \mN\mx_e~,
    \label{CNT geometry discretization}
\end{equation}
where $\mX_e$ and $\mx_e$ contain the control-point positions of $\mathcal{S}_0^e$ and $\mathcal{S}^e$, respectively. The interpolation matrix $\mN$ is defined as
\begin{equation}
\mN =
\big[N_1\,\boldsymbol{1}, N_2\,\boldsymbol{1}, \ldots, N_{n^e}\,\boldsymbol{1}\big]~,
\label{displacement shape function}
\end{equation}
where $N_I$ with $I$= 1,\,2,...,\,$n^e$, denote the nodal shape functions and $\boldsymbol{1}$ is the $3\times 3$ identity tensor. Consequently, $\mN\in\mathbb{R}^{3\times 3n^e}$. Within an element, the displacement field $\bu$ is approximated as
\begin{equation}
\ds \bu\approx\bu^h = \mN\,\muu^e~,
\label{displacement interpolation}
\end{equation}
where $\muu^e := \mx_e-\mX_e$ is the elemental displacement vector.

The singular nature of the surface charge density is accounted for in the  approximation space through the singular weighting function
\begin{equation}
S(\tilde{\xi}^1)
=
\frac{1}{\sqrt{1-(\tilde{\xi}^1)^2}}~,
\qquad -1<\tilde{\xi}^1<1~,
\label{eq:singular_weight}
\end{equation}
where $\tilde{\xi}^1$ is the normalized longitudinal coordinate defined over the entire CNT length $L$. Within an element, the charge density is approximated as
\begin{equation}
\qquad
\sigma\approx\sigma^h = \mN_\sigma\,\boldsymbol{{\sigma}}^e~,
\label{eq:weighted_charge_representation}
\end{equation}
where $\boldsymbol{\sigma}^e\in\mathbb{R}^{n^e}$ contains the elemental charge-density degrees-of-freedom. The corresponding charge-density interpolation matrix is defined as
\begin{equation}
    \ds \mN_\sigma =S({\tilde{\xi}}^{\,1})\big[N_1, N_2, \ldots, N_{n^e}\big]~.
    \label{charge field shape function}
\end{equation} 
The singular weighting therefore acts only along the longitudinal direction through $S(\tilde{\xi}^{\,1})$, while no additional singular weighting is introduced in the circumferential parametric direction $\xi^{2}$. Consequently, $\mN_\sigma\in\mathbb{R}^{1\times n^e}$.

\subsection{Boundary element method}\label{sec. 4.2}
The electrostatic boundary-integral equation is discretized using a collocation-based boundary element method. The associated quadrature schemes, together with the different charge-density discretization schemes considered in this work, are introduced in the following subsections.
\subsubsection{Collocation formulation}\label{sec. 4.2.1}
In a collocation formulation, Eq.~\eqref{Boundary integral equation} is enforced at a discrete set of observation points, referred to as collocation points \citep{brebbia1978boundary, sirtori1979general}. For each collocation point\footnote{The location of the collocation points depends on the adopted charge-density approximation. For a constant-basis formulation, the collocation points are placed within the corresponding boundary elements. For higher-order isogeometric formulations, the geometric control points are generally non-interpolatory and therefore do not, in general, provide suitable physical locations for collocation. Instead, the collocation locations are determined from the Greville abscissae associated with the underlying spline parameterization \citep{auricchio2010isogeometric,harmel2023new} and subsequently mapped onto the physical CNT surface.}, the boundary integral is evaluated over the entire CNT surface. Since $\mathcal S$ is partitioned into \(n_{\mathrm{el}}\) surface elements $\mathcal S^e$, Eq.~\eqref{Boundary integral equation} can be written as a sum of elemental contributions, 
\begin{equation}
\sum_{e=1}^{n_{\mathrm{el}}}
c_0
\int_{\mathcal{S}^e}
\sigma(\br^{\mathrm s})\,
G(\br^{\mathrm o},\br^{\mathrm s})
\,\mathrm d\mathcal{S}^e
=
\psi(\br^{\mathrm o})~,
\label{discritized BIE}
\end{equation}
where $c_0=1/(4\pi\epsilon_0)$. The boundary condition is then enforced at a set of $n_{\mathrm{c}}$ collocation points $\br_i^{\mro}$, $i=1,\ldots,n_{\mathrm{c}}$, such that
\begin{equation}
\psi(\br_i^{\mro}) = V_i~.
\end{equation}
Substituting \eqref{eq:weighted_charge_representation} into \eqref{discritized BIE} yields the global linear system
\begin{equation} 
\bA\,\boldsymbol{\sigma} - \boldsymbol{\psi}=\boldsymbol{0}~, 
\label{BEM linear equation HO} 
\end{equation}
where $\boldsymbol{\sigma}\in\mathbb{R}^{n_\mrc} $ collects the global charge-density degrees-of-freedom, $\boldsymbol{\psi}\in\mathbb{R}^{n_{\mathrm{c}}}$ contains the prescribed potentials at the collocation points, and $\bA$ is the electrostatic influence matrix. For a collocation point $\br_i^{\mro}$, the elemental contribution to $\bA$ associated with the $a$-th local charge-density degree-of-freedom is given as
\begin{equation}
\ds A_{ia}^{e} =c_0 \int_{\mathcal S^e} N_{\sigma,a}(\br^{\mathrm s}) \,G(\br_i^{\mro},\br^{\mathrm s}) \,\mathrm d\mathcal S^e~,
\label{elemental contribution to influence matrix in discrete}
\end{equation}
where $N_{\sigma,a} = S(\tilde{\xi}^{\,1})N_a$. The electrostatic influence matrix $\bA$ is obtained by assembling these elemental contributions according to the connectivity of the charge-density degrees-of-freedom. Once Eq.~\eqref{BEM linear equation HO} is solved, the resulting coefficients $\boldsymbol{\sigma}$ determine the surface charge-density distribution and, subsequently, integral quantities such as the total charge.
\subsubsection{Quadrature schemes}\label{sec. 4.2.2}
\begin{figure}[H]
\begin{center} \unitlength1cm
\begin{picture}(0,5)
\put(-7.5,0){\includegraphics[height=5cm]{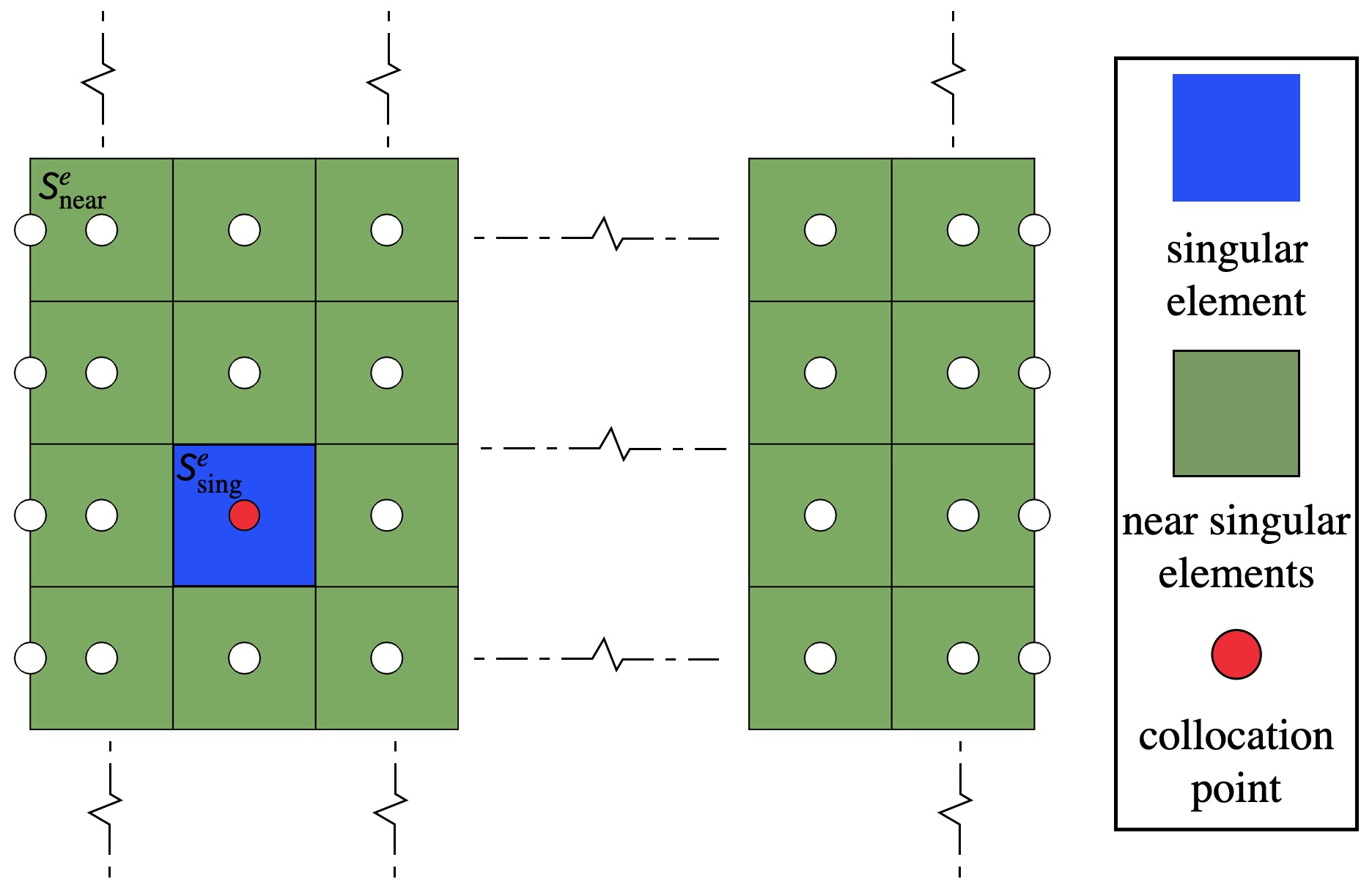}}
\put(1.5,0){\includegraphics[height=5cm]{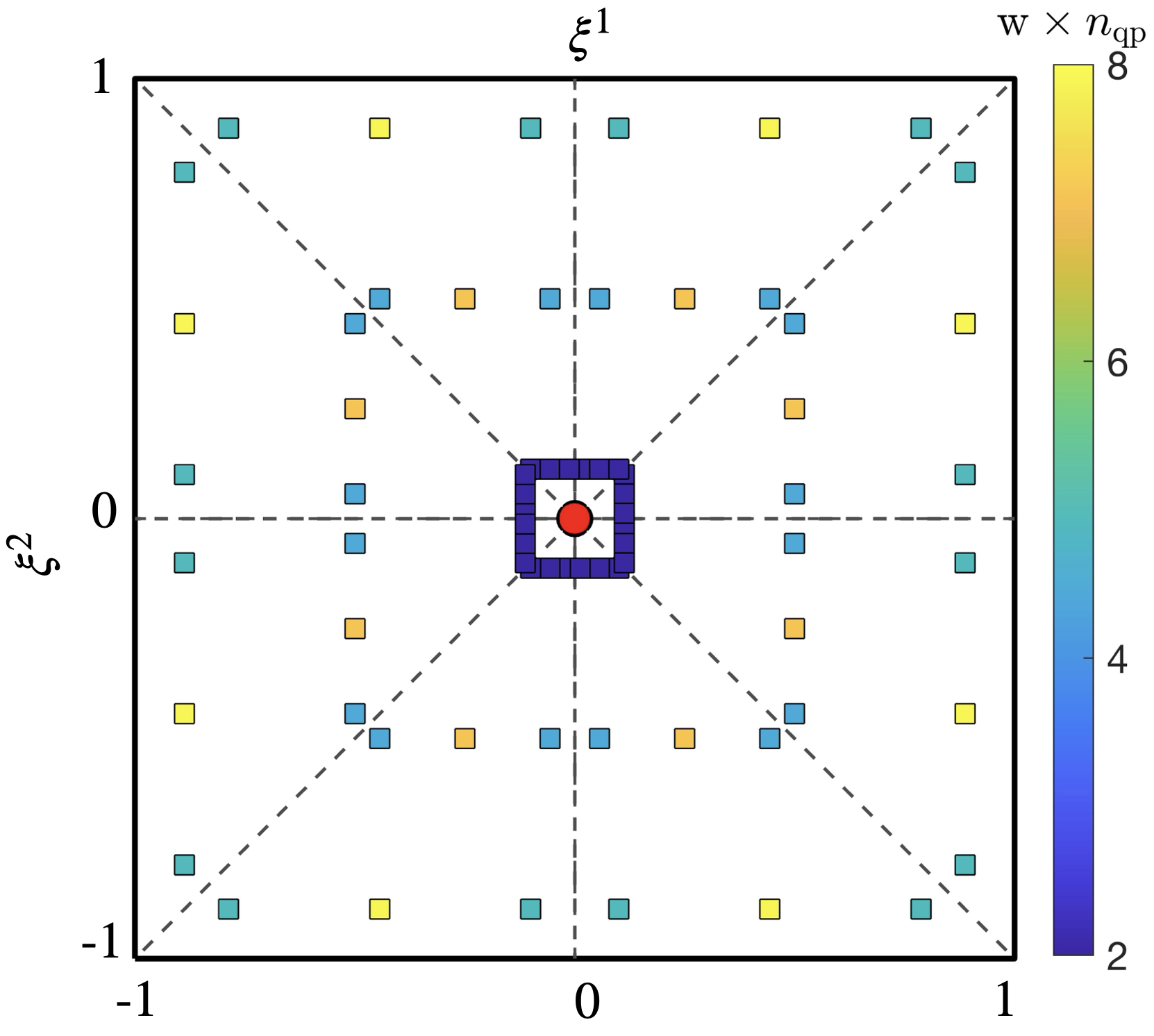}}
\put(-7.75,0){(a)}
\put(0.25,0){(b)}
\end{picture}
\caption{(a) Collocation point locations within quadratic B-spline surface elements for CNT surface meshes and (b) corresponding locations of Duffy quadrature points and weights on the element.} 
\label{Duffy_transformation}
\end{center}
\end{figure}

A Chebyshev quadrature rule, whose weights are compatible with the resulting endpoint behavior of the singular charge field, is employed for the longitudinal integration, while conventional Gauss quadrature is employed in the circumferential direction. Further, the collocation formulation also involves the singular Green's function kernel appearing in the boundary integral equation \eqref{discritized BIE}. Singular and near-singular integration situations arise when the observation point coincides with, or approaches, the source element, respectively, as illustrated in Fig.~\ref{Duffy_transformation}a. 

For the 3D Laplace kernel, the singularity is of the weak \(1/r\) type, where \(r\) denotes the distance between the observation and source points. Standard Gauss--Legendre quadrature may become inaccurate, particularly when a collocation point coincides with, or lies very close to, a quadrature point \citep{harmel2023new}. For example, if the observer/collocation point lies at the center of the source element $\mathcal{S}_\mrs^e$, i.e.,  $(\xi_s,\eta_s) = (0,0)$ in the parent domain $[-1,1] \times [-1,1]$, then standard Gauss quadrature with an odd number of points will include $(\xi,\eta) = (0,0)$, which leads to $r= 0$. To overcome this difficulty, variable-transformation techniques such as Duffy transformation \citep{duffy1982quadrature} and its extensions for near-singular and vertex-singular cases \citep{mousavi2010generalized, botha2013family} are commonly employed.

In the Duffy approach, the integration domain is subdivided such that the singular point becomes a corner of each subdomain. A coordinate transformation is then applied so that the Jacobian regularizes the weak $1/r$-type singularity. For quadrilateral elements, the element is first subdivided into triangular subdomains before applying the Duffy mapping, as shown in Fig.~\ref{Duffy_transformation}b. 

For the case in which the collocation point is located at the midpoint of an element, Fig.~\ref{Duffy_transformation}b shows the locations of the Duffy quadrature points on the reference source element together with the corresponding quadrature weights for a Gauss--Legendre rule with $\tilde{n}_{\mathrm{qp}}=3$ points in each parametric direction. Other configurations arise when the collocation point occupies different locations within the source element; the corresponding Duffy quadrature-point distributions are summarized as follows:
\begin{equation}
n_{\mathrm{qD}}^e=
\begin{cases}
8\,\tilde{n}_{\mathrm{qp}}^{2}, & \text{for center collocation points}~, \\[4pt]
4\,\tilde{n}_{\mathrm{qp}}^{2}, & \text{for edge collocation points}~,\\[4pt]
2\,\tilde{n}_{\mathrm{qp}}^{2}, & \text{for corner collocation points}~.
\end{cases}
\end{equation}

It should also be emphasized that detecting singularities solely through a condition $r<\varepsilon$ only detects collocation--quadrature coincidence and not all singular observer--element interactions. This becomes particularly evident when the quadrature rule changes, and for the collocation points located at the boundary of an element. Since standard Gauss--Legendre quadrature points lie strictly inside the parent interval, an endpoint collocation point at ${\xi}=\pm1$ will not coincide with any ordinary Gauss point. Nevertheless, the associated source-element integral remains singular. If $\br^\mro  \in \mathcal{S}^e$, then there exists a point $\br^\mrs$ within the continuous integration domain for which $r\rightarrow 0$. As a result, we consider $\br^\mro  \in \mathcal{S}_\mrs^e$ as the appropriate criterion for applying the Duffy transformation in our approach.

\subsubsection{Electrostatic discretization schemes}\label{sec. 4.2.3}

To assess the influence of the charge-density approximation on the electrostatic solution, three collocation-based boundary-integral discretization schemes are considered:
\begin{enumerate}[label=\alph*.]
\item constant-basis Duffy collocation (CBDC),
\item higher-order-basis Duffy collocation (HODC), and
\item singular-basis Duffy collocation (SBDC).
\end{enumerate}
 The schemes differ primarily in the approximation adopted for the surface charge density. In CBDC, the charge density is represented using piecewise-constant basis functions, providing a low-order reference discretization. HODC employs regular higher-order basis functions and therefore allows the influence of approximation order to be assessed while retaining a conventional, non-singular representation of the charge field. In contrast, SBDC augments the higher-order approximation with the prescribed singular weighting function in Eq.~\eqref{eq:singular_weight} for the longitudinal direction, thereby incorporating the expected physical edge singularity directly into the charge-density representation. CBDC and HODC are used as reference schemes to assess the accuracy and convergence of SBDC and to distinguish the influence of higher-order approximation from those of the explicit edge-singularity treatment. The three schemes are compared in Section~\ref{sec. 5.1} in terms of convergence, charge-density distributions, and integral electrostatic quantities.

\subsection{Discretized mechanical weak form}\label{sec. 4.3}

Substituting the geometric and displacement approximations introduced in Section~\ref{sec. 4.1} into the mechanical weak form \eqref{mechanical weak form} gives \begin{equation}
    \ds \sum_{e=1}^{n_{\mathrm{el}}} (G_{\mathrm{int}}^e  + G_{\mathrm{c}}^e - G_{\mathrm{ext}}^e) = 0~,~\qquad
\forall\,\delta\mx_e \in \mathcal{V}~, 
    \label{Discretized mechanical weak form}
\end{equation}
For KL shells, the elemental internal virtual work can be expressed as \citep{duong2017new}
\begin{equation}
G_{\mathrm{int}}^e
=
\delta\mx_e^{\mrT}\,
\mf_{\mathrm{int}}^e~,
\label{elemental contribution of internal virtual work}
\end{equation}
where
\begin{equation}
\mf_{\mathrm{int}}^e
=
\mf_{\mathrm{int}\tau}^e
+
\mf_{\mathrm{int}M}^e~,
\end{equation}
with
\begin{equation}
\mf_{\mathrm{int}\tau}^e := \int_{\mathcal S_0^e} \tau^{\alpha\beta}\,
\mN_{,\alpha}^{\mrT}\,\ba_\beta \,\mrd A~,
\label{elemental internal force vector stress}
\end{equation}
and
\begin{equation}
\mf_{\mathrm{int}M}^e := \int_{\mathcal S_0^e} M_0^{\alpha\beta}\, \mN_{;\alpha\beta}^{\mrT}\,\bn \,\mrd A~.
\label{elemental internal force vector moment}
\end{equation}
Here,
\begin{equation}
\mN_{;\alpha\beta} := \mN_{,\alpha\beta} - \Gamma_{\alpha\beta}^{\gamma}\,\mN_{,\gamma}~,
\end{equation}
where $\mN_{,\gamma}$ and $\mN_{,\alpha\beta}$ denote the first and second parametric derivatives of $\mN$, respectively.

Using
\begin{equation}
\ds \delta\bx^h = \mN\,\delta\mx_e~,
\end{equation}
the elemental interaction contribution \eqref{contact virtual work} becomes
\begin{align} 
G_{\mathrm c}^e &= -\int_{\mathcal S^e} \delta\bx^h\cdot\bt_{\mathrm c}\,
\mrd a = \delta\mx_e^{\mrT}\,\mf_{\mathrm c}^e~,
\label{contact virtual work 2}
\end{align}
where
\begin{equation}
\ds \mf_{\mathrm c}^e := -\int_{\mathcal S^e} \mN^\mrT\,\bt_{\mathrm c}\, \mrd a = -\int_{\mathcal S_0^e}\, \mN^\mrT\,\bT_{\mathrm c}\, \mrd A~,
\label{elemental contact force vector}
\end{equation}
here $\bT_{\mathrm c} := J\,\bt_{\mathrm c}$, with $\mrd a = J\,\mrd A$. Consequently the individual contribution of $\bT_{\mathrm c}$ according to \eqref{net traction} can be written as
\begin{subequations}\label{eq:traction_transformation}
\begin{align}
\bT_{\mathrm{es}}  &= J\,\bt_{\mathrm{es}}= J\,p_{\mathrm{es}}\,\bn~,
\label{eq:electrostatic_traction_transformation}\\[4pt]
\bT_{\mathrm{vdW}} &= J\,\bt_{\mathrm{vdW}} = J\,t_{\mathrm{vdW}}\,\bn_\mrp~.
\label{eq:vdW_traction_transformation}
\end{align}
\end{subequations}

The discretization of the external virtual work follows standard shell formulations; see \citet{duong2017new}. After assembly of the elemental contributions, the global mechanical weak form reads
\begin{equation}
\ds \delta\mx^\mrT \left( \mf_{\mathrm{int}} + \mf_{\mathrm c} - \mf_{\mathrm{ext}} \right) = 0,
\qquad \forall\,\delta\mx\in\mathcal V~.
\label{Discretized mechanical weak form 2}
\end{equation}

These global force vectors are obtained by the usual finite-element assembly of their corresponding elemental contributions as 
\begin{equation}
    \ds
    \mf_{\mathrm{int}} =
    \bigA_{e=1}^{n_{\mathrm{el}}}\mf_{\mathrm{int}}^e~,\quad
    \mf_{\mathrm{c}} =
    \bigA_{e=1}^{n_{\mathrm{el}}}\mf_{\mathrm{c}}^e~,\quad
    \mf_{\mathrm{ext}} =
    \bigA_{e=1}^{n_{\mathrm{el}}}\mf_{\mathrm{ext}}^e~.
    \label{forces assembled}
\end{equation}

\subsection{Coupled equations }\label{sec. 4.4}
For the unconstrained displacement degrees-of-freedom, Eq.~\eqref{Discretized mechanical weak form 2} yields the mechanical residual 
\begin{equation}
\mathbf{R}_u(\mathbf{u},\boldsymbol{\sigma})
= \mathbf{f}_{\text{int}}(\mathbf{u}) +  \mathbf{f}_{\text{c}}(\mathbf{u},\boldsymbol{\sigma} ) 
- \mathbf{f}_{\text{ext}}(\mathbf{u}) 
= \mathbf{0}~, 
\label{Eq:Ru}
\end{equation} 
where $\mathbf{u}$ is the unknown global nodal displacement vector. For the unconstrained charge degrees-of-freedom, Eq.~\eqref{BEM linear equation HO} implies
\begin{equation}
\mathbf{R}_\sigma(\mathbf{u},\boldsymbol{\sigma})
= \bA(\muu)\boldsymbol{\sigma} - \boldsymbol{\psi}
= \mathbf{0}~.
\label{Eq:Rq}
\end{equation}
The two fields $\mathbf{u}$ and $\boldsymbol{\sigma}$ are mutually coupled. The current CNT configuration determines the geometry entering the electrostatic boundary-integral operator and therefore influences the surface charge distribution. Conversely, the resulting charge density determines the electrostatic traction acting on the CNT, while the vdW traction depends on the current separation between the CNT and the substrate.

\subsection{Solution procedure and consistent linearization}\label{sec. 4.5}

The equilibrium of the coupled system is obtained by solving Eqs.~\eqref{Eq:Ru} and \eqref{Eq:Rq}, which can be written more compactly as 
\begin{equation}
    \mathbf{R}(\mathbf{\tilde{u}}) =\boldsymbol{0}~,
    \label{compact form}
\end{equation}
where the global unknown vector and the corresponding residual vector are defined as
\begin{equation}
  \mathbf{\tilde{u}} :=  \begin{bmatrix}
 \mathbf{u} \\
 \boldsymbol{\sigma}
\end{bmatrix}~, \qquad 
\mathbf{R}:=\begin{bmatrix}
 \mathbf{R}_u \\
 \mathbf{R}_\sigma
\end{bmatrix}~.
\end{equation}
Equation~\eqref{compact form} is solved iteratively with the Newton-Raphson method. Accordingly, linearization of it about the current iterate yields
\begin{equation}
    \mathbf{K}\,\Delta \mathbf{\tilde{u}} = -\mathbf{R}~,
    \label{reduced form}
\end{equation}
with the tangent matrix
\begin{equation}
\mathbf{K}:=
\begin{bmatrix}
\mathbf{K}_{uu} & \mathbf{K}_{u\sigma} \\[3pt]
\mathbf{K}_{\sigma u} & \mathbf{K}_{\sigma\sigma}
\end{bmatrix}
=
\begin{bmatrix}
\displaystyle \frac{\partial \mathbf{R}_u}{\partial \mathbf{u}} &
\displaystyle \frac{\partial \mathbf{R}_u}{\partial \boldsymbol{\sigma}} \\[8pt]
\displaystyle \frac{\partial \mathbf{R}_\sigma}{\partial \mathbf{u}} &
\displaystyle \frac{\partial \mathbf{R}_\sigma}{\partial \boldsymbol{\sigma}}
\end{bmatrix}~.
\label{consistent equation}
\end{equation}

In the absence of external loading, the first block of the stiffness matrix contains
\begin{equation}
\mathbf{K}_{uu} = \mathbf{K}_{\text{el}}
+ \mK_\mrc~,
\label{mechanical block}
\end{equation}
where $\mK_\mrc = \partial \mathbf{f}_{\text{c}}/\partial \mathbf{u}$ and $\mathbf{K}_{\text{el}}=\partial \mathbf{f}_{\text{int}}/\partial \mathbf{u}$ denote the interaction and elastic tangent contributions, respectively. The elastic stiffness matrix $\mathbf{K}_{\text{el}}$ follows from the isogeometric shell formulation of  \citet{duong2017new}. The corresponding elastic material parameters are taken from \citet{mokhalingam2024continuum} and listed in Table~\ref{tab:elastic properties}.
\newline
\begin{table}[H]
    \centering
    \caption{Elastic material parameters of the CNTs.}
    \label{tab:elastic properties}
\begin{tabular}{c l c c}
\hline
\textbf{Symbol} & \textbf{Material parameter} & \textbf{Value} & \textbf{Unit} \\
\hline
$\lambda$   & Lamé's first parameter  & 48.27 & $\mathrm{nN/nm}$ \\
$\mu$ & Shear modulus  & 131.42 & $\mathrm{nN/nm}$  \\
$c_{\mathrm b}$ & Bending stiffness    & 0.354 & $\mathrm{nN\,nm}$ \\
\hline
\end{tabular}
\end{table}

The corresponding elemental contribution to the interaction tangent matrix is obtained by linearizing Eq.~\eqref{elemental contact force vector} with respect to $\muu^e$, yielding
\begin{equation}
\mk_\mrc^e = \mk_{\mathrm{es}}^e + \mk_{\mathrm{vdW}}^e~,
    \label{linearized form of contact force vector}
\end{equation}
where the elemental electrostatic contribution is
\begin{equation}
\mk_{\mathrm{es}}^{e}
=
-\int_{\mathcal{S}_{0}^e}
\mN^\mathrm{T}\,
\frac{\partial \bT_{\mathrm{es}}}{\partial \muu^e}
\,\mathrm{d}A~,
\label{elemental electric tangent stiffness}
\end{equation}
and the elemental vdW contribution is
\begin{equation}
\mk_{\mathrm{vdW}}^e
=
-\int_{\mathcal{S}_{0}^e}
\mN^\mathrm{T}\,
\frac{\partial \bT_{\mathrm{vdW}}}{\partial \muu^e}
\,\mathrm{d}A~.
\label{elemental vdW tangent stiffness matrix}
\end{equation}

The electrostatic traction $\bT_{\mathrm{es}}$ depends on both the displacement and charge-density degrees-of-freedom. When determining the tangent matrix $\mk_{\mathrm{es}}^e$, the charge-density field is held fixed, implying $\delta p_{\mathrm{es}}=0$. Thus, the partial derivative of $\bT_{\mathrm{es}}$ with respect to the displacement degrees-of-freedom is given by
\begin{equation}
\frac{\partial \bT_{\mathrm{es}}}{\partial \muu^e}
=
\frac{\partial \bT_{\mathrm{es}}}{\partial J}
\frac{\partial J}{\partial \muu^e} + \frac{\partial \bT_{\mathrm{es}}}{\partial \bn}
\frac{\partial \bn}{\partial \muu^e}~,
\label{traction variation with displacement vector}
\end{equation}
where the required geometric sensitivities are given by \citet{sauer2014computational} as
\begin{equation}
 \ds \frac{\partial J}{\partial \muu^e}= J \,\ba^\alpha\cdot \, \mN_{,\alpha}~,
 \label{linearization of J}
\end{equation}
and 
\begin{equation}
 \ds \frac{\partial \bn}{\partial \muu^e}= - (\ba^\alpha \otimes \bn) \, \mN_{,\alpha}~.
 \label{linearization of n}
\end{equation}
From Eq.~\eqref{eq:electrostatic_traction_transformation}, the derivatives $\partial \bT_{\mathrm{es}}/\partial J =  p_{\mathrm{es}}\, \bn$ and $\partial \bT_{\mathrm{es}}/\partial \bn = J \,p_{\mathrm{es}}\, \boldsymbol{1}$ are obtained. Consequently, Eq.~\eqref{traction variation with displacement vector} becomes
\begin{equation}
\frac{\partial \bT_{\mathrm{es}}}{\partial \muu^e}
= p_{\mathrm{es}}\, J\, \Big( \bn \otimes \ba^\alpha -  \ba^\alpha \otimes \bn  \Big)\,\mN_{,\alpha}~,
\label{variation of electrostatic traction with nodal dof}
\end{equation}
 Substituting Eq.~\eqref{variation of electrostatic traction with nodal dof} into Eq.~\eqref{elemental electric tangent stiffness}, the elemental electrostatic tangent matrix becomes
\begin{equation}
 \ds   \mk_{\mathrm{es}}^{e} = -\int_{\mathcal{S}_{ 0}^e} p_{\mathrm{es}}\,J\,\mN^\mathrm{T}\, \Big( \bn \otimes \ba^\alpha -  \ba^\alpha \otimes \bn  \Big)\,\mN_{,\alpha} \,\mathrm{d}A~.
\end{equation}
The elemental vdW tangent matrix $\mk_{\mathrm{vdW}}^e$ is determined analogously. Following \citet{sauer2013computational}, differentiation of Eq.~\eqref{eq:vdW_traction_transformation} with respect to the elemental displacement degrees-of-freedom yields
\begin{equation}
\ds \frac{\partial \bT_{\mathrm{vdW}}}{\partial \muu^e} =
 \bt_{\mathrm{vdW}}\frac{\partial J}{\partial \muu^e} + J\frac{\partial \bt_{\mathrm{vdW}}}{\partial \muu^e} =\bt_{\mathrm{vdW}}\frac{\partial J}{\partial \muu^e} + J\frac{\partial \bt_{\mathrm{vdW}}}{\partial \bx}\frac{\partial \bx}{\partial \muu^e}~,
\label{vdW traction derivative with elemental displacement dofs}
\end{equation}
where $\partial\bx/\partial\muu^e=\mN$. Using Eqs.~\eqref{linearization of J} and \eqref{gradient of vdW traction}, this expression simplifies to
\begin{equation}
\ds \frac{\partial \bT_{\mathrm{vdW}}}{\partial \muu^e} = J\,\Big[t_{\mathrm{vdW}} (\bn_{\mrp}\otimes \ba^\alpha)\,\mN_{,\alpha} + t_{\mathrm{vdW}}^\prime \,(\bn_\mrp \otimes \bn_\mrp)\,\mN\Big]~.
\label{vdW traction derivative with elemental displacement dofs 2}
\end{equation}
Finally, the elemental vdW tangent matrix is obtained by substituting Eq.~\eqref{vdW traction derivative with elemental displacement dofs 2} into Eq.~\eqref{elemental vdW tangent stiffness matrix},
\begin{equation}
\mk_{\mathrm{vdW}}^e
=
-\int_{\mathcal{S}_{0}^e}
J\,\mN^\mathrm{T}
\Big[
t_{\mathrm{vdW}}(\bn_{\mrp}\otimes\ba^\alpha)\,\mN_{,\alpha}
+
t_{\mathrm{vdW}}^\prime(\bn_\mrp\otimes\bn_\mrp)\,\mN
\Big]\,\mathrm{d}A~.
\label{elemental vdW tangent stiffness matrix 2}
\end{equation}
The elemental contribution to the mechano-electrical coupling block, $\mK_{u\sigma}=\partial\mR_{u}/\partial\boldsymbol{\sigma}^e$ is given by
\begin{equation}
\mk_{u\sigma}^e
=
\frac{\partial \mf_{\mathrm{c}}^e}{\partial \boldsymbol{\sigma}^e}
=
-\int_{\mathcal{S}_{ 0}^e}
\mN^\mathrm{T}\,
\frac{\partial \bT_{\mathrm{es}}}{\partial \boldsymbol{\sigma}^e}
\,\mathrm{d}A~,
\label{elemental charge displacement coupled stiffness matrices}
\end{equation}
where the electrostatic traction sensitivity is
\begin{equation}
\frac{\partial \bT_{\mathrm{es}}}{\partial \boldsymbol{\sigma}^e}
=
\frac{\sigma}{\epsilon_0}\,J\,\bn\,\mN_\sigma~ .
\end{equation}

A BE collocation equation is inherently nonlocal, since every collocation-point/source-element pair contributes to the residual. Moreover, when the collocation surface deforms, the linearization of the Green’s function contains contributions from both the source-point and collocation-point kinematics.
The electrical residual associated with the $i^{\mathrm{th}}$ collocation
point is written as
\begin{equation}
\ds    \ds R_{\sigma,i} = \sum_{e=1}^{n_{\mathrm{el}}} R_{\sigma,i}^{e} - \psi_i~,
\label{eq:R_sigma_i_assembly}
\end{equation}
where the contribution from source element $e$ is
\begin{equation}
 \ds   R_{\sigma,i}^{e} =  c_0 \int_{\mathcal{S}_{ 0}^{e}} G_i\,\sigma\,J \,\mrd A~.
\label{eq:R_sigma_i_element}
\end{equation}
Here, $G_i$ denotes the electrostatic Green's function evaluated between the $i^{\mathrm{th}}$ collocation point and a source point on element $e$. The corresponding local tangent contribution of electromechanical coupling block is
\begin{equation}
   \ds \mK_{\sigma u,i}^{e} = \frac{\partial R_{\sigma,i}^{e}}{\partial \muu}  = c_0 \int_{\mathcal{S}_{ 0}^{e}} \sigma \left[ J\,\frac{\partial G_i}{\partial \muu} + G_i\,\frac{\partial J}{\partial \muu}\right] \mrd A~.
\label{eq:Ksu_ie_def}
\end{equation}
Since the Green's function depends on both the current collocation-point
position $\bx_i$ and the current source-point position $\bx$,
\begin{equation}
\ds    G_i = G( \bx_i-\bx)~,
\end{equation}
its derivative follows from the chain rule as
\begin{equation}
    \frac{\partial G_i}{\partial \muu}
    =
   \frac{\partial G_i}{\partial \bx_i}\cdot
    \frac{\partial \bx_i}{\partial \muu}
    +
\frac{\partial G_i}{\partial \bx}\cdot
    \frac{\partial \bx}{\partial \muu}~.
\label{eq:dG_global}
\end{equation}
Since the motion of the collocation and source points depends only on the structural degrees-of-freedom of their respective elements, a connectivity operator $\mM^e$ is introduced to map the global displacement vector to the corresponding elemental displacement vector,
\begin{equation}
    \ds \muu^e = \mM^e \,\muu~.
    \label{elemental to global displacment dof mapping}
\end{equation}
Accordingly,
\begin{equation}
    \ds  \frac{\partial \bx}{\partial \muu} = \frac{\partial \bx}{\partial \muu^e}\frac{\partial \muu^e}{\partial \muu} = \mN\, \mM^e~,
    \label{derivative of position w.r.t global disp. dof}
\end{equation}
while for the collocation point, 
\begin{equation}
    \ds  \frac{\partial \bx_i}{\partial \muu} = \mN_i\, \mM^{e_i}~,
    \label{derivative of position w.r.t global disp. dof 2}
\end{equation}
where $\mN_i$ denotes the displacement interpolation matrix evaluated at the collocation point and $e_i$ denotes the element associated with that point. Substitution of \eqref{derivative of position w.r.t global disp. dof} and \eqref{derivative of position w.r.t global disp. dof 2} into \eqref{eq:dG_global} gives
\begin{equation}
 \ds   \frac{\partial G_i}{\partial \muu} = \frac{\partial G_i}{\partial \bx_i}\cdot \mN_i\,\mM^{e_i} + \frac{\partial G_i}{\partial \bx}\cdot \mN\,\mM^{e}~.
\label{eq:dG_global 2}
\end{equation}
Introducing
\begin{equation}
\ds \bg:=\bx_i-\bx,\qquad\text{and}\qquad\bg^\ast:=\bx_i-\bx^\ast~,
 \label{distance vector between obs. ans source point} 
\end{equation}
the gradients of the Green’s function with respect to the collocation and source coordinates are given as
\begin{equation}
\ds \frac{\partial G_i}{\partial \bx_i} = -\frac{\bg}{\|\bg\|^3} + \frac{\bg^\ast}{\|\bg^\ast\|^3}~,\qquad\text{and}\qquad \frac{\partial G_i}{\partial \bx} = \frac{\bg}{\|\bg\|^3} - \mR \frac{\bg^\ast}{\|\bg^\ast\|^3}~.
\label{eq:grad_G_obs and grad_G_src}
\end{equation}
Using Eq.~\eqref{elemental to global displacment dof mapping}, the derivative of the surface Jacobian becomes
\begin{equation}
    \ds  \frac{\partial J}{\partial \muu} = \frac{\partial J}{\partial \muu^e}\mM^e~.
    \label{derivative of surface jacobian}
\end{equation}
Substituting \eqref{linearization of J} into \eqref{derivative of surface jacobian} yields
\begin{equation}
    \ds  \frac{\partial J}{\partial \muu} = J \,\ba^\alpha \cdot \mN_{,\alpha}\,\mM^e~.
    \label{derivative of surface jacobian 2}
\end{equation}

Substituting \eqref{eq:dG_global 2} and \eqref{derivative of surface jacobian 2} into \eqref{eq:Ksu_ie_def} yields
\begin{equation}
 \ds   \mK_{\sigma u,i}^{e} = c_0   \int_{\mathcal{S}_{ 0}^{e}}  \sigma\,J\,  \left[   \frac{\partial G_i}{\partial \bx_i}\cdot \mN_i\,\mM^{e_i} +  \frac{\partial G_i}{\partial \bx}\cdot \mN\,\mM^{e} + G_i \, \ba^\alpha \cdot \mN_{,\alpha}\,\mM^e \right] \mrd A~.
\label{eq:Ksu_ie_def 2}
\end{equation}

The complete contribution to the $i^{\mathrm{th}}$ row of the electromechanical coupling block is obtained by summing over all source elements,
\begin{equation}
\ds \mK_{\sigma u,i} = \sum_{e=1}^{n_{\mathrm{el}}} \mK_{\sigma u,i}^{e}~.
\label{eq:Ksu_row_assembly}
\end{equation}
The global coupling block is then obtained by stacking the contributions from all electrical collocation equations,
\begin{equation}
\ds    \mK_{\sigma u} =
    \begin{bmatrix}
        \mK_{\sigma u,1} \\
        \mK_{\sigma u,2} \\
        \vdots \\
        \mK_{\sigma u,n_{\sigma}}
    \end{bmatrix}.
\label{eq:Ksu_global}
\end{equation}
Finally, the purely electrical tangent block follows directly from the discretized electrostatic residual, Eq.~\eqref{Eq:Rq}, as 
\begin{equation}
\ds \mathbf{K}_{\sigma\sigma}:=\frac{\partial\mathbf{R}_\sigma}{\partial\boldsymbol{\sigma}} = \bA~.
\end{equation}
Thus, the BE method influence matrix itself constitutes the electrical Newton-Raphson tangent block.

\section{Results and discussion}\label{sec. 5}
This section evaluates the electrostatic and electromechanical performance of the proposed formulation. The electrostatic behavior is first examined through convergence studies for a representative CNT and subsequently compared with Jackson's analytical approximation for selected CNT geometries in the underformed configuration. The coupled electromechanical response is then validated against available molecular dynamics results, followed by an investigation of the switching behavior of representative CNTs. Finally, a parameter study is performed to assess the influence of CNT geometry, slenderness ratio $\Lambda$, and operating gap on the switching response. 

The CNT geometries considered in these investigations are summarized in Table~\ref{tab:CNT_length_slenderness_selected}, including their radii $R$, lengths $L$, and corresponding slenderness ratios $\Lambda=L/R$. Three armchair CNTs: (7,7), (9,9), and (10,10), are considered, with their respective radii denoted by $R_1$, $R_2$, and $R_3$. The lengths of CNTs are determined by selecting integer numbers of zigzag unit cells such that the resulting slenderness ratios closely match the chosen values. The operating gaps $g_i$, defined as the minimum distances between the CNT surface and the grounded conducting substrate in the undeformed configuration, are prescribed as $g_1=1\,\mathrm{nm}$, $g_2=2\,\mathrm{nm}$, and $g_3=3\,\mathrm{nm}$.
\newline

\begin{table}[H]
    \centering
    \caption{Geometric parameters of the CNTs. All dimensions are in nm.}
    \label{tab:CNT_length_slenderness_selected}
    \small
    \setlength{\tabcolsep}{3.5pt}
    \renewcommand{\arraystretch}{1.1}

    \begin{tabular}{c|c|ccccccc}
        \hline
        \multirow{2}{*}{CNT}
        & \multirow{2}{*}{$R$}
        & \multicolumn{7}{c}{$L$} \\
        
        \cline{3-9}
        
        &
        & \(\Lambda \approx 30\)
        & \(\Lambda \approx 35\)
        & \(\Lambda \approx 40\)
        & \(\Lambda \approx 45\)
        & \(\Lambda \approx 50\)
        & \(\Lambda \approx 55\)
        & \(\Lambda \approx 60\) \\
        \hline

        \((7,7)\)
        & 0.467
        & \underline{14.034}
        & 16.454
        & 18.874
        & 21.051
        & 23.350
        & 25.648
        & 28.068 \\

        \((9,9)\)
        & 0.600
        & 18.389
        & 21.051
        & 24.439
        & 27.100
        & 30.485
        & 33.150
        & 36.053 \\

        \((10,10)\)
        & 0.667
        & \underline{20.809}
        & 23.228
        & 27.100
        & 30.001
        & 33.875
        & 36.779
        & 40.167 \\
        \hline
    \end{tabular}
\end{table}

Two representative CNT geometries, identified by the underlined entries in Table~\ref{tab:CNT_length_slenderness_selected}, are selected for validation, namely a (7,7) CNT of length $14.034~\mathrm{nm}$ and a (10,10) CNT of length $20.809~\mathrm{nm}$, hereafter referred to as CNT~1 and CNT~2, respectively. These configurations are chosen based on the availability of reference molecular dynamics results for their electrostatic and electromechanical responses.
\subsection{Electrostatic convergence}\label{sec. 5.1}
The electrostatic convergence study is performed for the undeformed CNT~1, positioned at the initial gap $g_1$ above the grounded conducting half-space and maintained at an applied potential of $+1~\mathrm{V}$. Under these conditions, the convergence characteristics of the three BIE discretization schemes CBDC, HODC, and SBDC, are examined through successive mesh refinement. The assessment considers the convergence of the total induced charge, the circumferentially averaged charge density at the central cross-section, and the axial distribution of the charge density along the CNT. The behavior is investigated using biquadratic NURBS surface elements ($p=2$). The regular boundary integrals are evaluated using Gauss quadrature with order $p+1$, while the Duffy-transformed singular integrals are evaluated using $\tilde{n}_{\mathrm{qp}}=3$ quadrature points in each transformed direction. These approximation and quadrature orders are kept fixed throughout the convergence study so that the observed changes in the electrostatic solution can be attributed primarily to $h$-refinement and the adopted charge-density approximation. The selected values $p=2$ and $\tilde{n}_{\mathrm{qp}}=3$ were found through preliminary numerical checks to provide sufficiently accurate and stable integration.

\begin{figure}[H]
\begin{center}
\unitlength1cm
\begin{picture}(0,6)
\put(-8.45,0){\includegraphics[height=5.95cm]{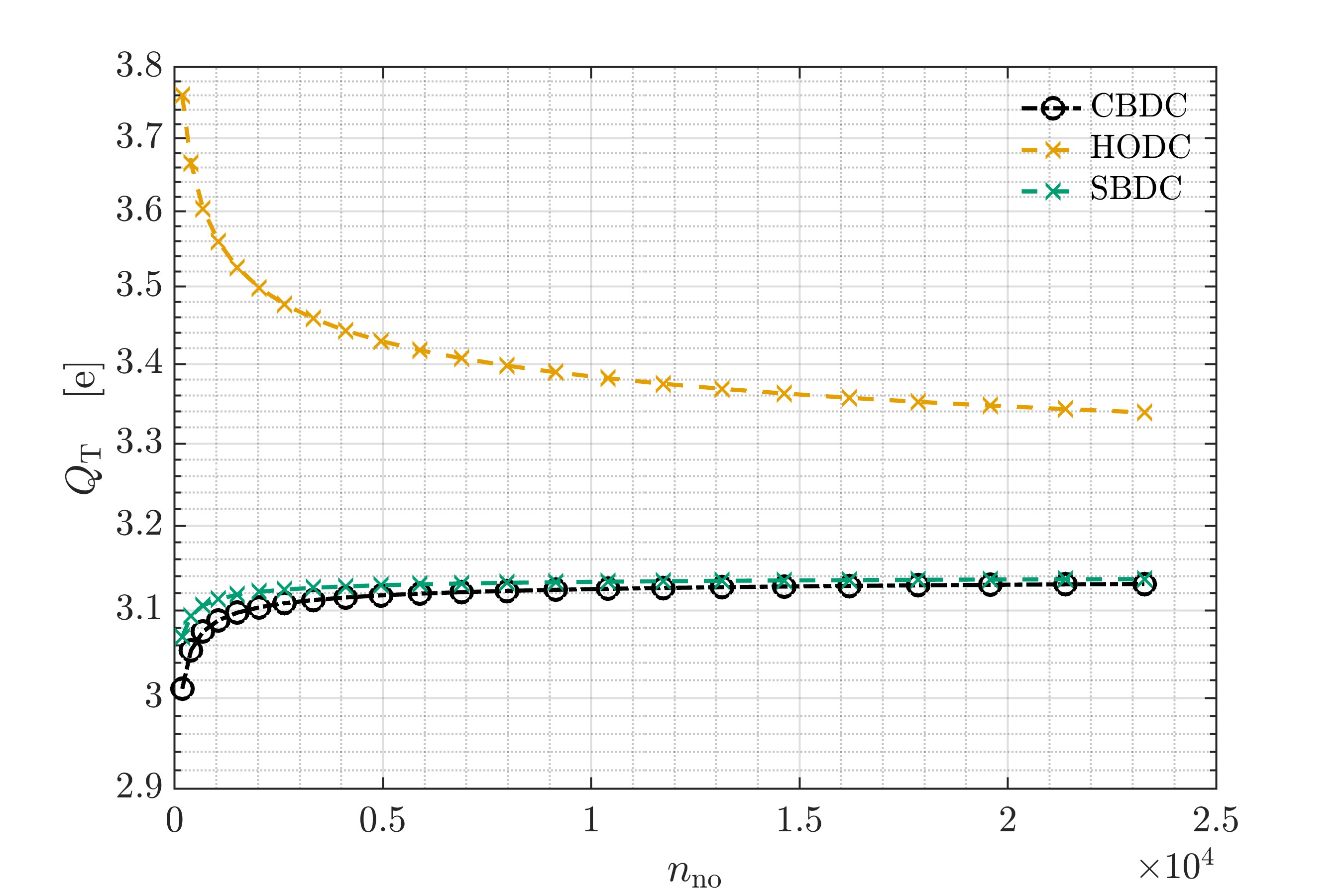}}
\put(-0.23,0){\includegraphics[height=5.95cm]{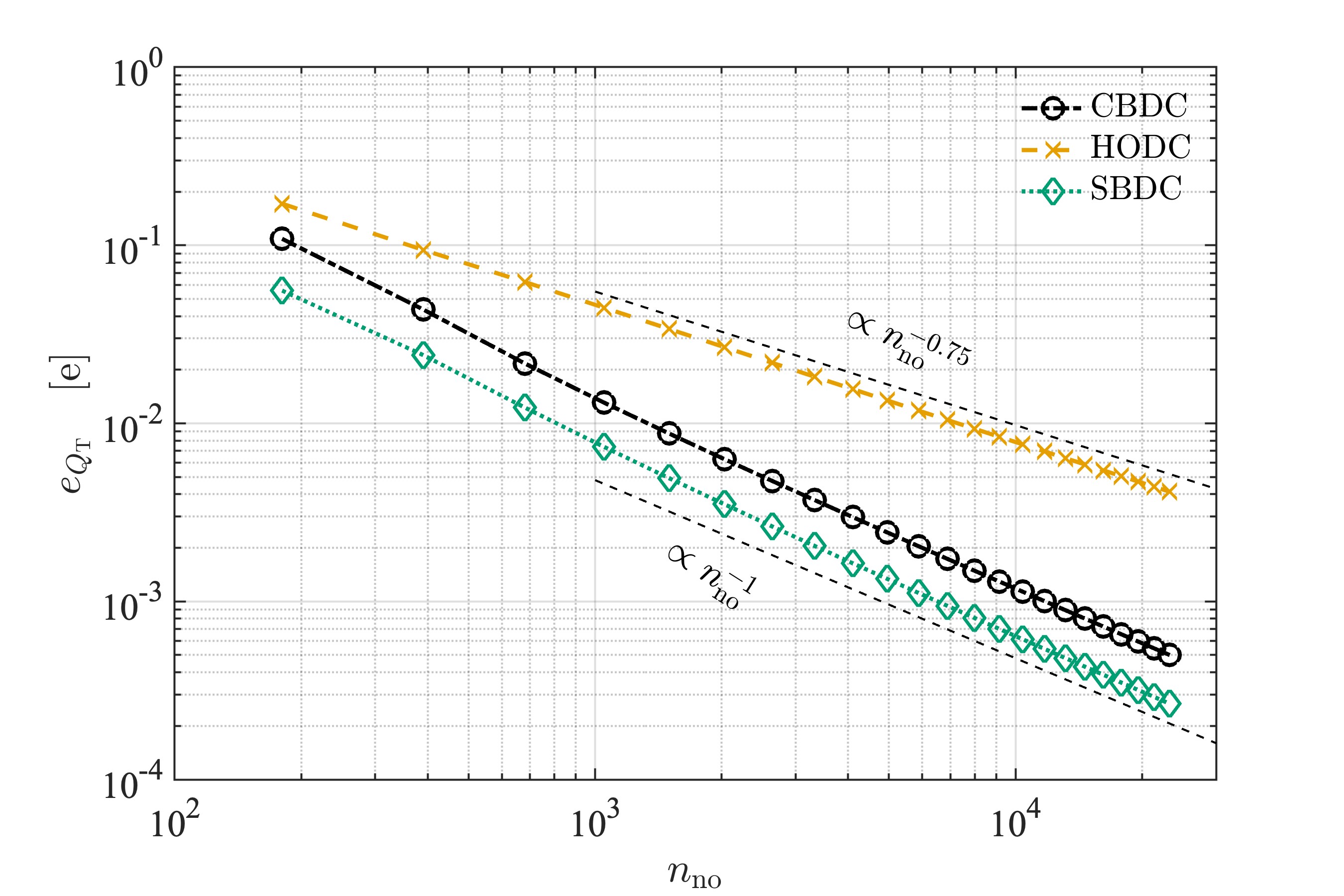}}
\put(-8,0){(a)}
\put(0,0){(b)}
\end{picture}
\caption{Electrostatic mesh convergence of the total charge $Q_\mrT$ induced on CNT~1 surface: (a) total charge and (b) corresponding error between successive refinement levels. }
\label{convergence of total charge}
\end{center}
\end{figure}

\begin{figure}[H]
\begin{center}
\unitlength1cm
\begin{picture}(0,6)
\put(-8.45,0){\includegraphics[height=5.95cm]{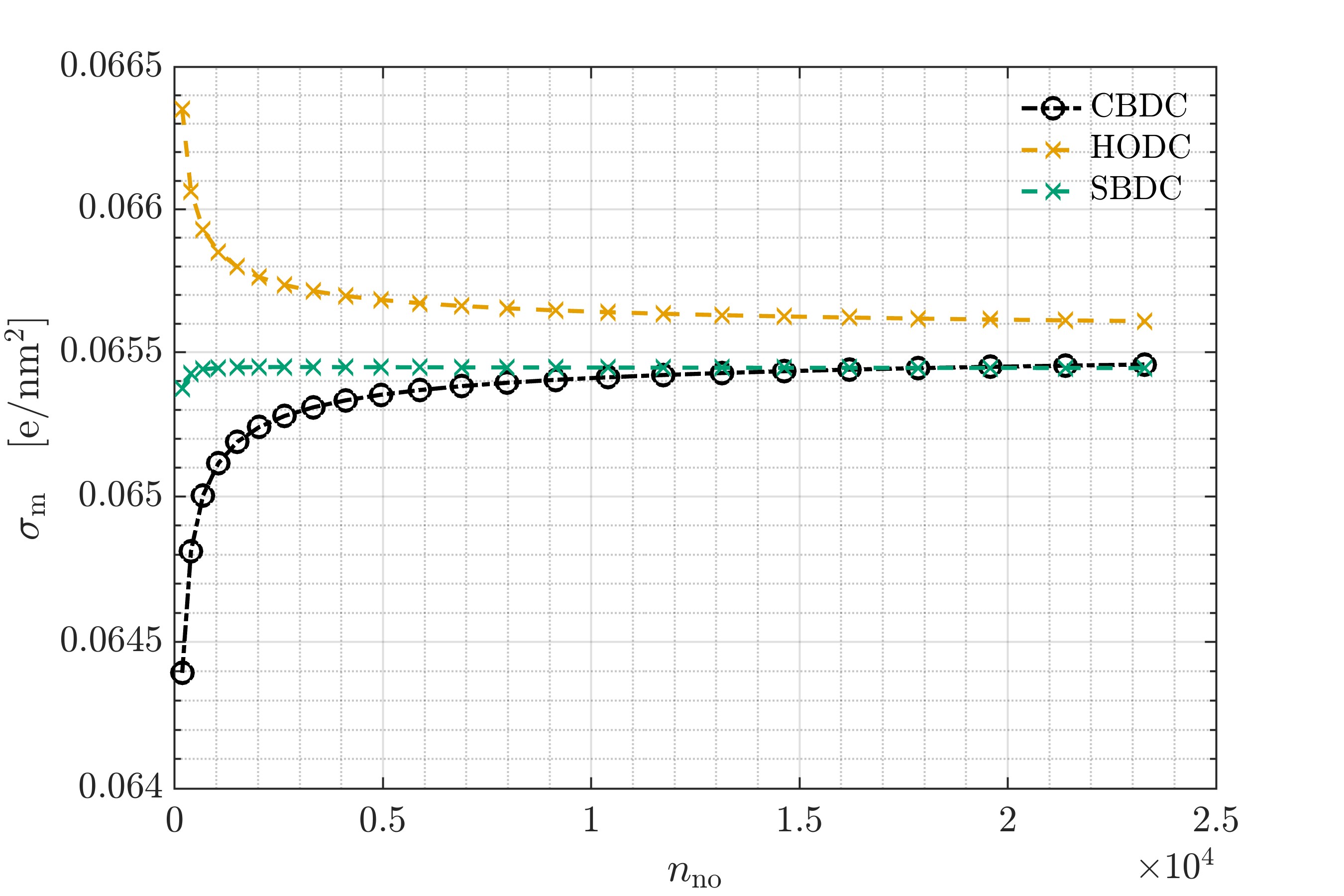}}
\put(-0.23,0){\includegraphics[height=5.95cm]{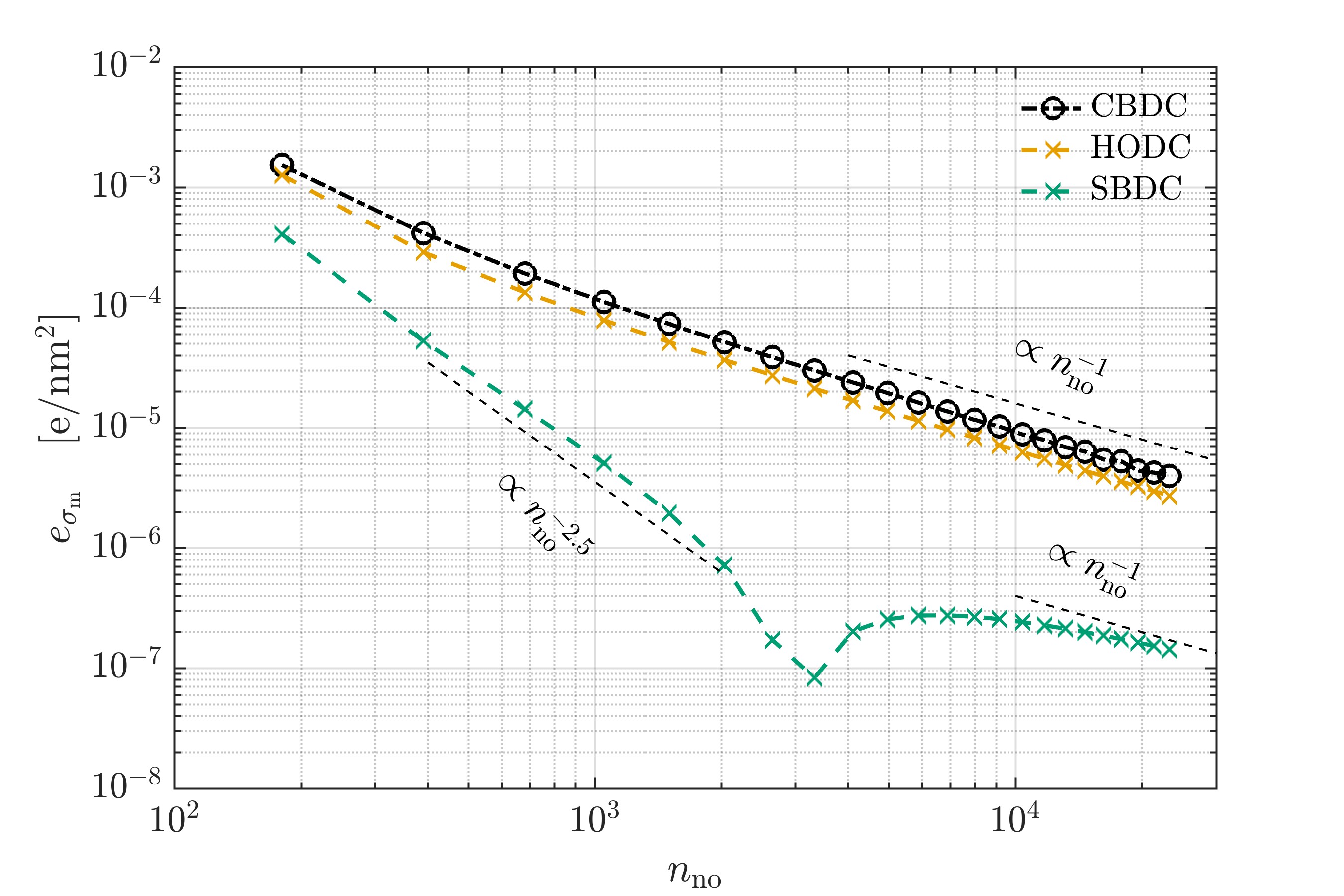}}
\put(-8,0){(a)}
\put(0,0){(b)}
\end{picture}
\caption{Electrostatic mesh convergence of the circumferentially averaged surface charge density at the central cross-section of CNT~1: (a) charge density and (b) corresponding error between successive refinement levels.}
\label{convergence of charge density at the central postion}
\end{center}
\end{figure}

 Figures~\ref{convergence of total charge}a and \ref{convergence of charge density at the central postion}a show the convergence of the total induced charge $Q_\mrT$ and the circumferentially averaged charge density at the central cross-section $\sigma_{\mrm}$, respectively, with increasing number of nodes $n_{\mathrm{no}}$. Since no closed-form solution is available for the finite CNT geometry considered here, convergence is further assessed by monitoring the differences in these quantities between successive mesh refinements. The corresponding measures, namely the difference in total induced charge $e_{\mathrm{Q_\mrT}}$ and the difference in central cross-sectional average charge density $e_{\sigma_\mathrm{m}}$, are presented in Figs.~\ref{convergence of total charge}b and \ref{convergence of charge density at the central postion}b, respectively.

Figure~\ref{convergence of total charge}a shows an asymptotic trend in the total induced charge with increasing mesh refinement for all three BIE discretization schemes. The CBDC and SBDC schemes approach their respective limiting values from below, whereas HODC scheme approaches its limiting value from above. HODC scheme predicts a higher total charge than the other two formulations. The corresponding successive-refinement differences $e_{\mathrm{Q_\mrT}}$ are presented in Fig.~\ref{convergence of total charge}b. Both CBDC and SBDC scheme exhibit linear convergence rates, whereas HODC scheme follows $\mathcal{O}(n_{\mathrm{no}}^{-0.75})$. These results indicate that the constant and singularly weighted basis formulations provide a more systematic reduction of charge errors under mesh refinement.

Figure~\ref{convergence of charge density at the central postion}a shows that the circumferentially averaged charge density at the central cross-section, $\sigma_{\mrm}$, approaches an asymptotic value for all three formulations with increasing mesh refinement. The corresponding successive-refinement differences $e_{\sigma_\mathrm{m}}$, presented in Fig.~\ref{convergence of charge density at the central postion}b, reveal distinct convergence rates. Initially, SBDC scheme exhibits superquadratic convergence rate, and at finer discretizations it exhibits linear convergence as the other two scheme. However, SBDC is over one order more accurate than the other two schemes.

\begin{figure}[H]
\begin{center} \unitlength1cm
\begin{picture}(0,12)
\put(-7.7,6){\includegraphics[height=48mm]{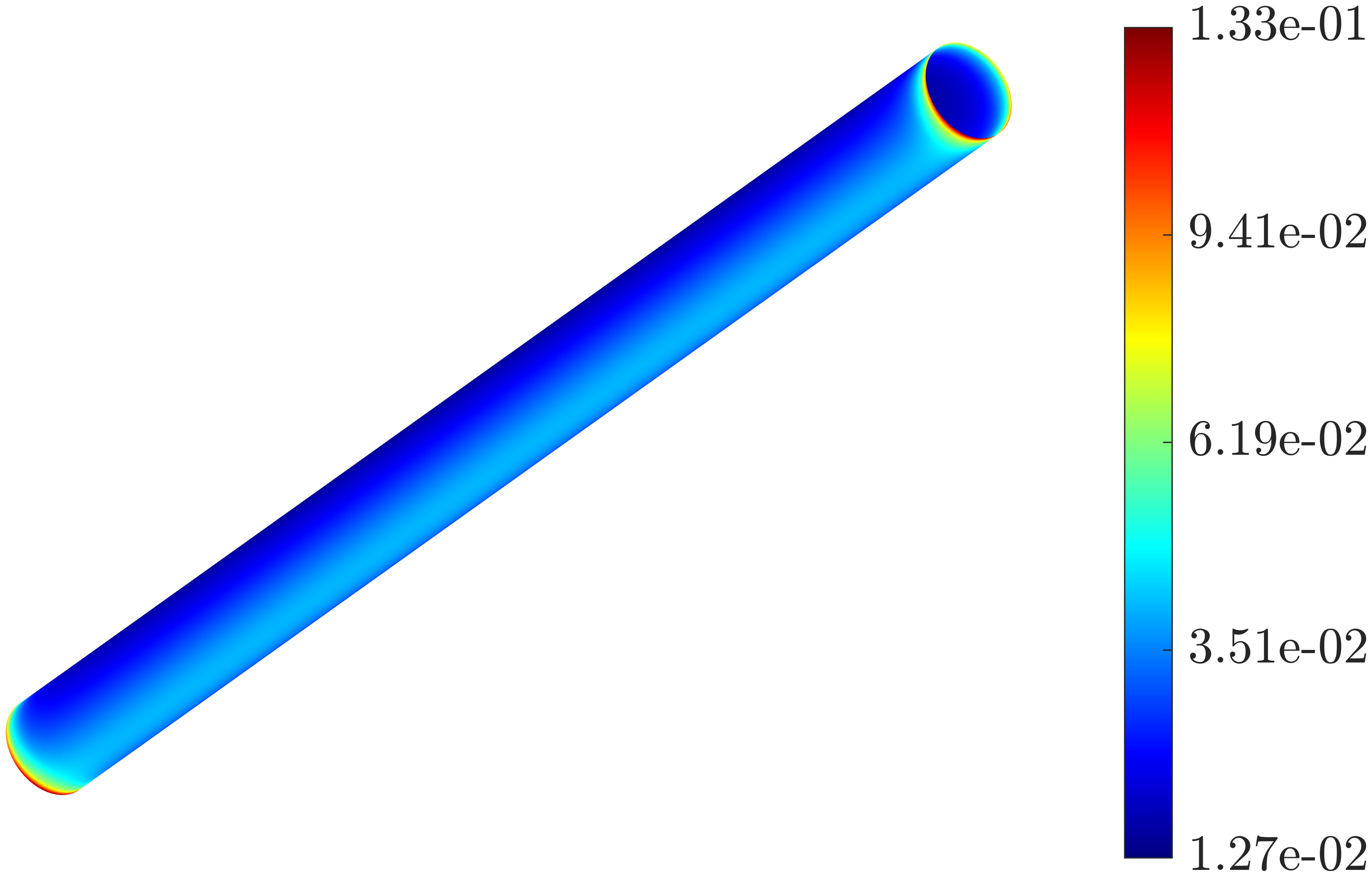}}
\put(0.4,6){\includegraphics[height=52.5mm]{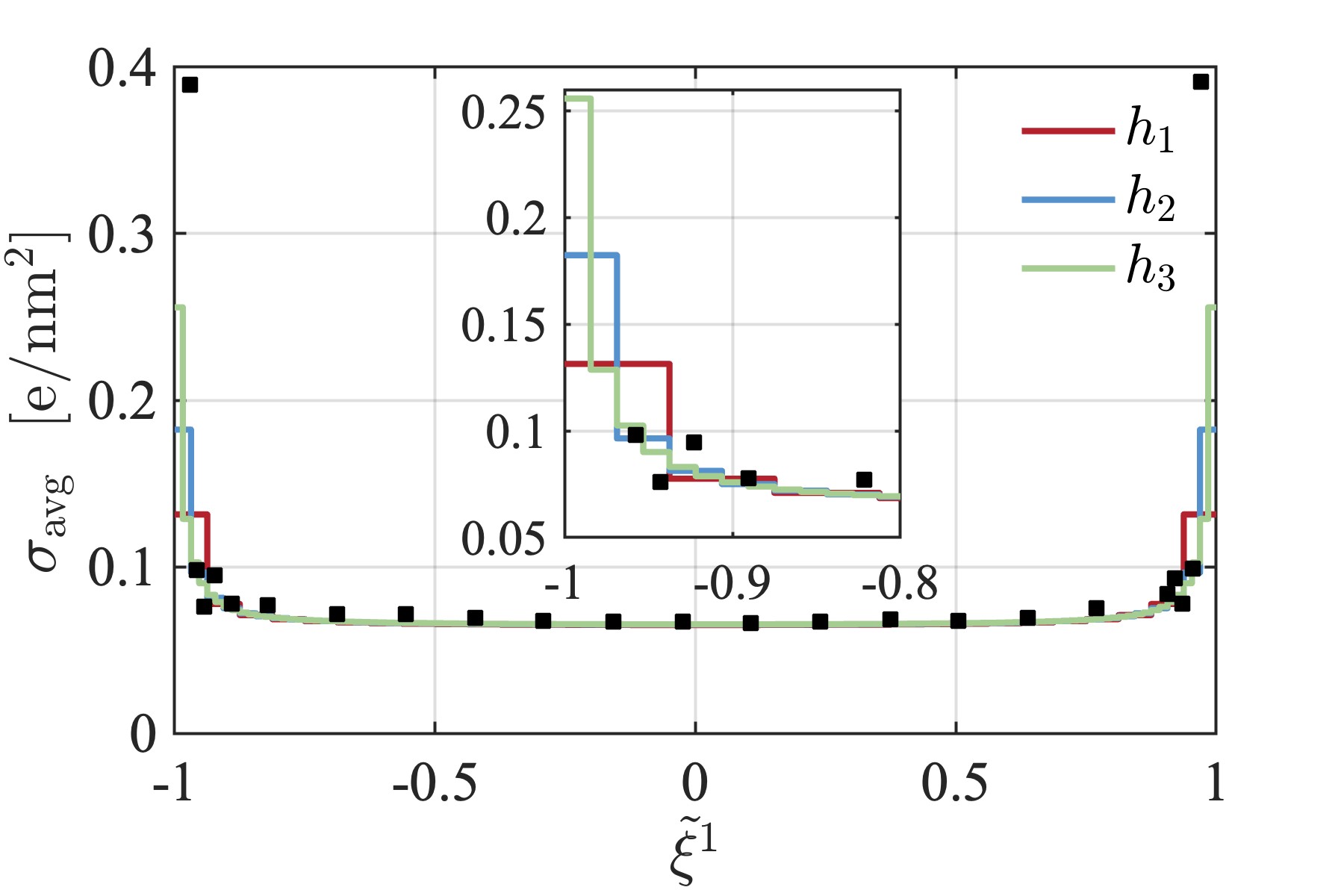}}
\put(-7.7,0){\includegraphics[height=52.5mm]{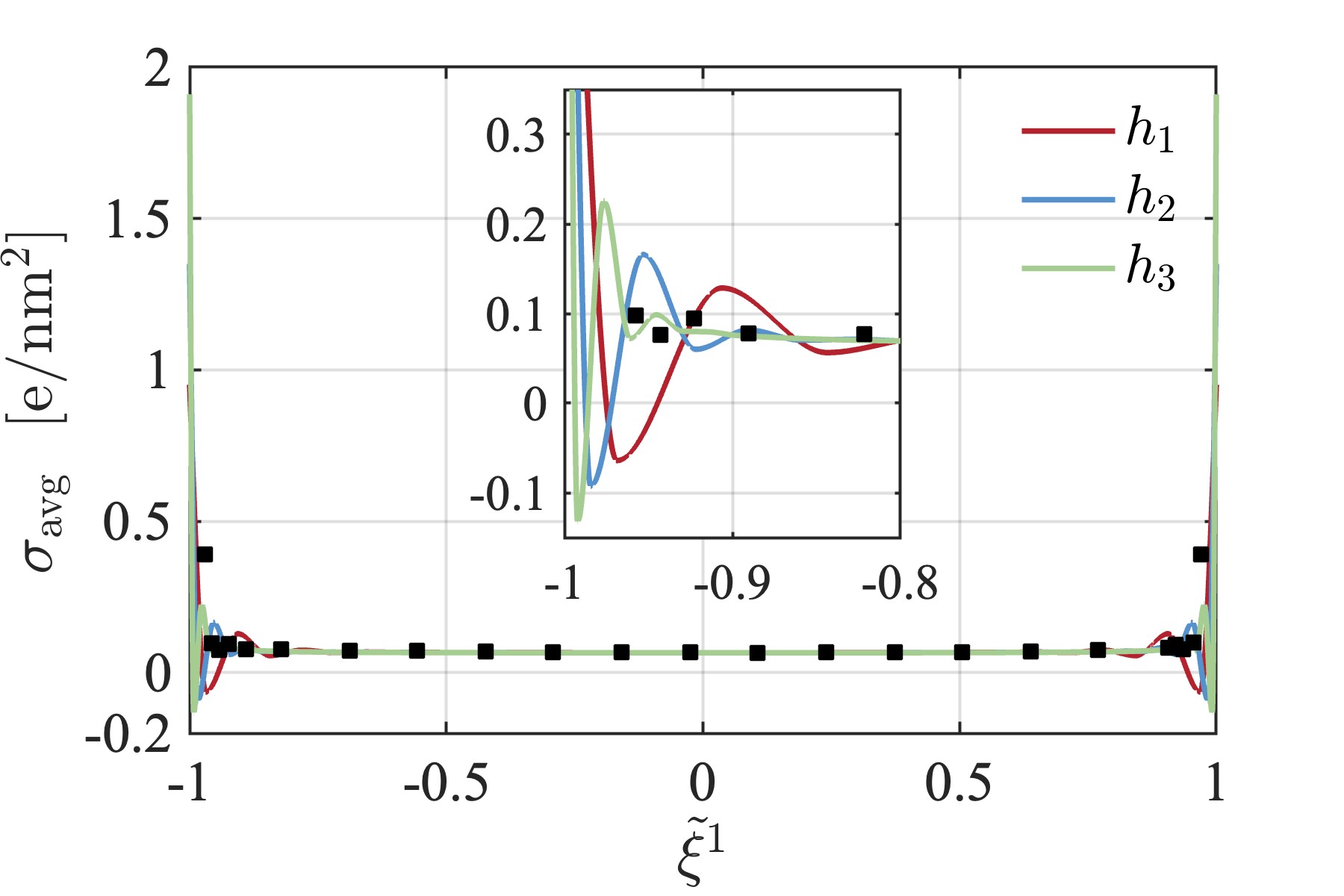}}
\put(0.4,0){\includegraphics[height=52.5mm]{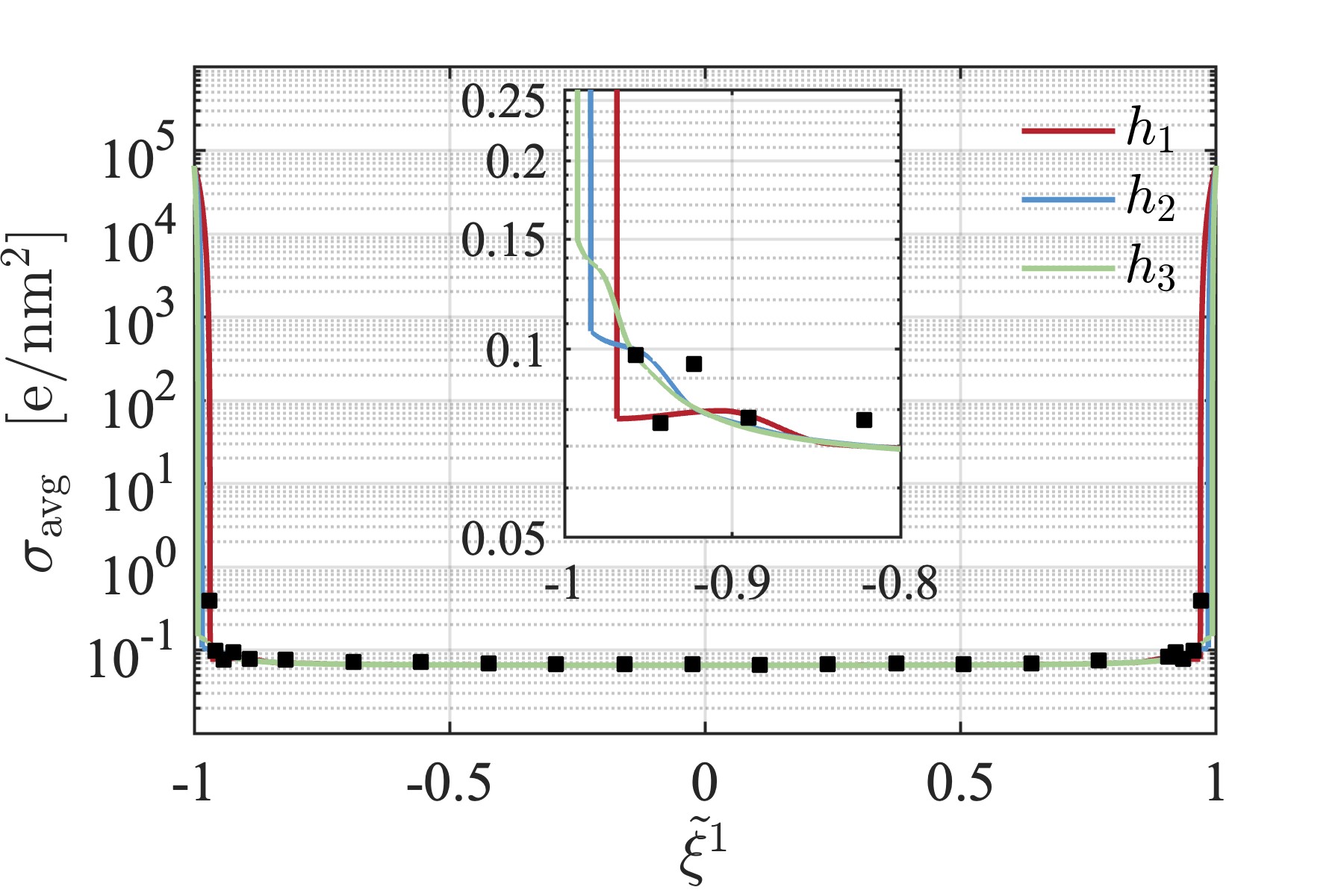}}
\put(-7.5,5.75){(a)}
\put(0.6,5.75){(b)}
\put(-7.5,0){(c)}
\put(0.6,0){(d)}
\end{picture}
\caption{ (a) Representative illustration of the non-uniform longitudinal and circumferential charge density distribution of undeformed CNT~1, positioned at an initial gap of 0.5 nm above the grounded conducting half-space 
and maintained at an applied potential of $+1~\mathrm{V}$. The CNT is shown from below to highlight the charge density 
distribution on the surface facing the grounded electrode.
(b--d) Electrostatic mesh convergence of the axial 
distribution of the circumferentially averaged charge density 
of CNT~1 at three mesh refinement levels: 
$h_1$ ($32\times20$ elements), 
$h_2$ ($64\times40$ elements), and 
$h_3$ ($128\times80$ elements), obtained using the (b) CBDC, 
(c) HODC, and (d) SBDC schemes, respectively. The correspoing MD reference results of \citet{Mokhalingam2024charge}, represented by black squares, are included for comparison. }
\label{convergence of three schemes at three refinement level}
\end{center}
\end{figure}

Next, the charge-density distributions obtained using the three discretization schemes are compared. In the presence of the grounded electrode, the surface charge density varies non-uniformly in the circumferential direction, as illustrated for a representative configuration in Fig.~\ref{convergence of three schemes at three refinement level}a. Figs.~\ref{convergence of three schemes at three refinement level}b--d present the mesh-convergence behavior of the axial distribution of the circumferentially averaged surface charge density, $\sigma_{\mathrm{avg}}$, along CNT~1. All three schemes reproduce the characteristic U-shaped distribution, reflecting charge accumulation near the ends of CNT.

The piecewise-constant approximation employed in CBDC produces a non-smooth charge-density distribution, with relatively small and stable changes near the ends upon mesh refinement (Fig.~\ref{convergence of three schemes at three refinement level}b). In contrast, HODC exhibits pronounced variations and oscillations in the near-end charge-density distribution (Fig.~\ref{convergence of three schemes at three refinement level}c). These oscillations are attributed to the limited ability of the regular biquadratic NURBS basis to approximate the rapidly increasing charge density near the ends, where the underlying continuum solution exhibits an inverse-square-root singularity. 
In comparison, SBDC explicitly incorporates the physical edge singularity into the charge-density approximation, suppressing the oscillations observed in HODC and producing a smoother near-edge distribution (Fig.~\ref{convergence of three schemes at three refinement level}d). This comparison indicates that the oscillations in HODC are associated with the numerical approximation of the singular charge field rather than the underlying continuum electrostatic response. 
Note: The unbounded charge density at the CNT ends in the SBDC formulation is capped at $2^{16}-1=65535$ for numerical representation and visualization, and slight non-monotonicity observed in the near-end charge-density distribution of SBDC at refinement level $h_1$ that disappears with further mesh refinement.

Figure~\ref{convergence of three schemes at three refinement level} also compares the BE predictions with the available MD results. Good agreement is observed in the interior region of the CNT for all three formulations. Notably, the MD results exhibit localized oscillations in the near-end charge distribution, in contrast to the smoother, monotonic increase predicted by SBDC scheme toward the edge. This distinction reflects the different spatial arrangement of charge degrees-of-freedom employed in the two approaches. In MD, the charge distribution is described through discrete atomic degrees-of-freedom, allowing local variations associated with the atomic arrangement and end geometry. However, the present continuum BE formulation represents charge as a continuous surface-density field without resolving atomic registry. Consequently, SBDC scheme captures the characteristic near-edge charge accumulation, while providing a smooth approximation of the underlying charge-density trend without resolving atomistic-scale oscillations.

\subsection{Comparison with Jackson’s analytical approximation}\label{sec. 5.2}
As discussed in Section~\ref{sec. 1}, a closed-form solution for the charge distribution of a finite cylindrical conductor is generally not available. For an isolated, sufficiently slender circular cylinder ($\Lambda\gg1$), \citet{jackson2000charge} derived an asymptotic approximation for the axial distribution of charge per unit length, expressed as
\begin{equation}
\begin{aligned}
\rho_\sigma(\tilde{\xi}^1)
=
\rho_{\sigma}^0
\Bigg\{
&1
-\frac{1}{\tilde{\Lambda}}
\ln\Big(1-{\big(\tilde{\xi}^1\big)}^2\Big)
\\
&+\frac{1}{\tilde{\Lambda}^2}
\Bigg[
\ln^2\Big(1-{\big(\tilde{\xi}^1\big)}^2\Big)
+\frac{1}{2}
\ln^2\!\left(
\frac{1+\tilde{\xi}^1}{1-\tilde{\xi}^1}
\right)
-\frac{\pi^2}{6}
\Bigg]
+O\Big(\tilde{\Lambda}^{-3}\Big)
\Bigg\}~,
\end{aligned}
\label{Jackson's equation}
\end{equation}
where $\tilde{\Lambda}=2\ln(\Lambda)$, and $\rho_{\sigma}^0=V/(c_0\tilde{\Lambda})$ denotes the leading-order uniform charge per unit axial length. The corresponding surface charge density on the cylindrical wall is approximated as
\begin{equation}
\label{linear density to surface}
\ds \sigma(\tilde{\xi}^1)\simeq\frac{\rho_{\sigma}(\tilde{\xi}^1)}{2\pi R}~.
\end{equation}

\begin{figure}[H]
\begin{center} \unitlength1cm
\begin{picture}(0,6)
\put(-8,0){\includegraphics[height=5.75cm]{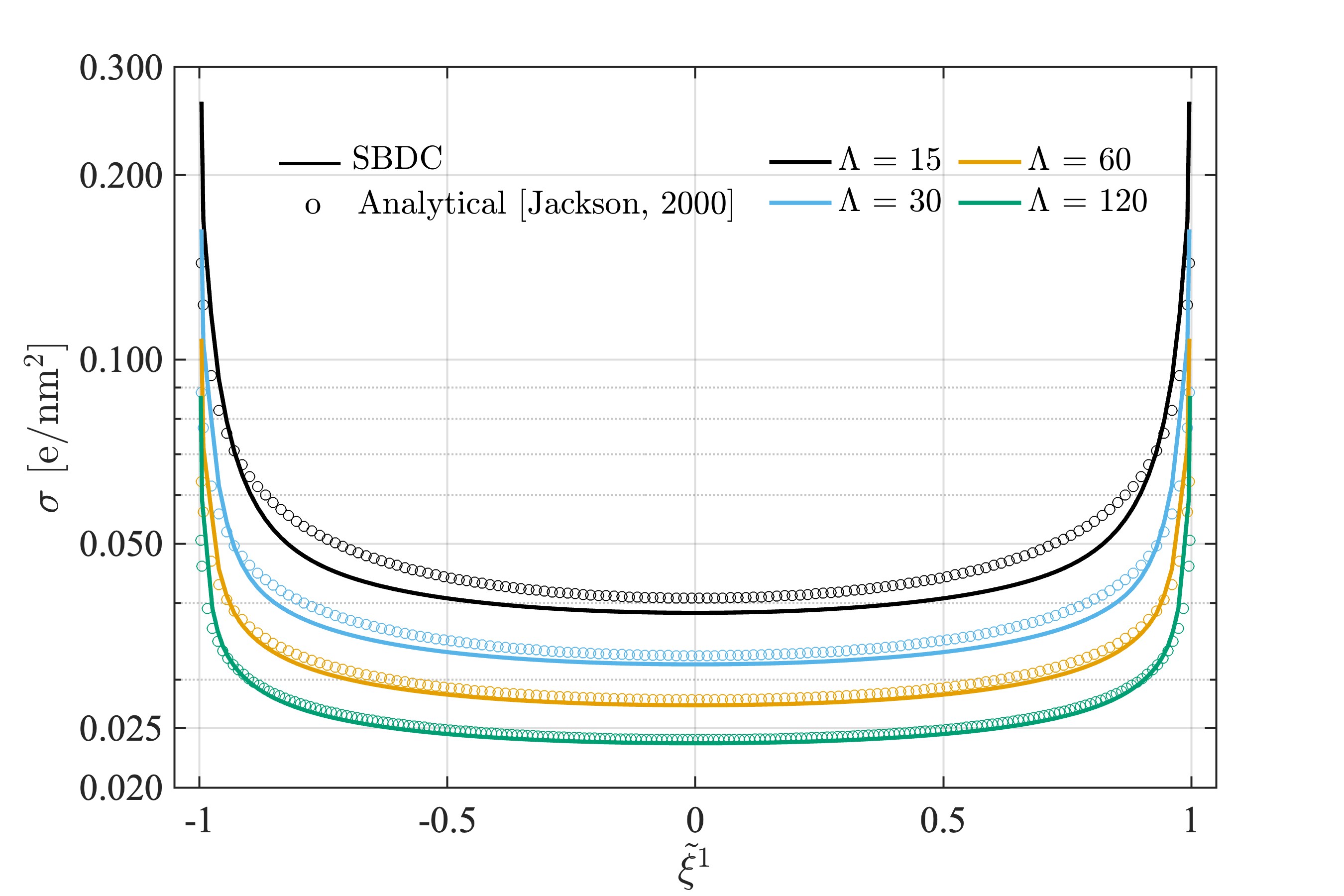}}
\put(0,0){\includegraphics[height=5.75cm]{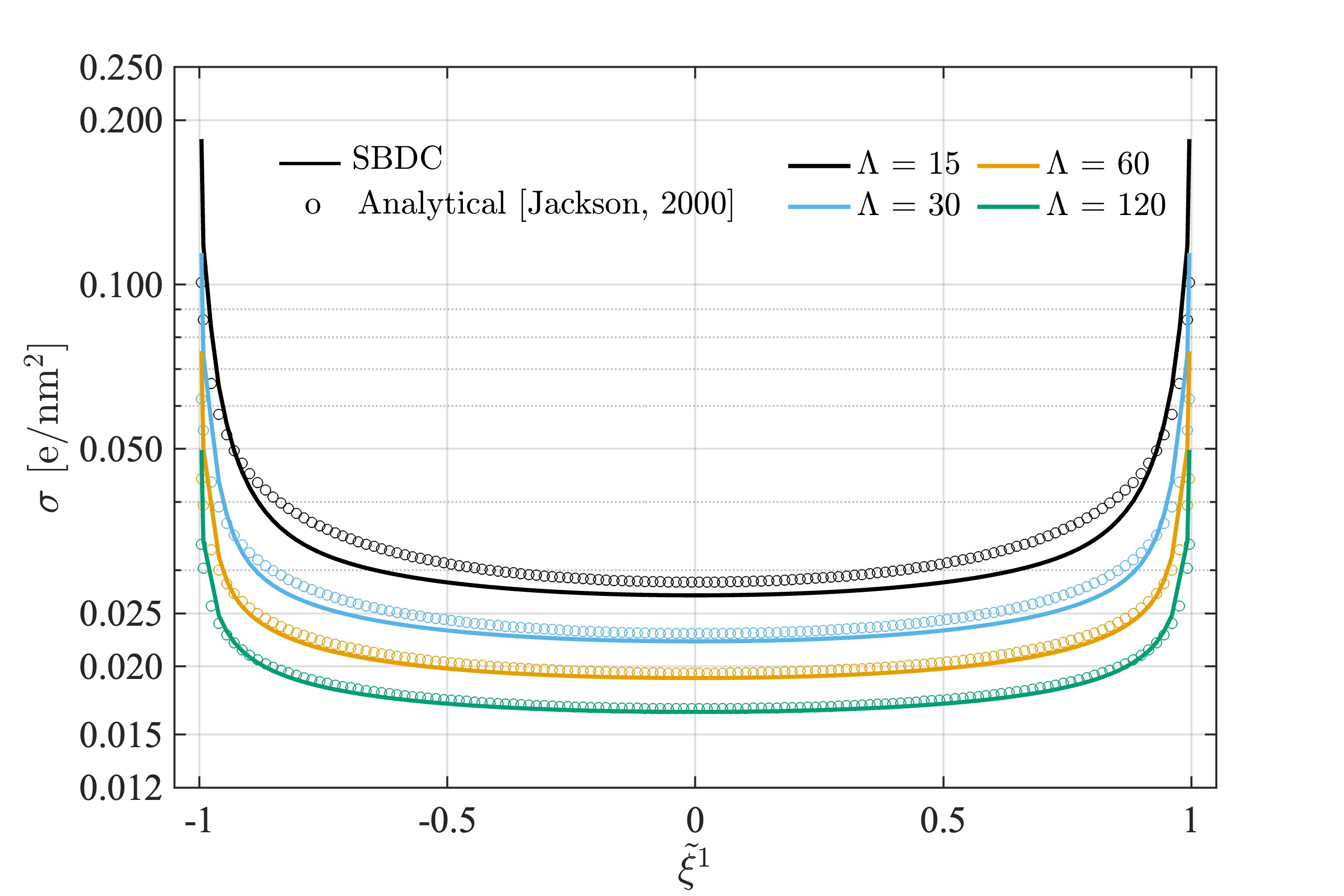}}
\put(-7.2,0){(a)}
\put(0.5,0){(b)}
\end{picture}
    \caption{Axial distribution of surface charge density for isolated, undeformed CNTs maintained at a potential of $+1\,\mathrm{V}$ for different slenderness ratios $\Lambda$: (a) CNT(7,7) and (b) CNT(10,10).} 
\label{Isolated CNT charge density plot}
\end{center}
\end{figure}

Figure~\ref{Isolated CNT charge density plot} compares the SBDC results with the analytical approximation given by Eq.~\eqref{linear density to surface} for CNT(7,7) and CNT(10,10) at different slenderness ratios $\Lambda$. For sufficiently slender cylinders, the surface charge density remains nearly uniform over most of the CNT and increases progressively toward the ends. The analytical solution therefore captures the characteristic end-charge accumulation of a finite conductor. Its logarithmic increase near the ends, however, should not be interpreted as the local asymptotic edge singularity represented explicitly in the SBDC formulation.

The agreement between the SBDC results and Jackson's approximation improves with increasing $\Lambda$. At the same time, the relative contribution of the end regions to the overall axial charge distribution becomes less pronounced as the cylinder length increases. Figs.~\ref{Isolated CNT charge density plot}a and \ref{Isolated CNT charge density plot}b exhibit similar distributions, although (10,10) CNTs exhibits lower surface charge densities because of there larger radius and surface area for the prescribed potential.

It should also be emphasized that Jackson's approximation corresponds to an isolated cylindrical conductor and therefore does not account for the presence of the grounded electrode. Consequently, the charge distribution is rotationally symmetric, and no circumferential averaging is required in Fig.~\ref{Isolated CNT charge density plot}, in contrast to the electrode-interacting configuration shown in Fig.~\ref{convergence of three schemes at three refinement level}a.

Based on the preceding convergence study and analytical comparison, the SBDC formulation is adopted as the electrostatic discretization for the subsequent fully coupled electromechanical analyses of pull-in, switching, and stiction failure.

\subsection{Electromechanical response}\label{sec. 5.3}
The electromechanical response of the CNT-based switch is examined in three stages. First, the proposed coupling formulation is validated against available MD results for the voltage--deflection response of representative CNT configurations. The switching behavior of CNT~1 and CNT~2 is then investigated, including the evolution of deformations and charge redistribution. Finally, a parameter study is carried out to assess the influence of CNT geometry, operating gap, and slenderness ratio on the switching behavior.
\subsubsection{Model validation against molecular dynamics}\label{sec. 5.3.1}
\begin{figure}[H]
    \centering
    \includegraphics[width=0.45\linewidth]{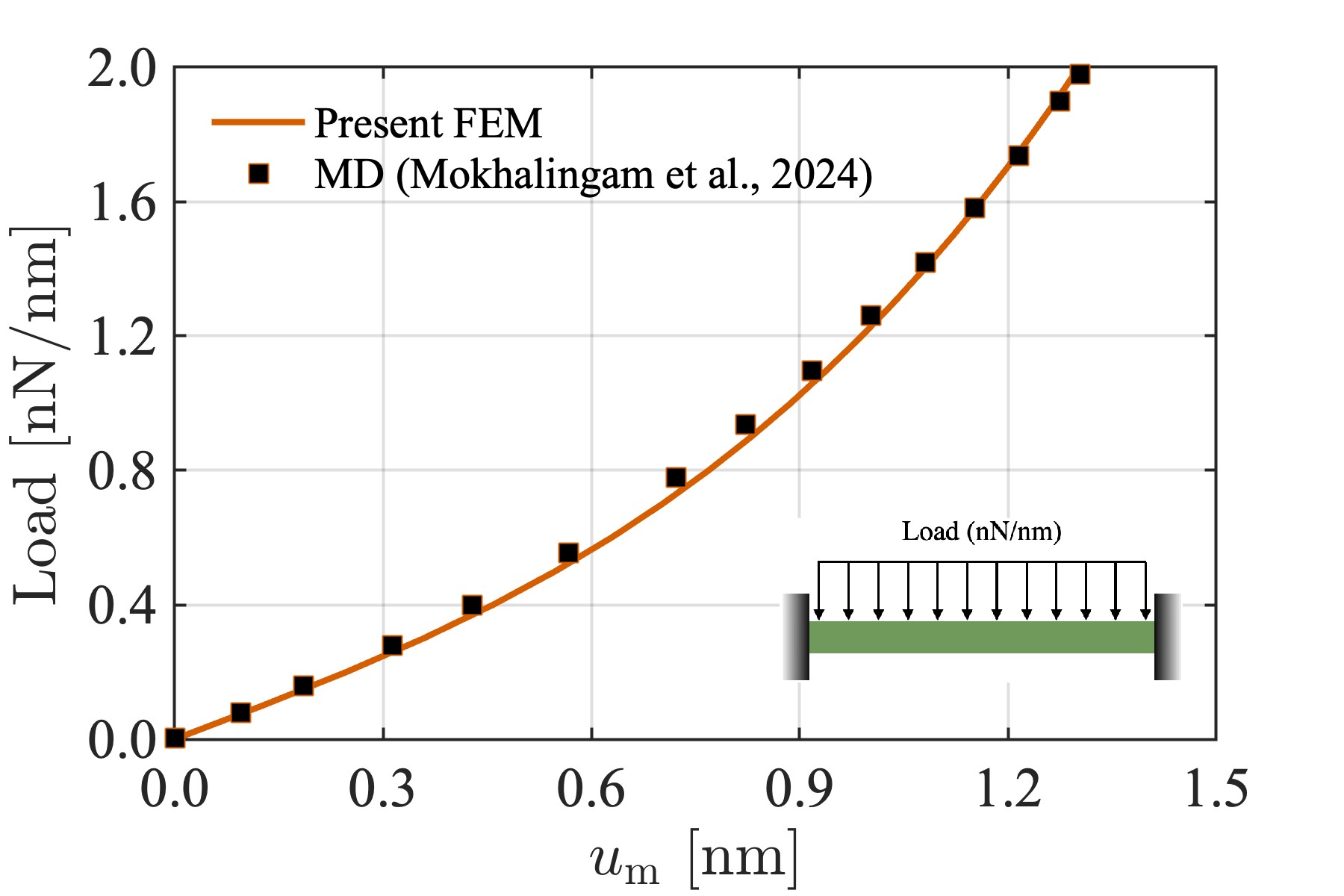}
\caption{Mid-span deflection of CNT~1 subjected to a uniformly distributed transverse load.} 
\label{charge distribution and mechanical loading}
\end{figure}

Before examining the electromechanical response, the mechanical response is assessed through a deflection test under uniformly distributed transverse loading. A fixed--fixed CNT~1 is considered, and its deformation profile obtained from the present shell framework is compared with the corresponding MD results. As shown in Fig.~\ref{charge distribution and mechanical loading}, the FE predictions agree well with the MD simulations, thereby confirming the suitability of the adopted shell model and material parameters for describing the structural response of CNTs.

\begin{figure}[H]
\begin{center} \unitlength1cm
\begin{picture}(0,5)
\put(-7.5,0){\includegraphics[height=5cm]{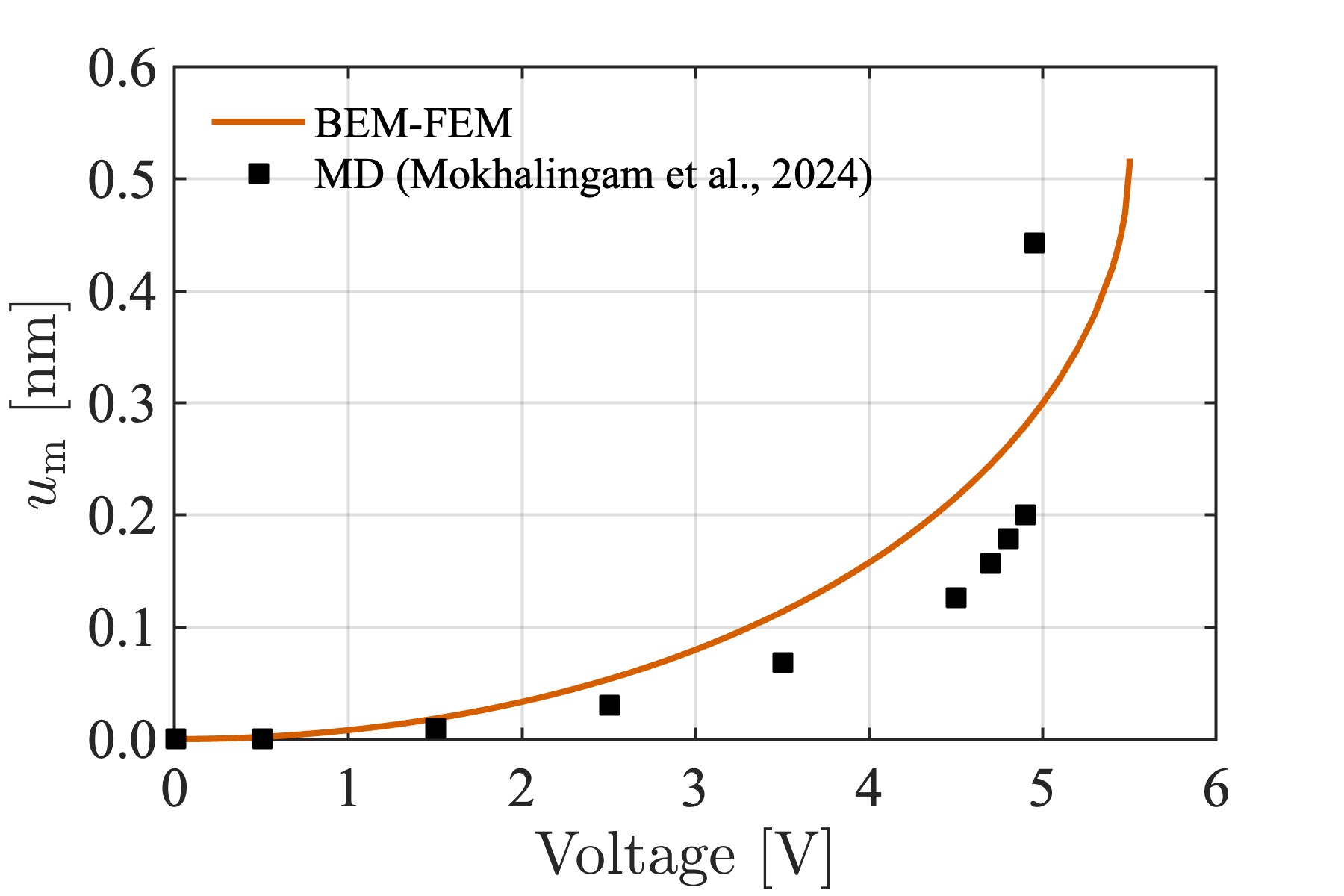}}
\put(0.5,0){\includegraphics[height=5cm]{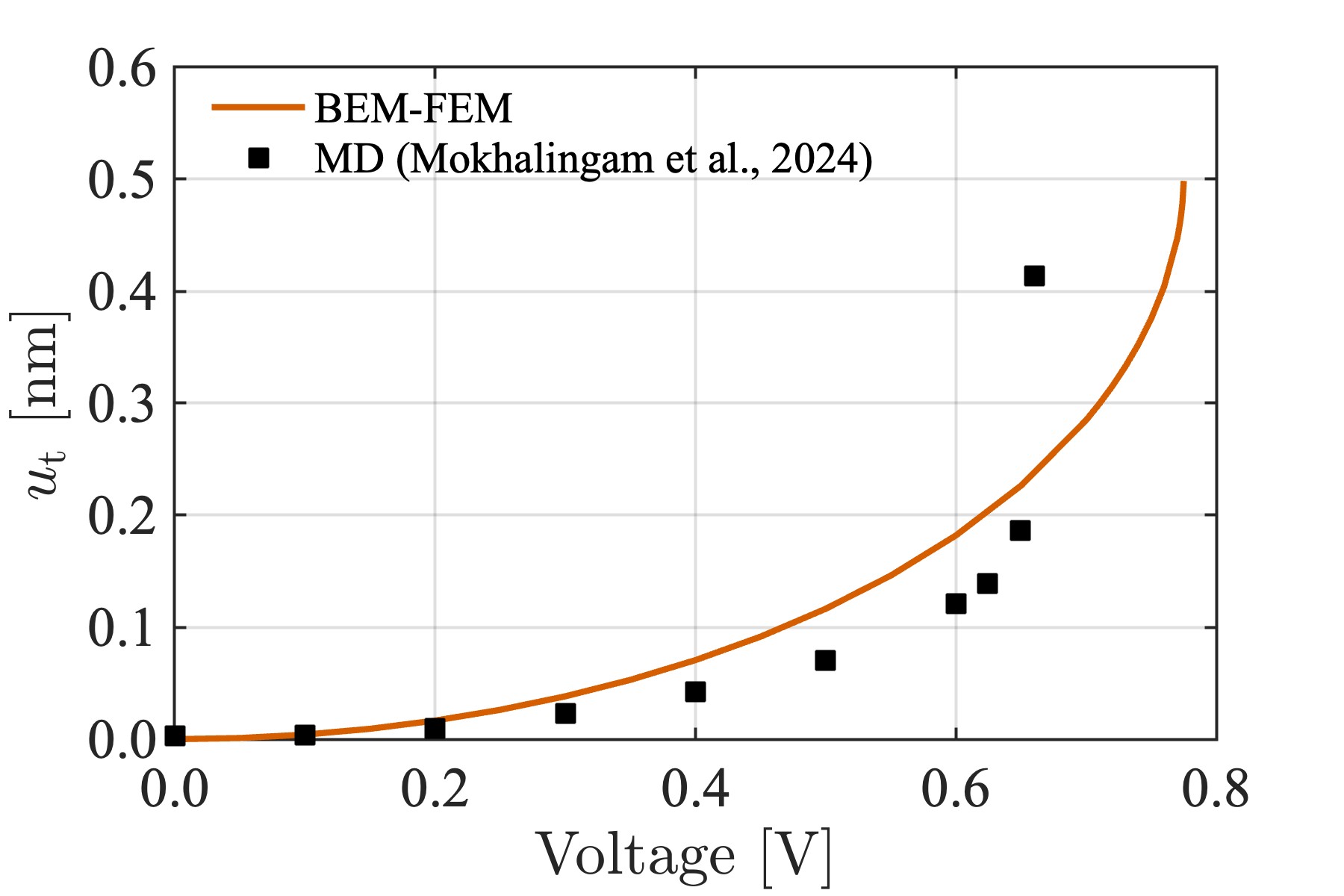}}
\put(-7.2,0){(a)}
\put(0.5,0){(b)}
\end{picture}
\caption{Comparison of the voltage--deflection response of CNT~1 at operating gap \(g_1\) under (a) fixed--fixed and (b) fixed--free boundary conditions.} 
\label{comparison with aningi}
\end{center}
\end{figure}

Having validated both the electrostatic and mechanical components, the coupled electromechanical response is then examined through voltage-deflection simulations. Figs.~\ref{comparison with aningi} compares the midspan deflection $u_{\mathrm{m}}$ and tip deflection $u_{\mathrm{t}}$ of CNT~1 under fixed--fixed and fixed--free boundary conditions, respectively, with the MD simulations results reported by \citet{Mokhalingam2024charge}. Good overall agreement is observed between the predicted electromechanical responses. However, the static pull-in voltages $V_{\mathrm{pi}}$ of approximately 5.5 V and 0.78 V for the fixed--fixed and fixed--free BE--FE configurations, respectively, are about 15$\%$ higher than the corresponding dynamic pull-in voltages obtained from the reference MD simulations.

\begin{figure}[H]
    \centering
    \includegraphics[width=0.6\linewidth]{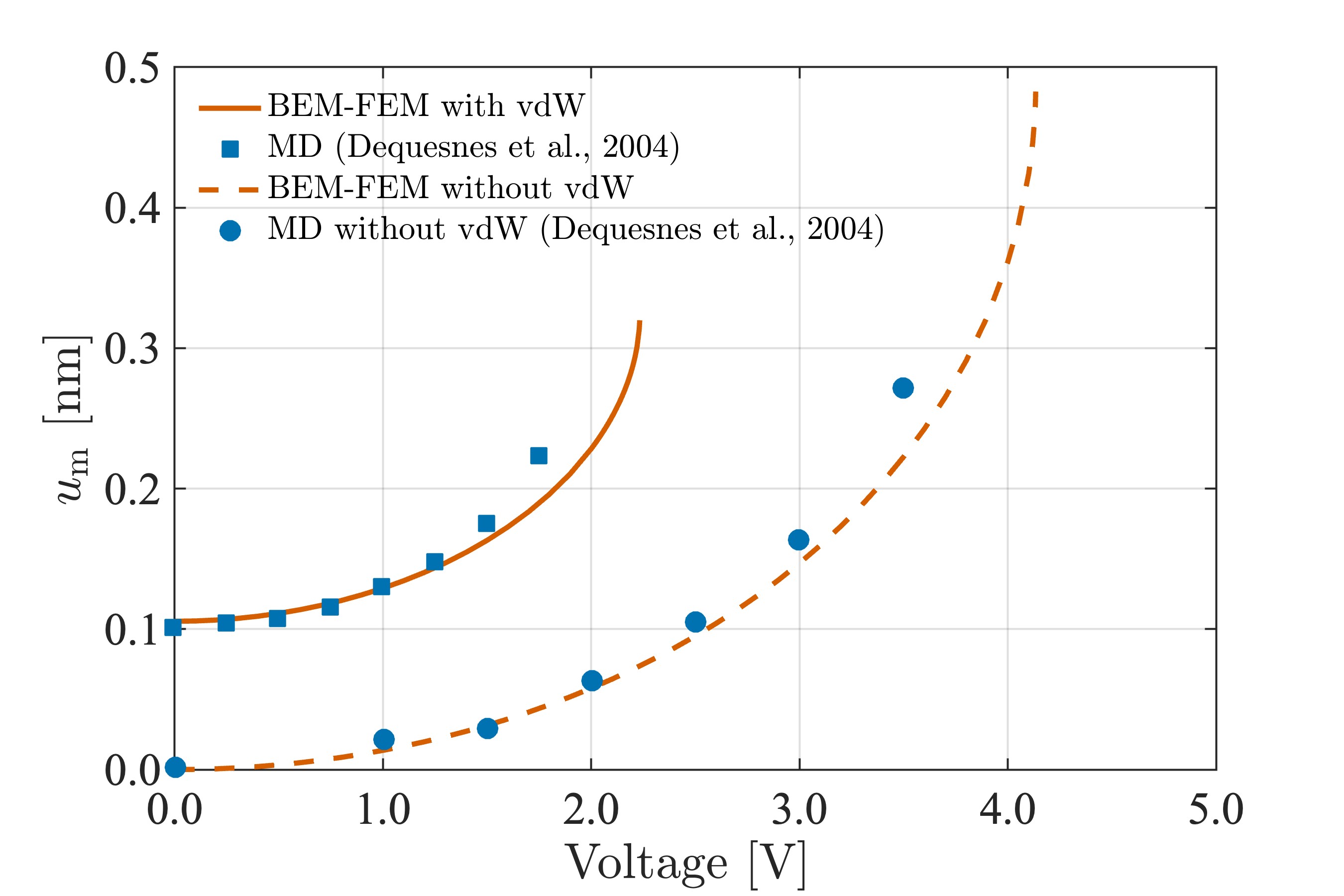}
    \caption{Comparison of the voltage--deflection response of fixed--fixed CNT~2 at operating gap \(g_1\), with and without vdW interactions.}
    \label{with and without vdW for 20.7nm cnt 2}
\end{figure}

\begin{figure}[H]
\begin{center} \unitlength1cm
\begin{picture}(0,5)
\put(-7.5,0){\includegraphics[height=5cm]{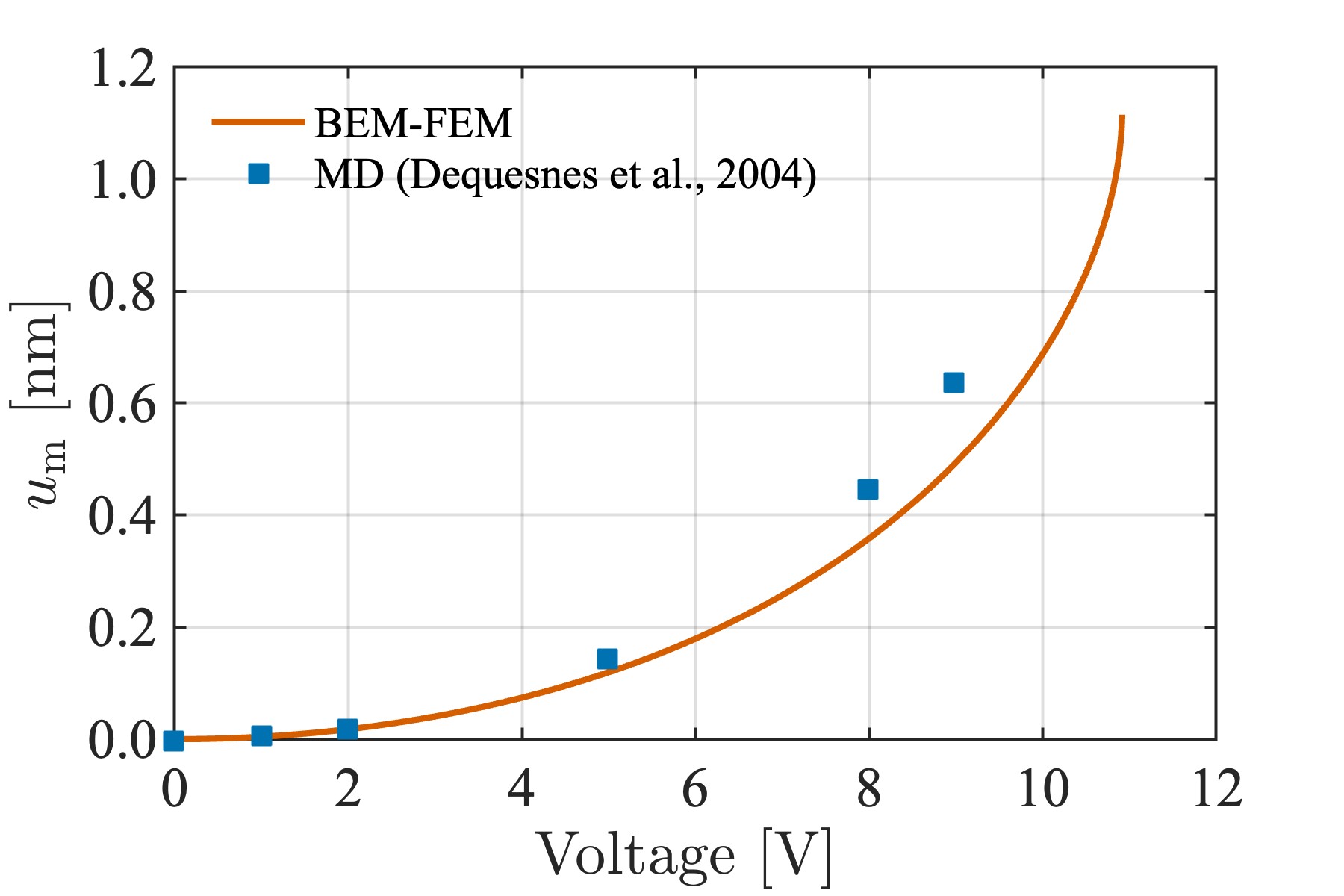}}
\put(0.5,0){\includegraphics[height=5cm]{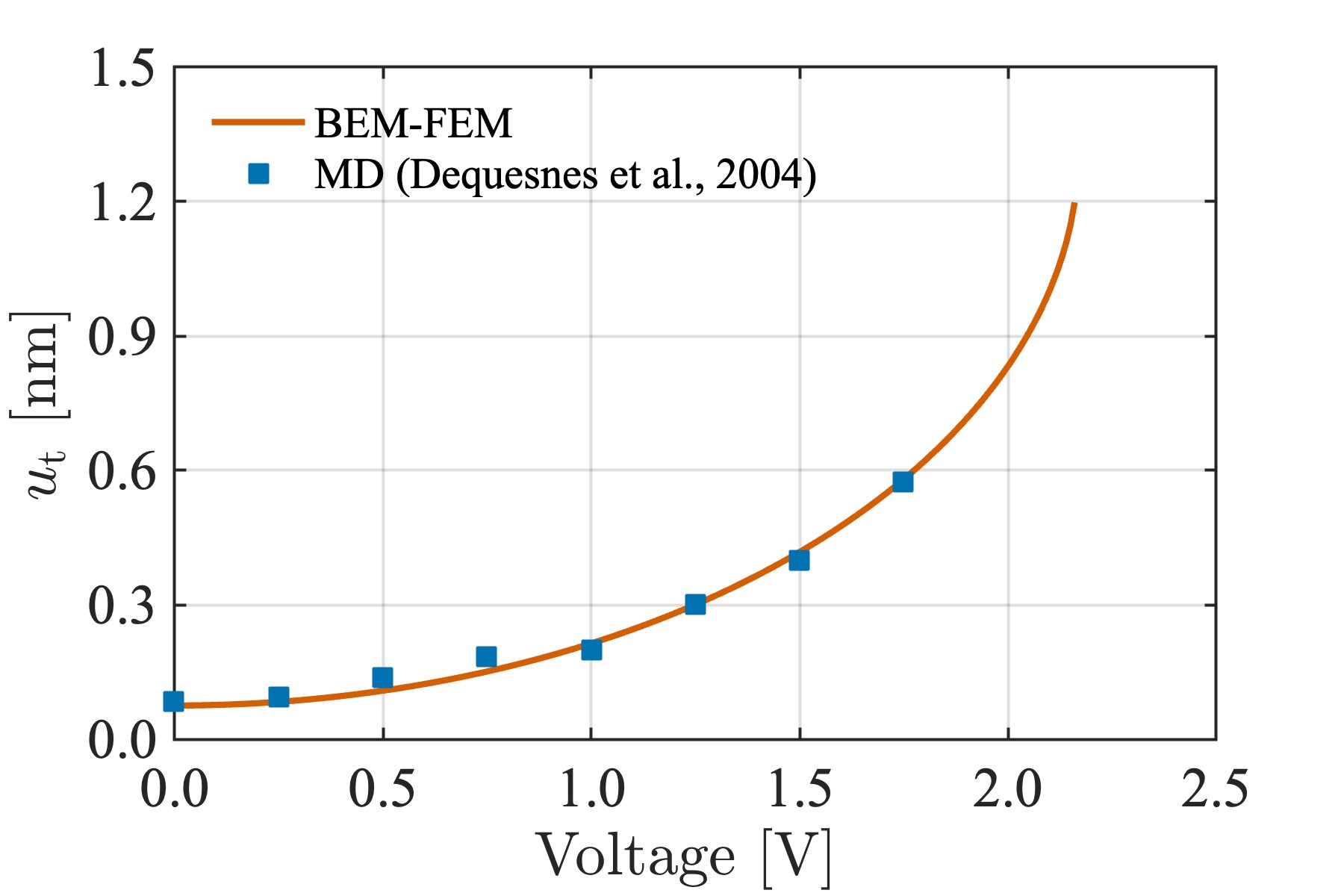}}
\put(-7.2,0){(a)}
\put(0.5,0){(b)}
\end{picture}
\caption{Comparison of the voltage--deflection response of CNT~2 for (a) the fixed--fixed configuration at initial gap \(g_2\), represented by the mid-span deflection \(u_{\mathrm m}\), and (b) the fixed--free configuration at initial gap \(g_3\), represented by the tip deflection \(u_{\mathrm t}\).} 
\label{CNT 2 at 2nm gap and CNT 2 at 3 nm gap}
\end{center}
\end{figure}

For further assessment, CNT~2 is considered and compared with the results of \citet{Dequesnes2004}. Fig.~\ref{with and without vdW for 20.7nm cnt 2} illustrates the influence of vdW interactions on the pull-in response of a fixed--fixed CNT. The predicted BE--FE $V_{\mathrm{pi}}$ are 2.25 V and 4.1 V with and without vdW interactions, respectively, indicating a reduction of nearly $40\%$ due to adhesion. Furthermore, a non-zero initial deflection of approximately 0.1 nm is observed even in the absence of an applied voltage, demonstrating that vdW attraction alone can induce appreciable deformation when the electrode gap becomes sufficiently small.  Additional validation cases for CNT~2 are presented in Fig.~\ref{CNT 2 at 2nm gap and CNT 2 at 3 nm gap}. The predicted BE--FE voltage--deflection curves show good agreement with the MD results reported by \citet{Dequesnes2004}, including the $V_{\mathrm{pi}}$ and the overall deflection trends. Similar to the CNT~1 case here as well, the $V_{\mathrm{pi}}$ from BE--FE is about $15\%$ higher than the $V_{\mathrm{pi}}$ from the reference MD.

Overall, the present formulation reproduces both the qualitative trends and quantitative predictions reported in the MD literature. The slightly higher pull-in voltage predicted by the quasi-static BE--FE formulation may be attributed to differences in the mechanical and electrostatic descriptions, as well as to finite-temperature and dynamic effects \citep{elata2006dynamic}. For instance, \citet{Dequesnes2004} employed a molecular mechanics description with bonded interactions represented by the Brenner potential \citep{Brenner1990} and electrostatic interactions evaluated by approximating the CNT as an assembly of uniformly charged rings, thereby assuming an axisymmetric charge distribution. In contrast, \citet{Mokhalingam2024charge} employed atomistic MD simulations using the ReaxFF force field. Despite these modeling differences, the present shell-based formulation shows good agreement with the reference results, demonstrating its capability to predict the electromechanical response of CNT-based switches.

\subsubsection{CNT switch}\label{sec. 5.3.2}
\begin{figure}[H]
\begin{center} \unitlength1cm
\begin{picture}(0,5)
\put(-7.5,0){\includegraphics[height=5cm]{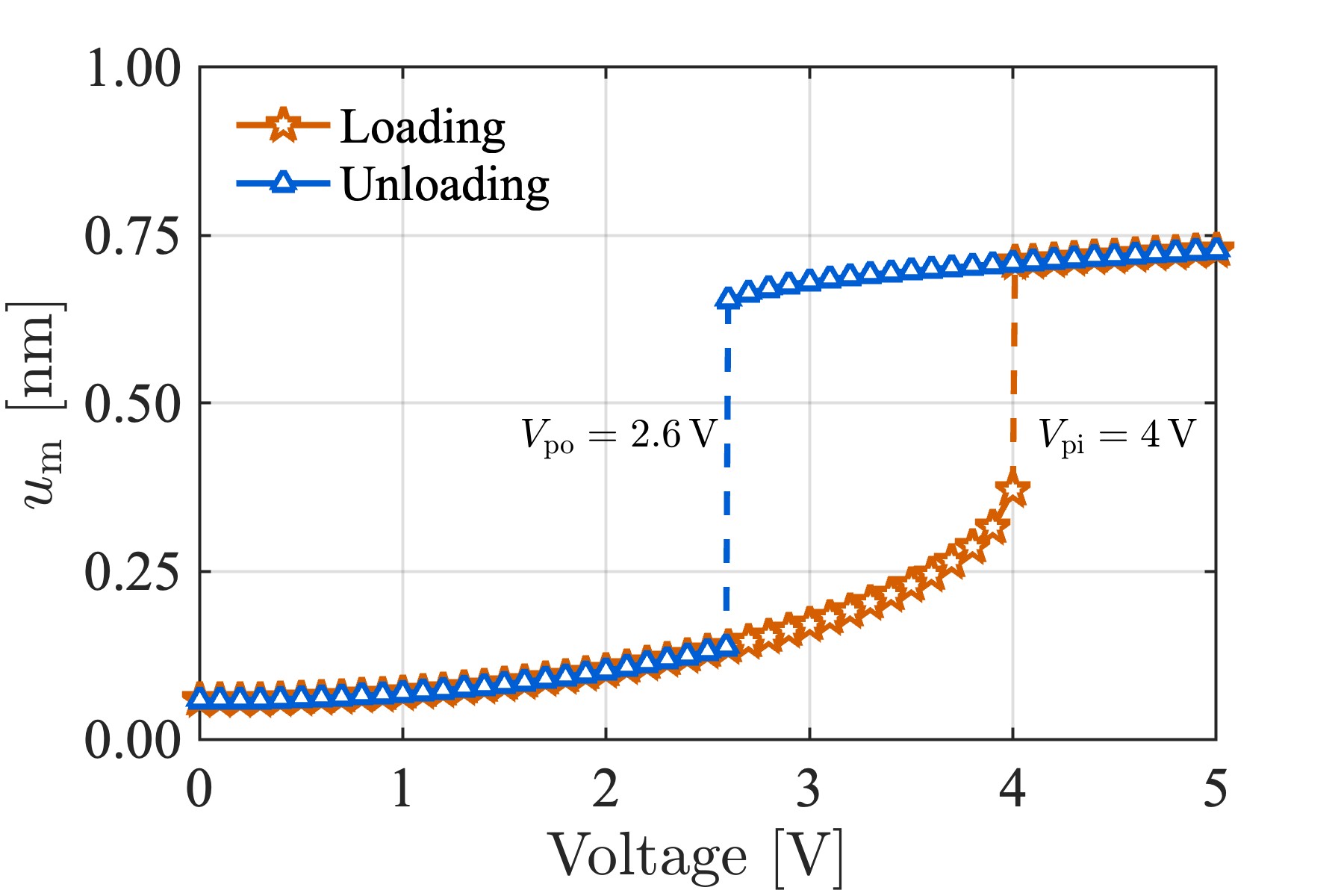}}
\put(0.5,0){\includegraphics[height=5cm]{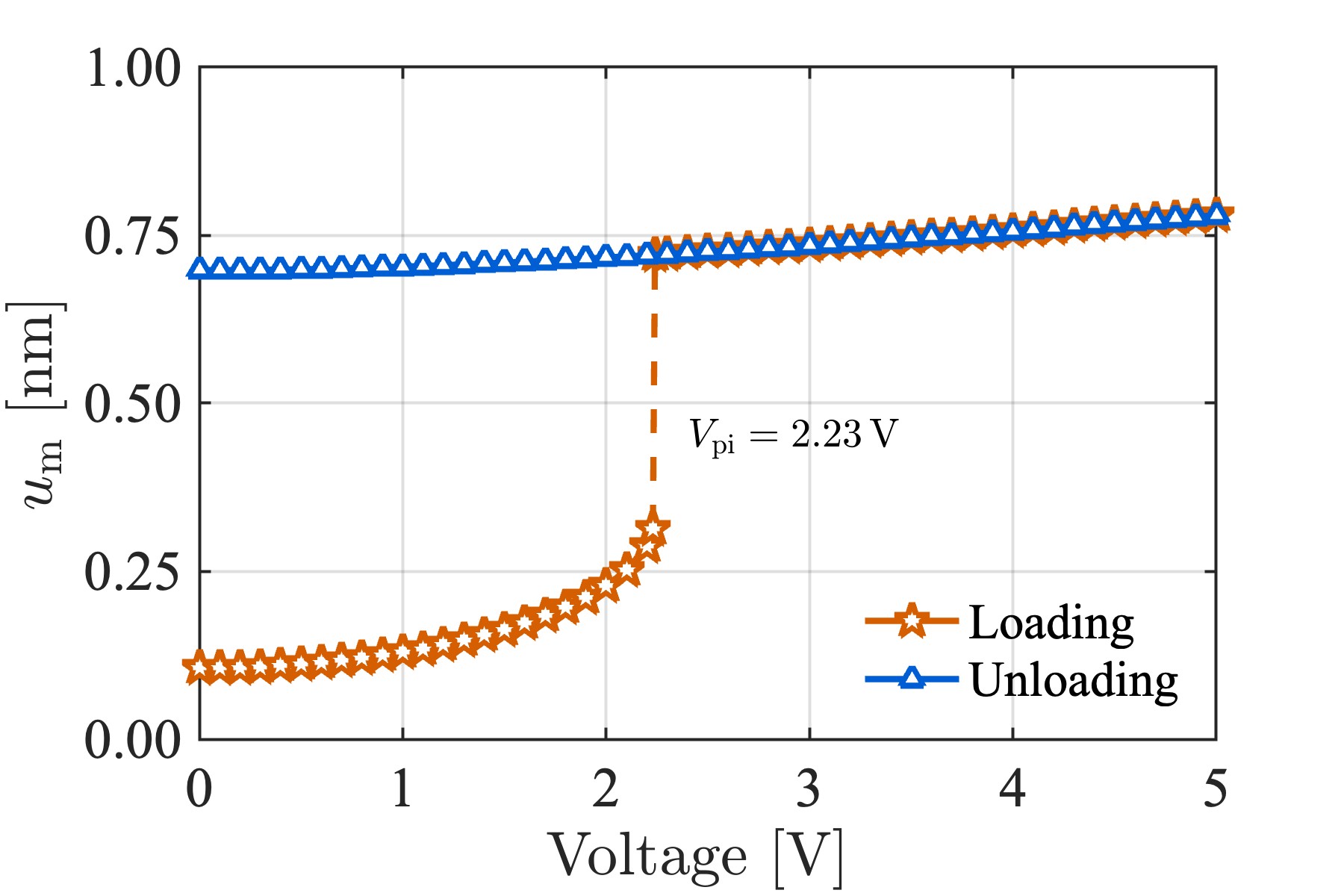}}
\put(-7.2,0){(a)}
\put(0.5,0){(b)}
\end{picture}
    \caption{CNT switch: Variation of the midpoint deflection $u_{\mathrm m}$ with applied voltage for the fixed--fixed boundary condition at operating gap $g_1$, showing (a) pull-in and pull-off behavior for CNT~1 and (b) pull-in followed by permanent stiction for CNT~2. }
\label{switch operation fixed-fixed}
\end{center}
\end{figure}

\begin{figure}[H]
\begin{center} \unitlength1cm
\begin{picture}(0,5)
\put(-7.5,0){\includegraphics[height=5cm]{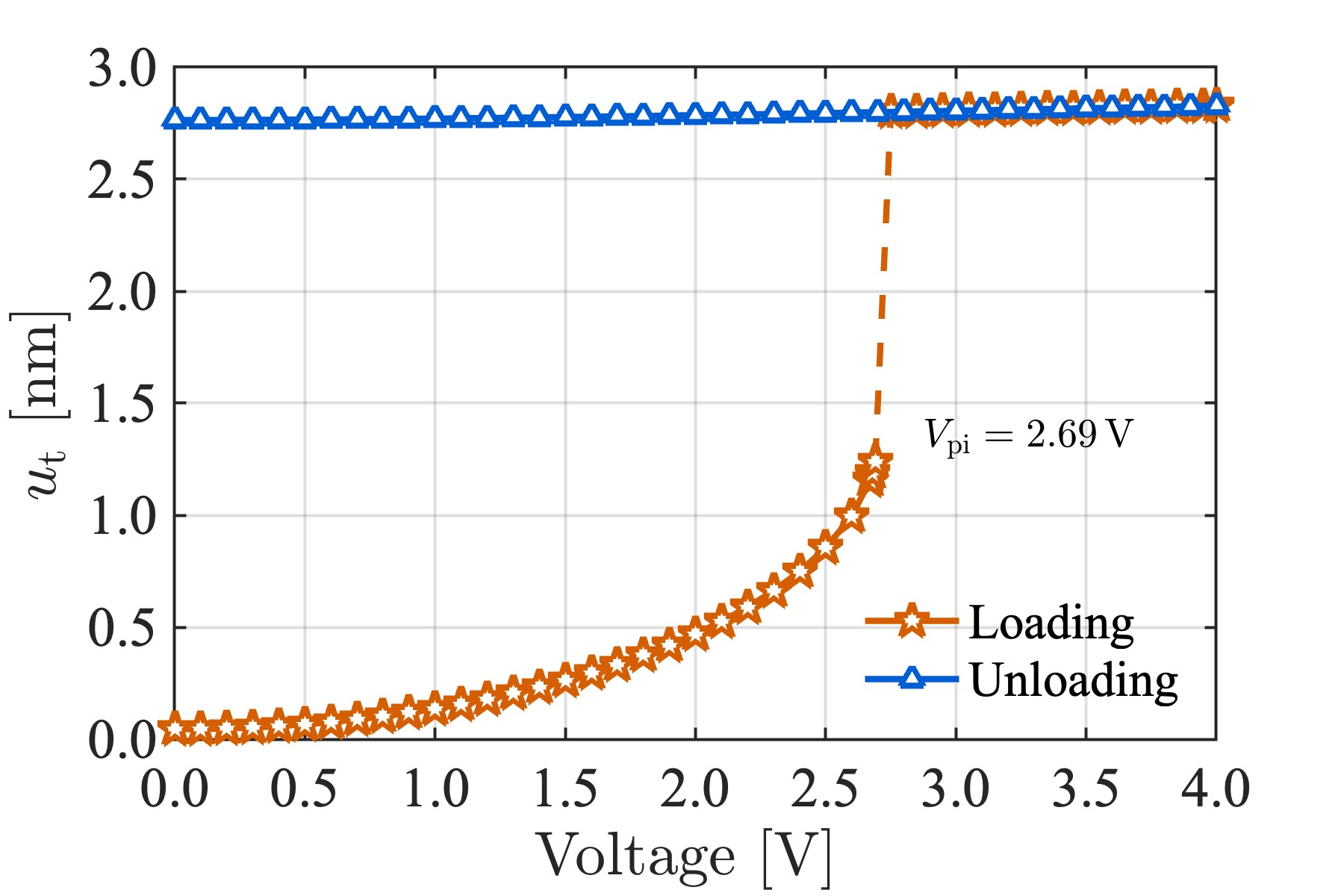}}
\put(0.5,0){\includegraphics[height=5cm]{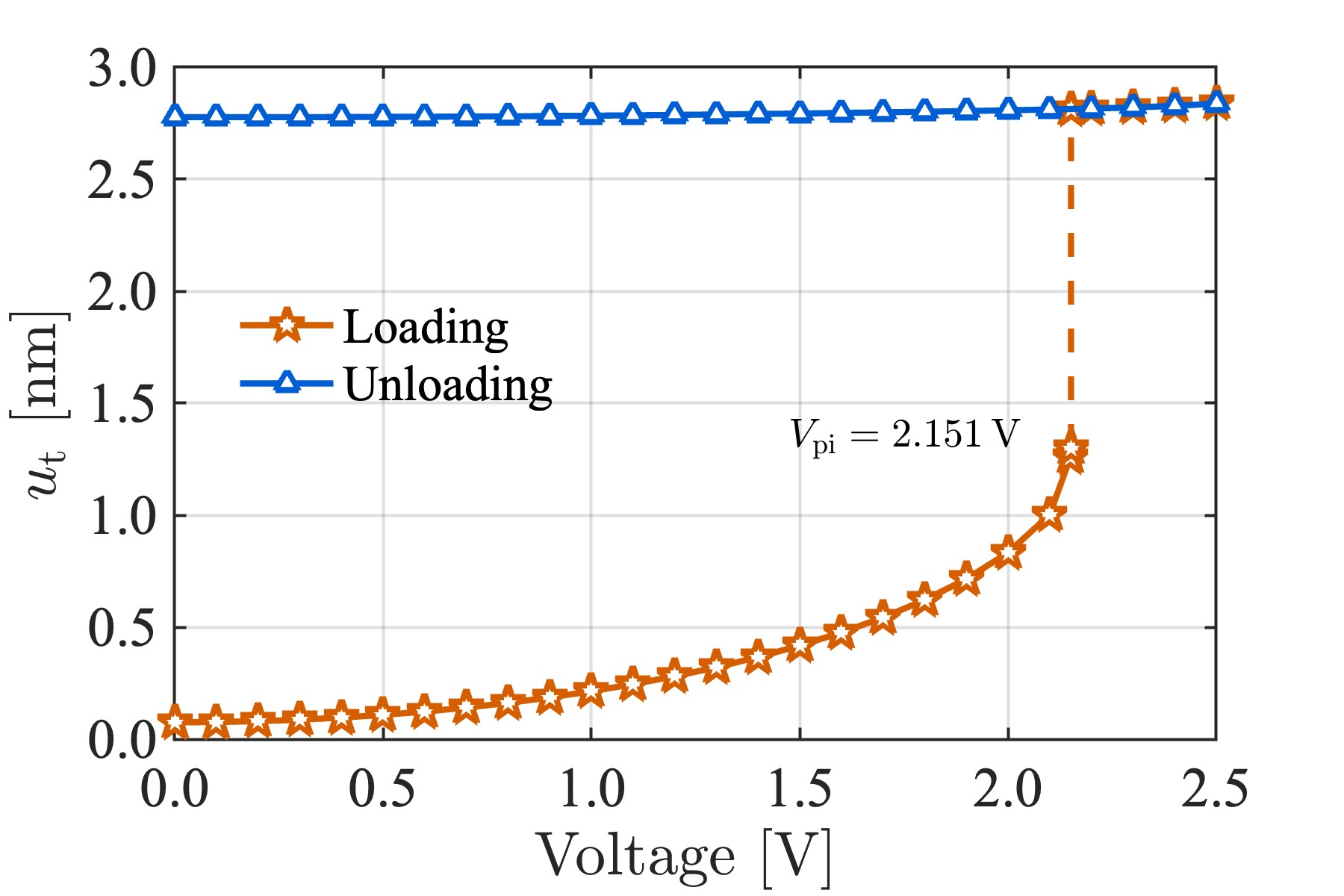}}
\put(-7.2,0){(a)}
\put(0.5,0){(b)}
\end{picture}
    \caption{CNT switch: Variation of the tip deflection $u_{\mathrm t}$ with applied voltage for the fixed--free boundary condition at operating gap $g_3$, showing pull-in and permanent stiction for (a) CNT~1 and (b) CNT~2.}
\label{switch operation fixed-free}
\end{center}
\end{figure}

Next, the operation of CNT-based nanoelectromechanical switches is investigated using the representative geometries CNT~1 and CNT~2, with vdW interactions included throughout. Voltage-controlled loading and unloading cycles are performed to examine their switching behavior under fixed--fixed and fixed--free boundary conditions, as illustrated in Figs.~\ref{switch operation fixed-fixed} and \ref{switch operation fixed-free}, respectively.

\begin{figure}[H]
\begin{center} \unitlength1cm
\begin{picture}(0,5.5)
\put(-8,0){\includegraphics[height=5.5cm]{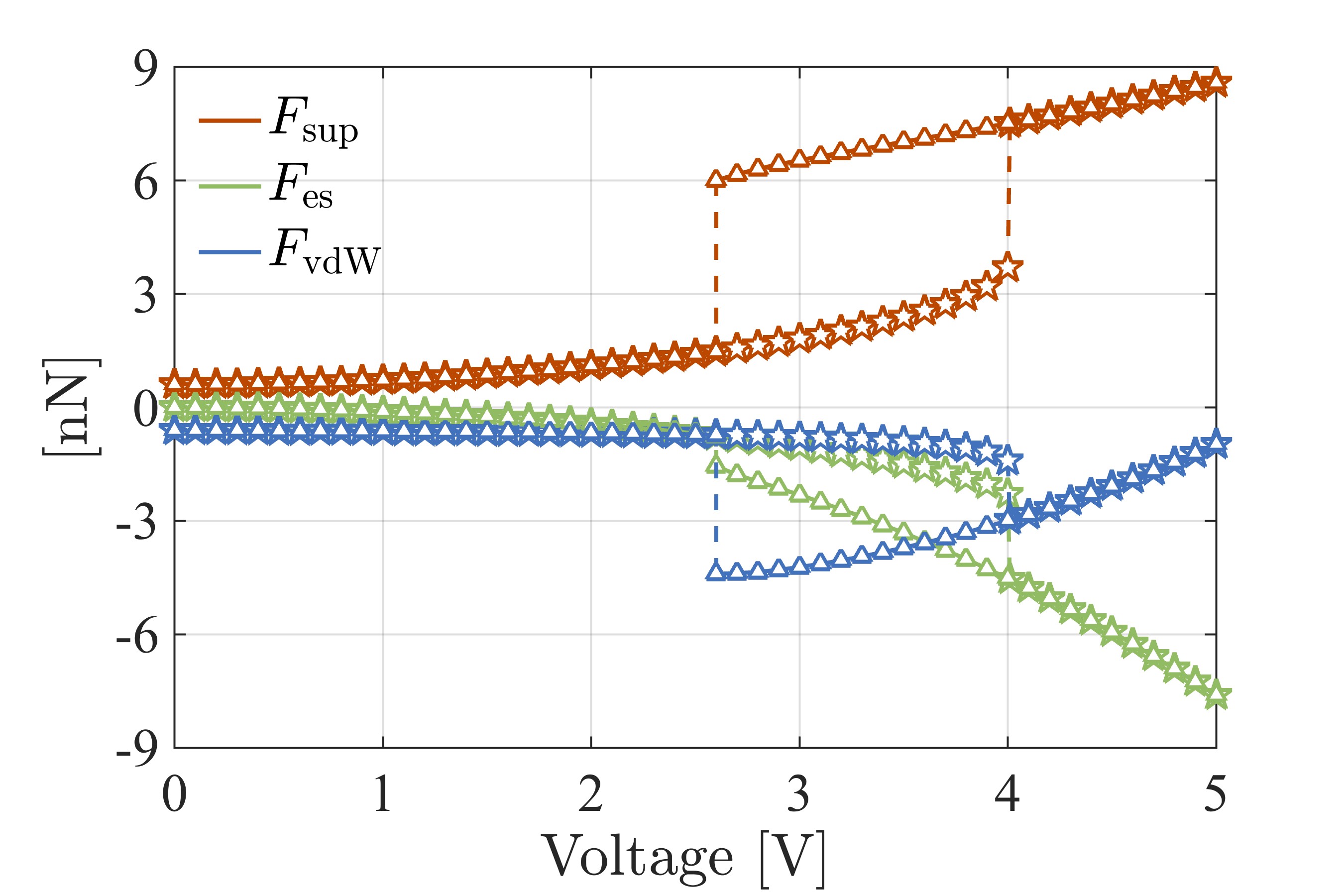}}
\put(0,0){\includegraphics[height=5.5cm]{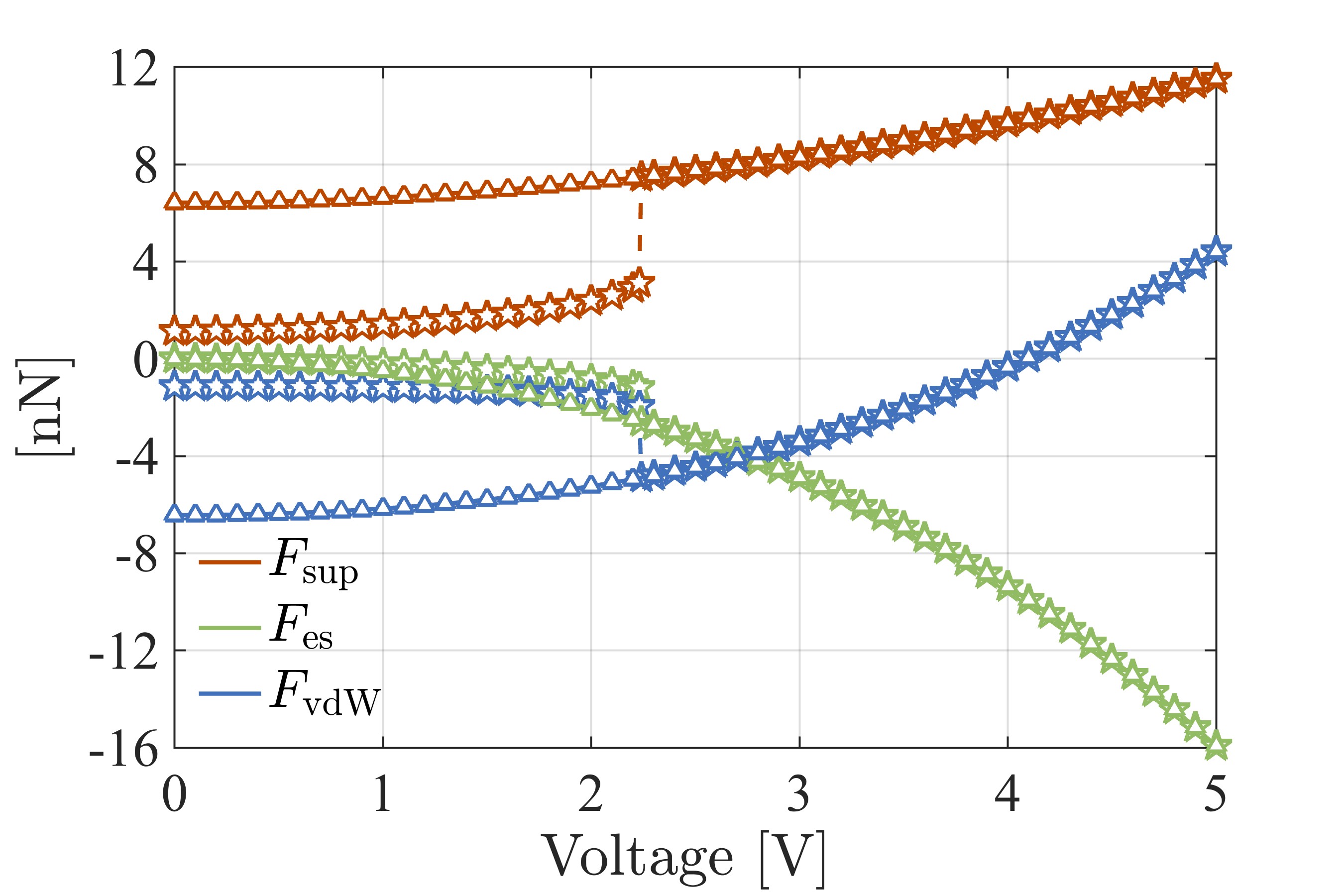}}
\put(-7.7,0){(a)}
\put(0,0){(b)}
\end{picture}
    \caption{CNT switch: Variation of support reaction and interaction forces during CNT switching under fixed--fixed boundary conditions at operating gap $g_1$: (a) CNT~1 and (b) CNT~2.}
\label{contact and support forces variation}
\end{center}
\end{figure}

The switching response follows the general mechanisms discussed in Section~\ref{sec. 2}, with abrupt changes in CNT deflection occurring at the pull-in ($V_{\mathrm{pi}}$) and, where applicable, pull-off ($V_{\mathrm{po}}$) voltages. Unlike the 1D model from Section~\ref{sec. 2}, electrostatic and vdW interactions are spatially varying in CNT switches depending on the CNT geometry and boundary conditions, which results in  distinct responses. To further examine these responses, Fig.~\ref{contact and support forces variation} presents the evolution of the electrostatic force $F_{\mathrm{es}}$, vdW force $F_{\mathrm{vdW}}$, and support reaction $F_{\mathrm{sup}}$ . Only the force components along the gap direction are considered, and they satisfy $F_{\mathrm{es}}+F_{\mathrm{vdW}}+F_{\mathrm{sup}}=0$.

Following pull-in, the close proximity of the CNT to the substrate gives rise to significant short-range repulsive contributions to the vdW interaction, particularly near the midspan under fixed--fixed boundary conditions and the free tip under fixed--free conditions. Consequently, the net vdW force $F_{\mathrm{vdW}}$ becomes progressively less attractive and may eventually reverse direction as the applied voltage increases, as observed for CNT~2, shown in Fig.~\ref{contact and support forces variation}b.

During voltage unloading, different recovery behaviors are observed. CNT~1 under fixed--fixed boundary conditions undergoes pull-off at $V_{\mathrm{po}}$, recovering its initial configuration and exhibiting the characteristic switching hysteresis, as shown in Figs.~\ref{switch operation fixed-fixed}a and \ref{contact and support forces variation}a. In contrast, CNT~2 under fixed--fixed conditions and the CNTs under fixed--free conditions fails to recover its initial configuration, and no pull-off is observed (for positive voltages), as illustrated in Figs.~\ref{switch operation fixed-fixed}b and \ref{switch operation fixed-free}, respectively. These types of failures are more prominent in the more flexible structures, irrespective of whether that flexibility arises from the boundary conditions or slenderness.

\begin{figure}[H]
\begin{center} \unitlength1cm
\begin{picture}(0,10)
\put(6.12,1.5){\includegraphics[height=7.5cm]{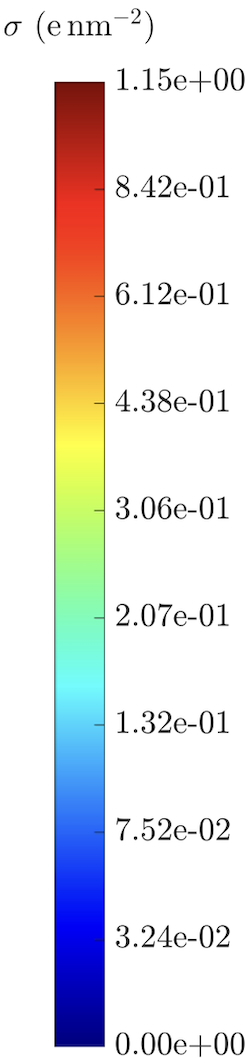}}
\put(-7.9,8){\includegraphics[height=2.1cm]{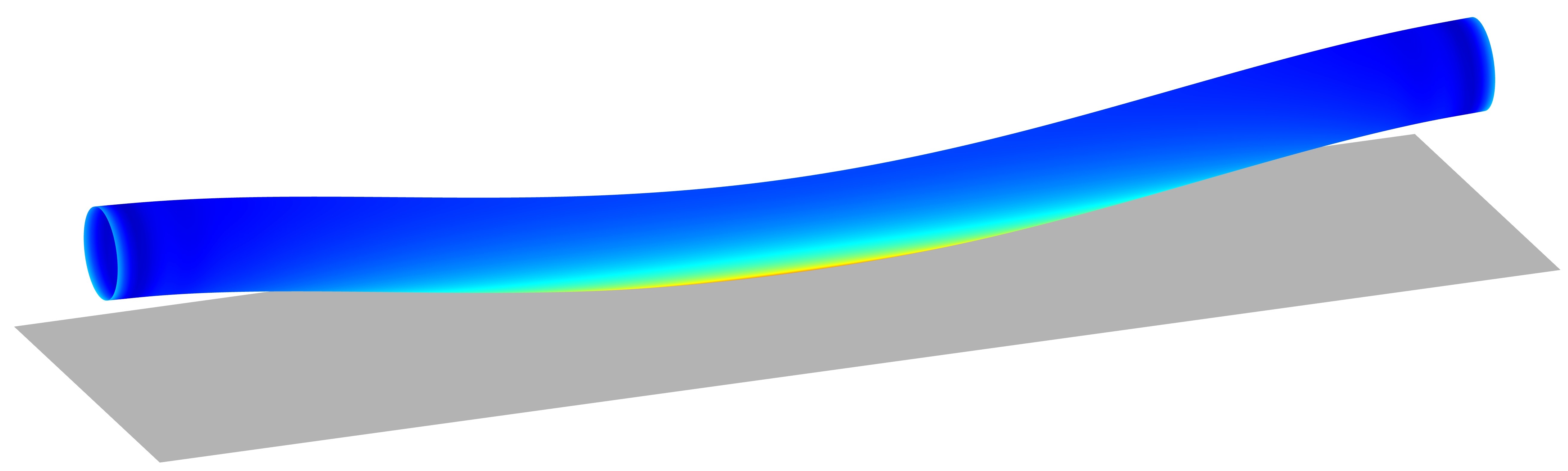}}
\put(-7.9,5.5){\includegraphics[height=2.1cm]{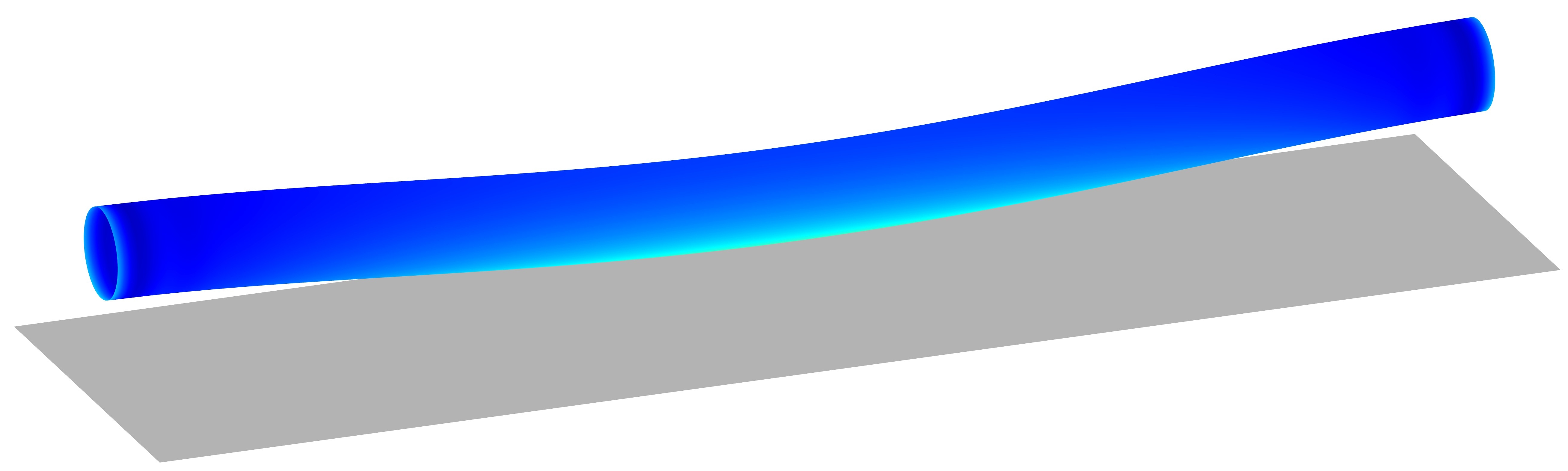}}
\put(-7.9,3){\includegraphics[height=2.1cm]{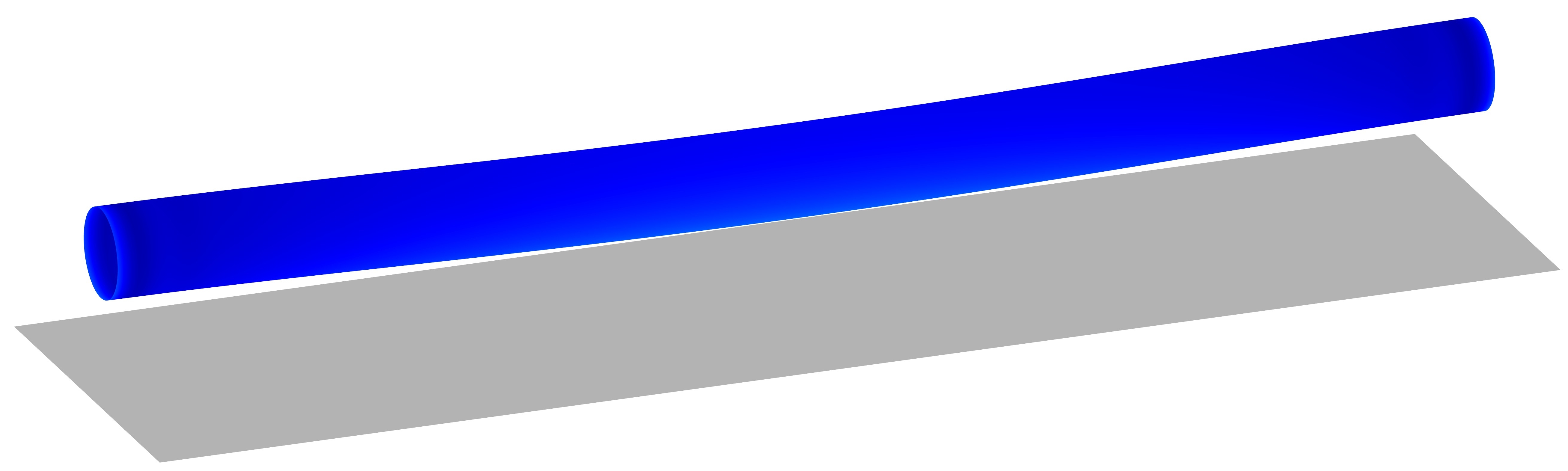}}
\put(-7.9,0.5){\includegraphics[height=2.1cm]{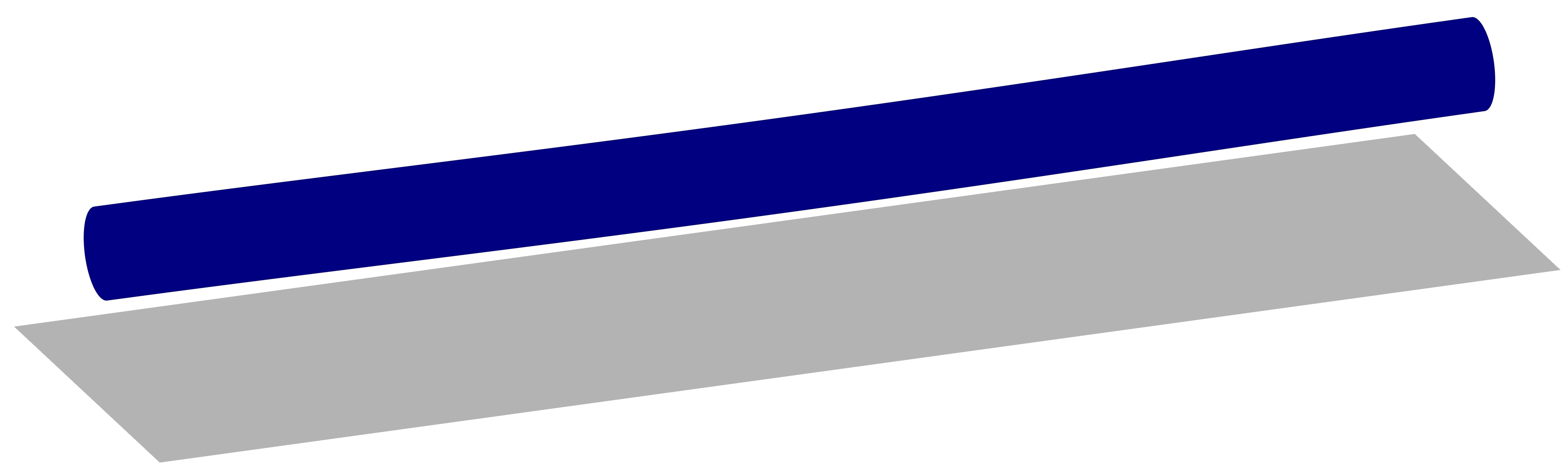}}

\put(-7.2,0){\fontsize{8}{9}\selectfont $0\,\mathrm{V}$}
\put(-7.2,2.5){\fontsize{8}{9}\selectfont $2.6\,\mathrm{V}$}
\put(-7.2,5){\fontsize{8}{9}\selectfont $4\,\mathrm{V}$}
\put(-7.2,7.5){\fontsize{8}{9}\selectfont $4.1\,\mathrm{V}$}

\put(-0.85,8){\includegraphics[height=2.1cm]{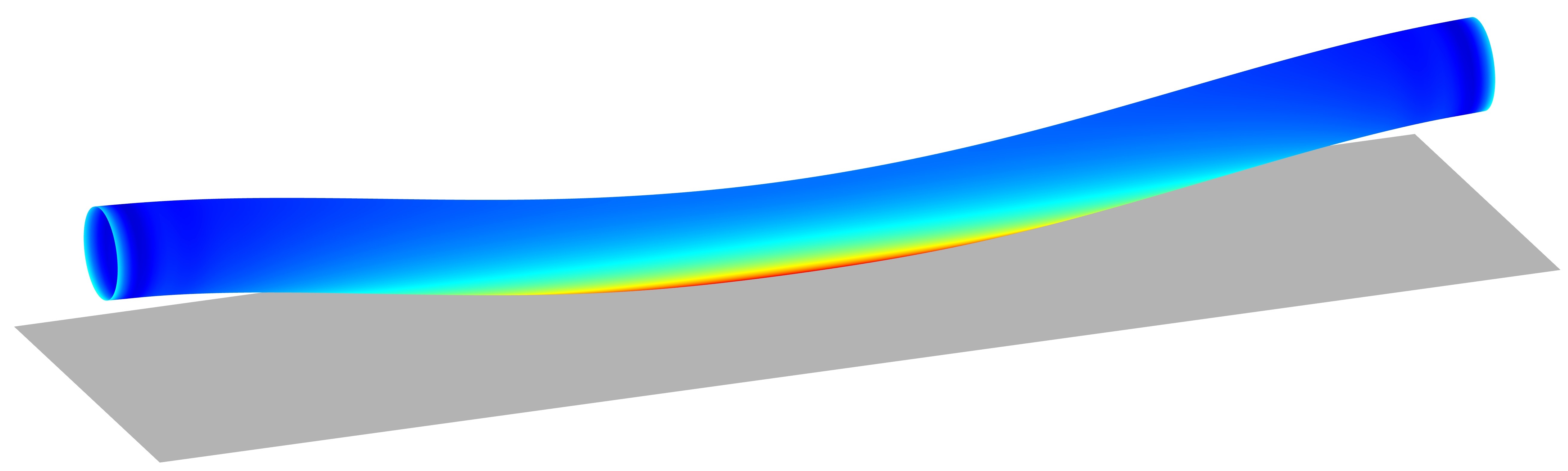}}
\put(-0.85,5.5){\includegraphics[height=2.1cm]{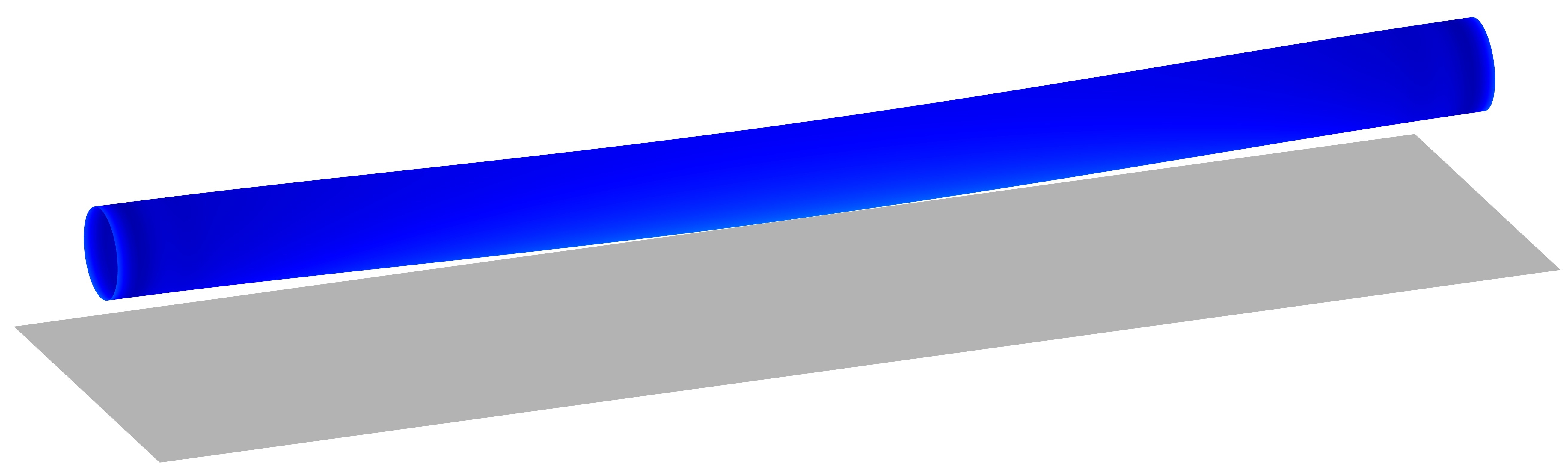}}
\put(-0.85,3){\includegraphics[height=2.1cm]{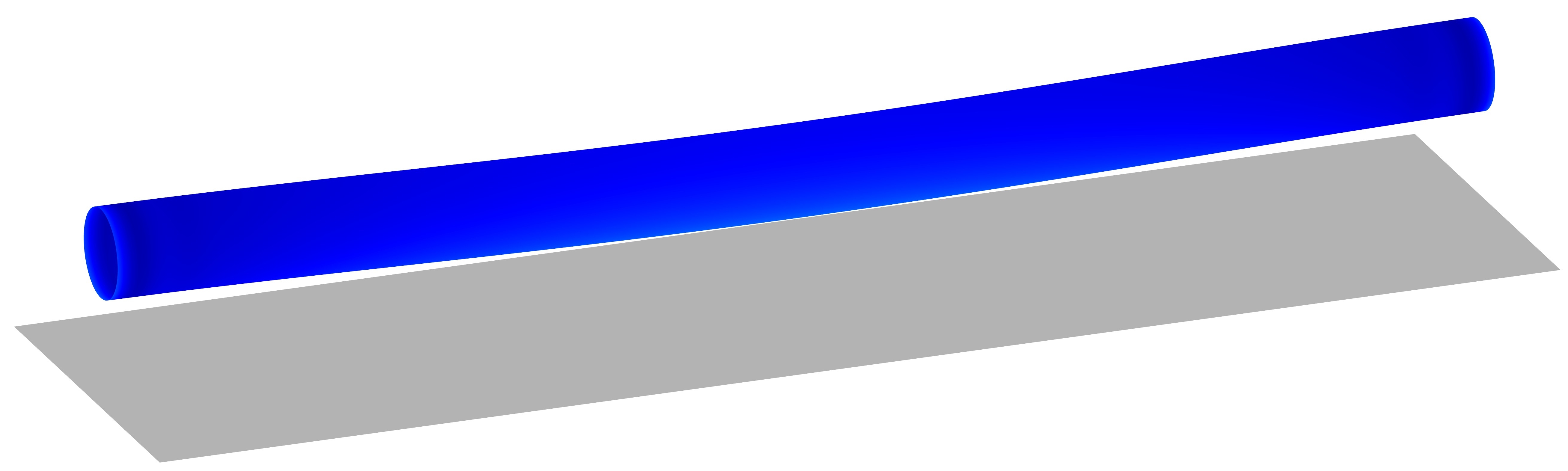}}
\put(-0.85,0.5){\includegraphics[height=2.1cm]{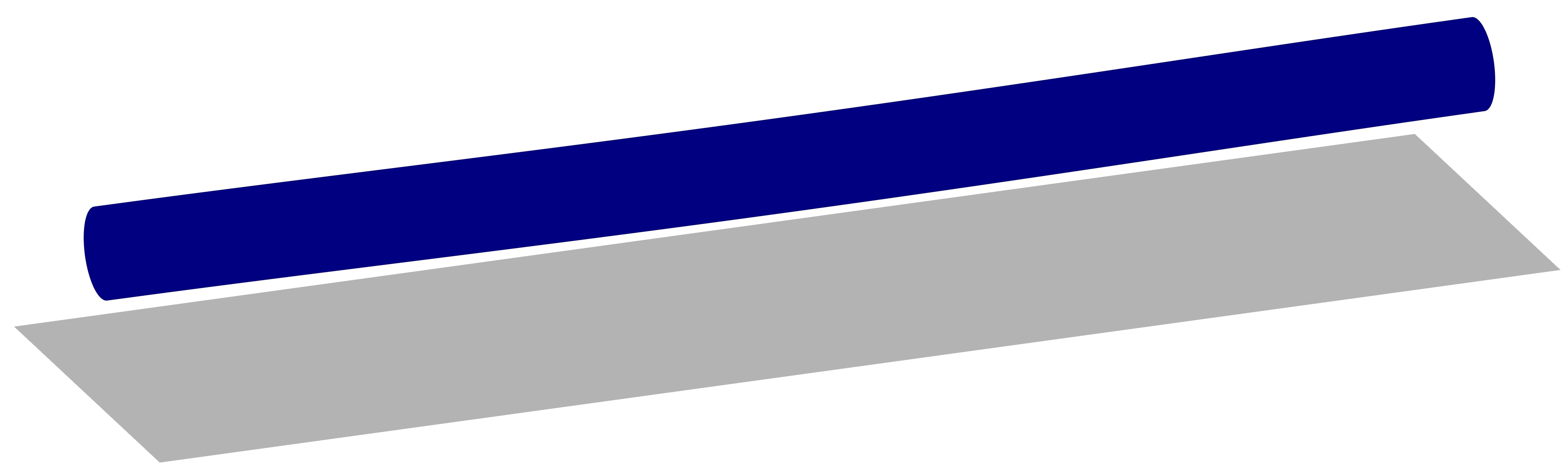}}

\put(0.5,0){\fontsize{8}{9}\selectfont $0\,\mathrm{V}$}
\put(0.5,2.5){\fontsize{8}{9}\selectfont $2.5\,\mathrm{V}$}
\put(0.5,5){\fontsize{8}{9}\selectfont $2.6\,\mathrm{V}$}
\put(0.5,7.5){\fontsize{8}{9}\selectfont $5\,\mathrm{V}$}

\end{picture}
    \caption{CNT switch: Evolution of deformation and surface charge density $\sigma$ of CNT~1 with applied voltage for a fixed--fixed boundary condition at operating gap $g_1$, including vdW interaction with the grounded substrate. Left side: loading from 0\,V to 4.1\,V; right side: unloading from 5\,V to 0\,V.}
\label{CNT_1_evolution_g_1}
\end{center}
\end{figure}

\begin{figure}[H]
\begin{center} \unitlength1cm
\begin{picture}(0,10)

\put(6.179,1.6){\includegraphics[height=7.5cm]{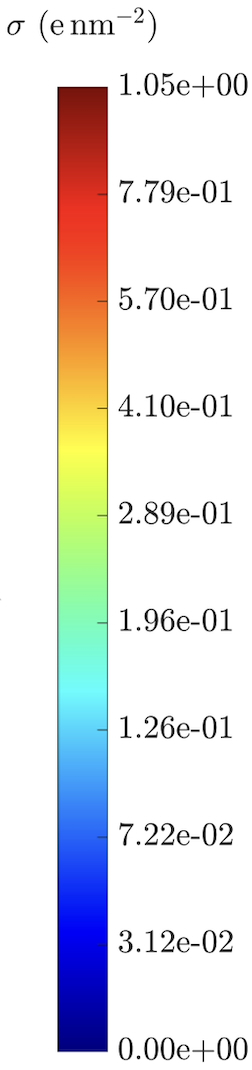}}

\put(-7.9,8){\includegraphics[height=2cm]{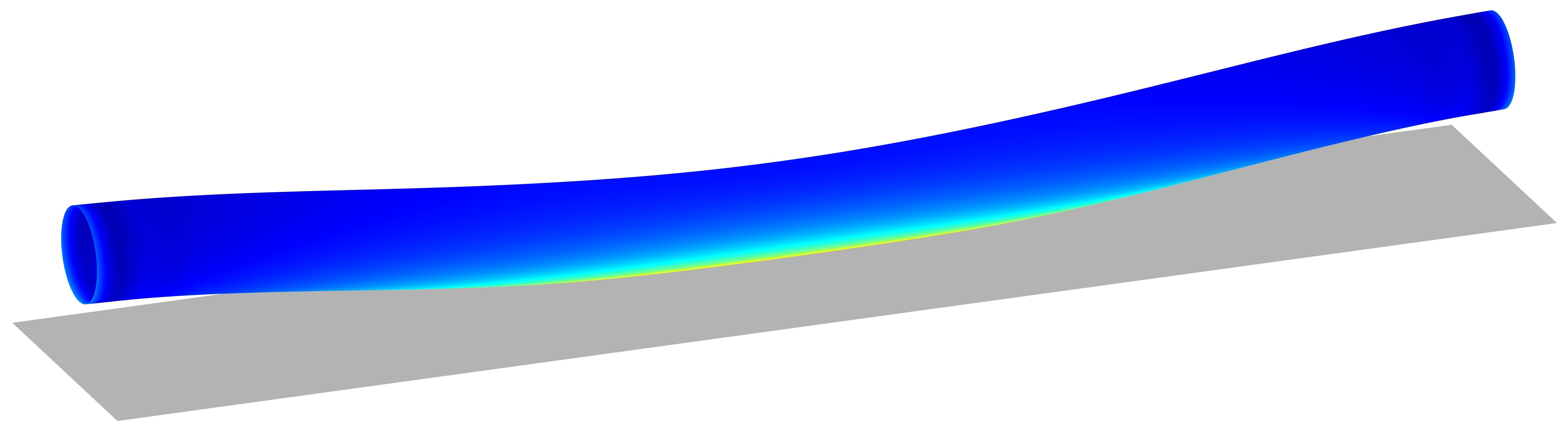}}
\put(-7.9,5.5){\includegraphics[height=2cm]{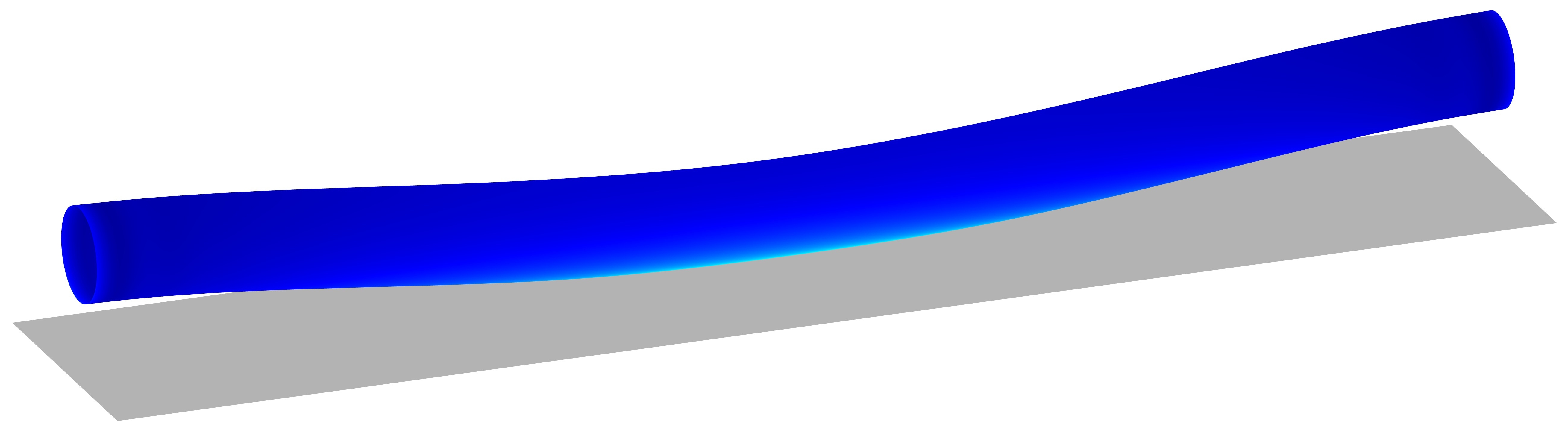}}
\put(-7.9,3){\includegraphics[height=2cm]{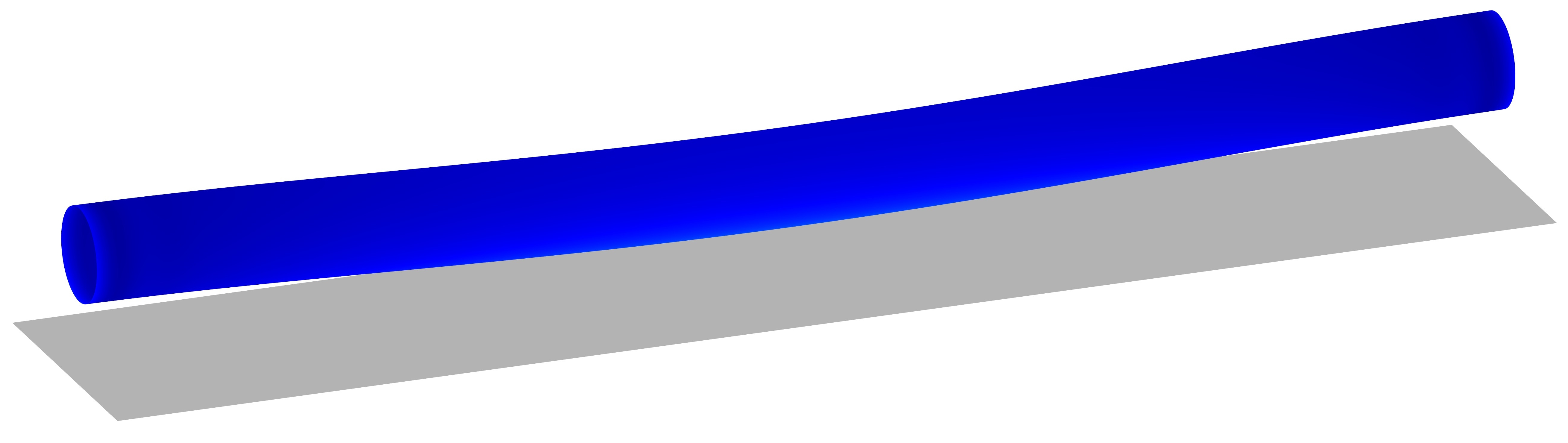}}
\put(-7.9,0.5){\includegraphics[height=2cm]{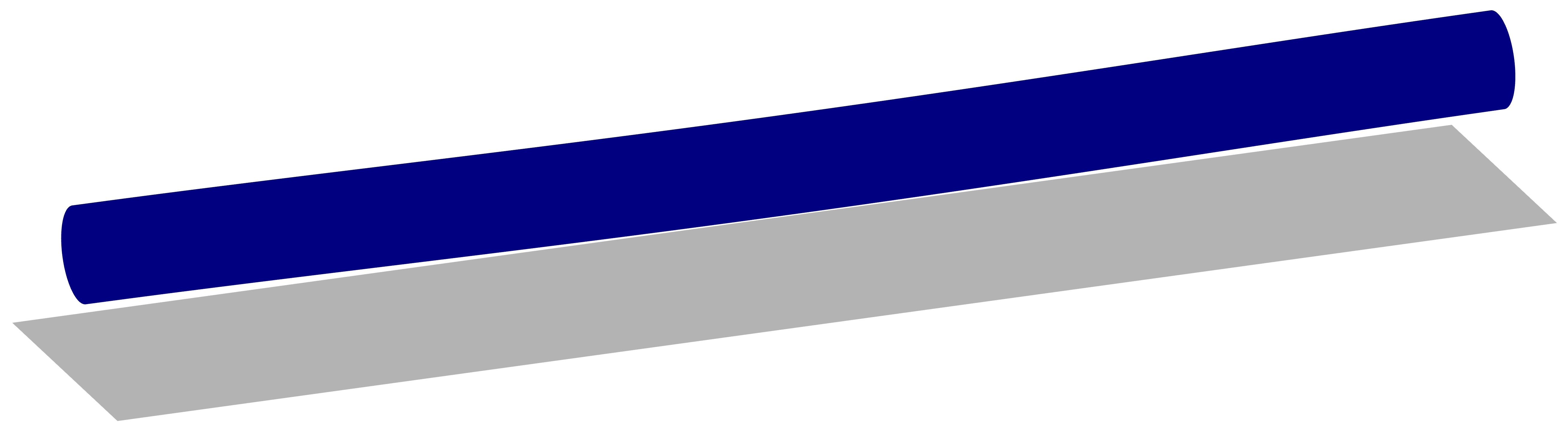}}

\put(-7.2,0){\fontsize{8}{9}\selectfont $0\,\mathrm{V}$}
\put(-7.2,2.5){\fontsize{8}{9}\selectfont $2.23\,\mathrm{V}$}
\put(-7.2,5){\fontsize{8}{9}\selectfont $2.3\,\mathrm{V}$}
\put(-7.2,7.5){\fontsize{8}{9}\selectfont $4\,\mathrm{V}$}

\put(-0.85,8){\includegraphics[height=2cm]{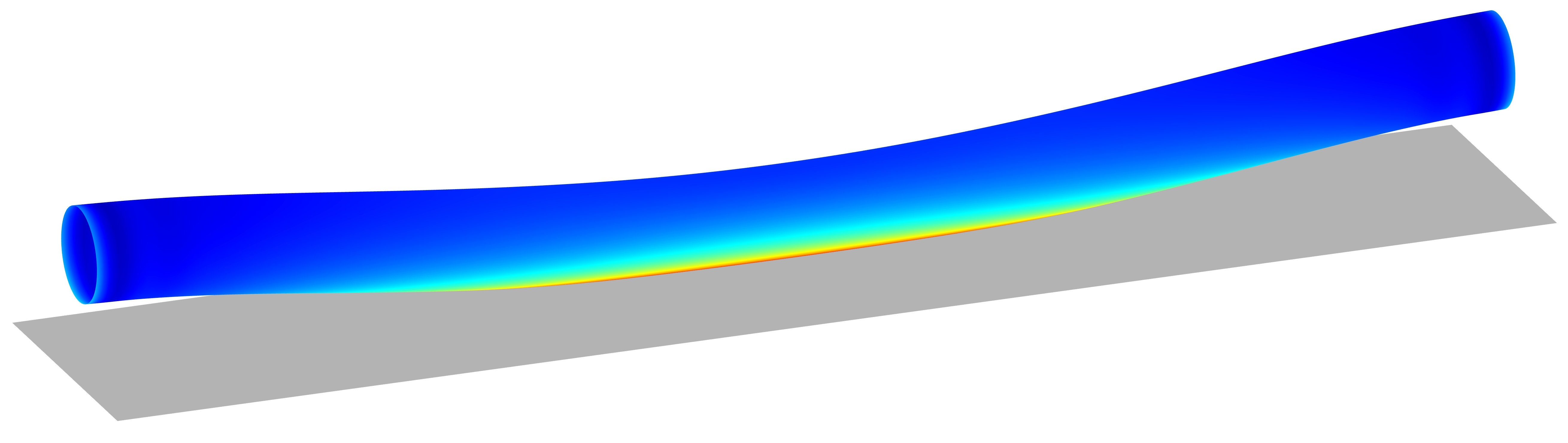}}
\put(-0.85,5.5){\includegraphics[height=2cm]{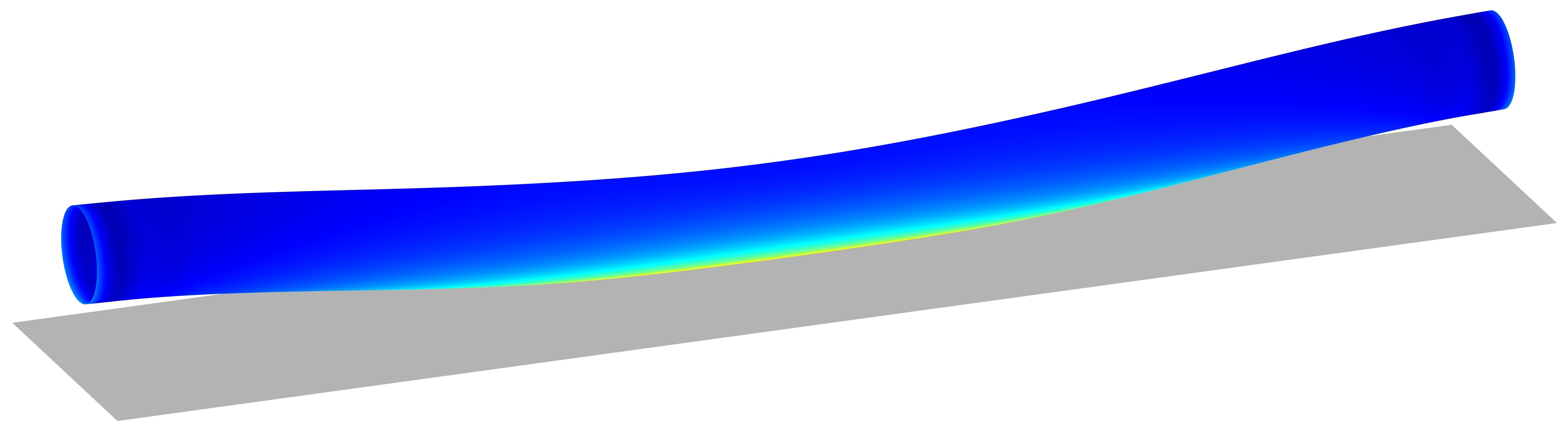}}
\put(-0.85,3){\includegraphics[height=2cm]{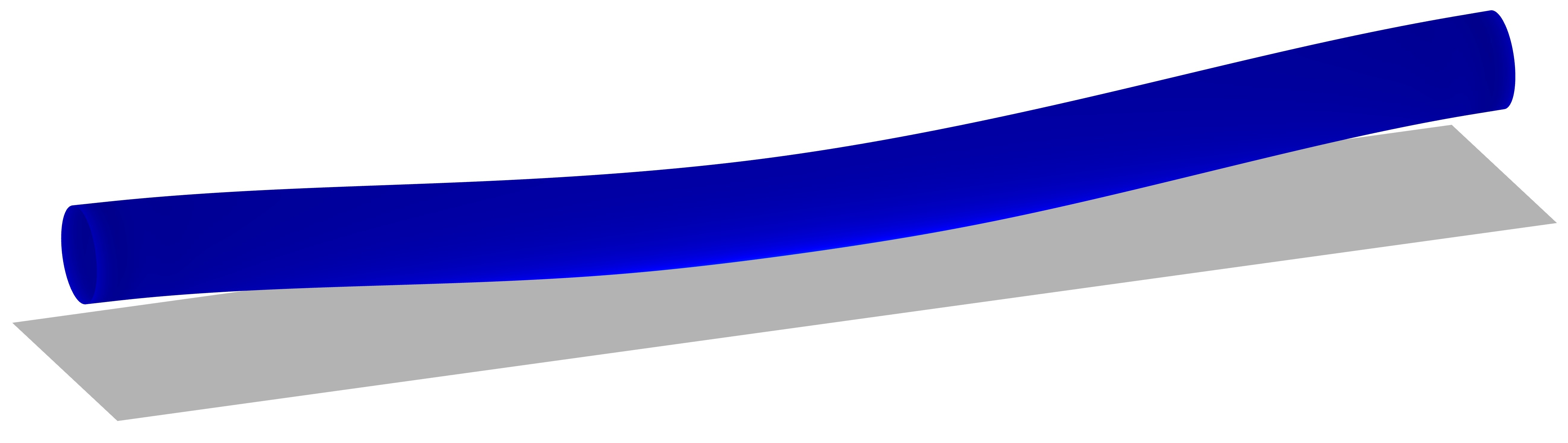}}
\put(-0.85,0.5){\includegraphics[height=2cm]{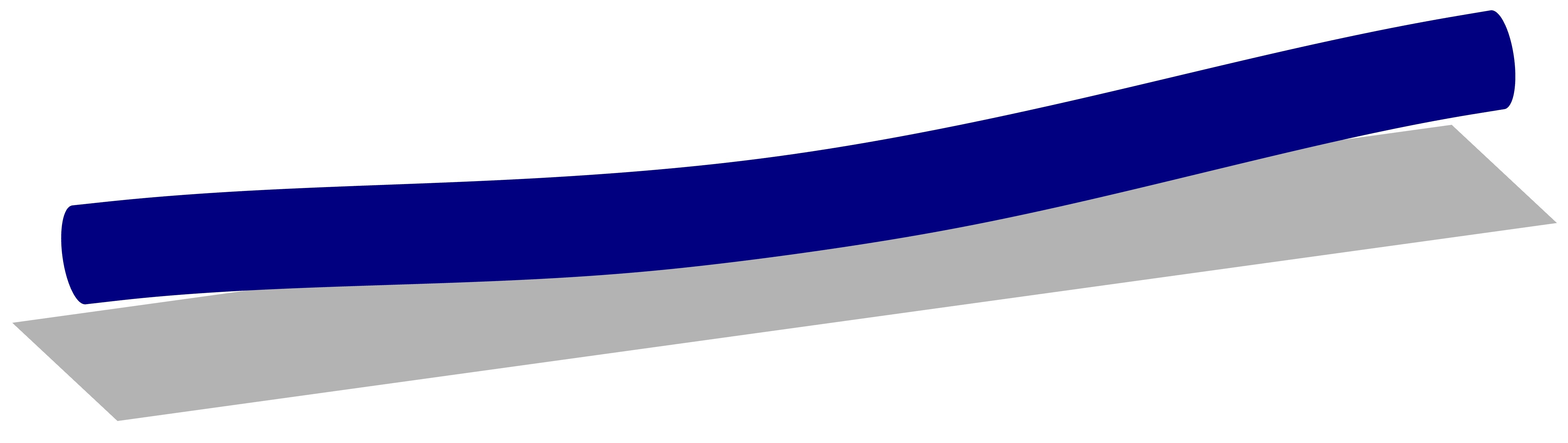}}

\put(0.5,0){\fontsize{8}{9}\selectfont $0\,\mathrm{V}$}
\put(0.5,2.5){\fontsize{8}{9}\selectfont $1\,\mathrm{V}$}
\put(0.5,5){\fontsize{8}{9}\selectfont $4\,\mathrm{V}$}
\put(0.5,7.5){\fontsize{8}{9}\selectfont $5\,\mathrm{V}$}

\end{picture}
    \caption{CNT switch: Evolution of deformation and surface charge density $\sigma$ of CNT~2 with applied voltage for a fixed--fixed boundary condition at operating gap $g_1$, including vdW interaction with the grounded substrate. Left side: loading from 0\,V to 4\,V; right side: unloading from 5\,V to 0\,V.}
\label{CNT_2_evolution_g_1}
\end{center}
\end{figure}

Figures~\ref{CNT_1_evolution_g_1} and \ref{CNT_2_evolution_g_1} further illustrates the electromechanical response of CNT~1 and CNT~2, respectively, at selected voltages during the loading and unloading cycles under fixed--fixed boundary conditions. The corresponding deformation snapshots, together with the accompanying animations (\href{https://doi.org/10.6084/m9.figshare.33972844}{Supplementary Movie 1} and \href{https://doi.org/10.6084/m9.figshare.33972844}{Supplementary Movie 2}), reveal the evolution of the local gap between the CNT and the grounded substrate. The resulting changes in separation strongly influence the interaction forces, particularly the vdW force $F_{\mathrm{vdW}}$, owing to its strong dependence on the local gap. The figures also illustrate the nonuniform redistribution of surface charge during deformation, with an increasing charge concentration in regions approaching the substrate. This behavior is consistent with the increase in capacitance as the electrode separation decreases, leading to greater induced charge at a prescribed voltage.

It should be emphasized that the structural flexibility alone does not fully explain the observed switching behavior. For instance, despite having the same slenderness ratio $\Lambda$ and fixed--fixed boundary conditions, CNT~2 exhibits permanent stiction, as shown in Fig.~\ref{switch operation fixed-fixed}b. Owing to its larger dimensions and interacting surface area, CNT~2 experiences substantially greater electrostatic and vdW forces, reaching approximately twice the magnitudes observed for CNT~1, as illustrated in Fig.~\ref{contact and support forces variation}. The resulting deformation brings a larger portion of the CNT surface into close proximity with the grounded substrate, as evident from Figs.~\ref{CNT_1_evolution_g_1} and \ref{CNT_2_evolution_g_1}. This increased interaction region increases the overall adhesive force, allowing the adhered configuration to remain stable even after the electrostatic loading is removed. The resulting permanent stiction 

is qualitatively similar to that observed in the 1D model when the particle number density $\eta$ is increased, as discussed in Section~\ref{sec. 2}. 

Although the examples considered here are intended primarily to demonstrate the applicability of the proposed numerical framework to representative CNT-switch configurations, they also highlight the fundamental mechanisms governing nanoelectromechanical switching. The results indicate that successful device operation is determined not solely by the pull-in voltage but also by the balance between electrostatic actuation and adhesion during unloading. Consequently, the design of reliable CNT switches requires sufficient electrostatic sensitivity to achieve actuation while maintaining adequate structural restoring force to overcome vdW adhesion and avoid permanent stiction.

\subsubsection{Parameter study}\label{sec. 5.3.3}
\begin{figure}[H]
\begin{center} \unitlength1cm
\begin{picture}(0,5.5)
\put(-7.8,0){\includegraphics[height=5.5cm]{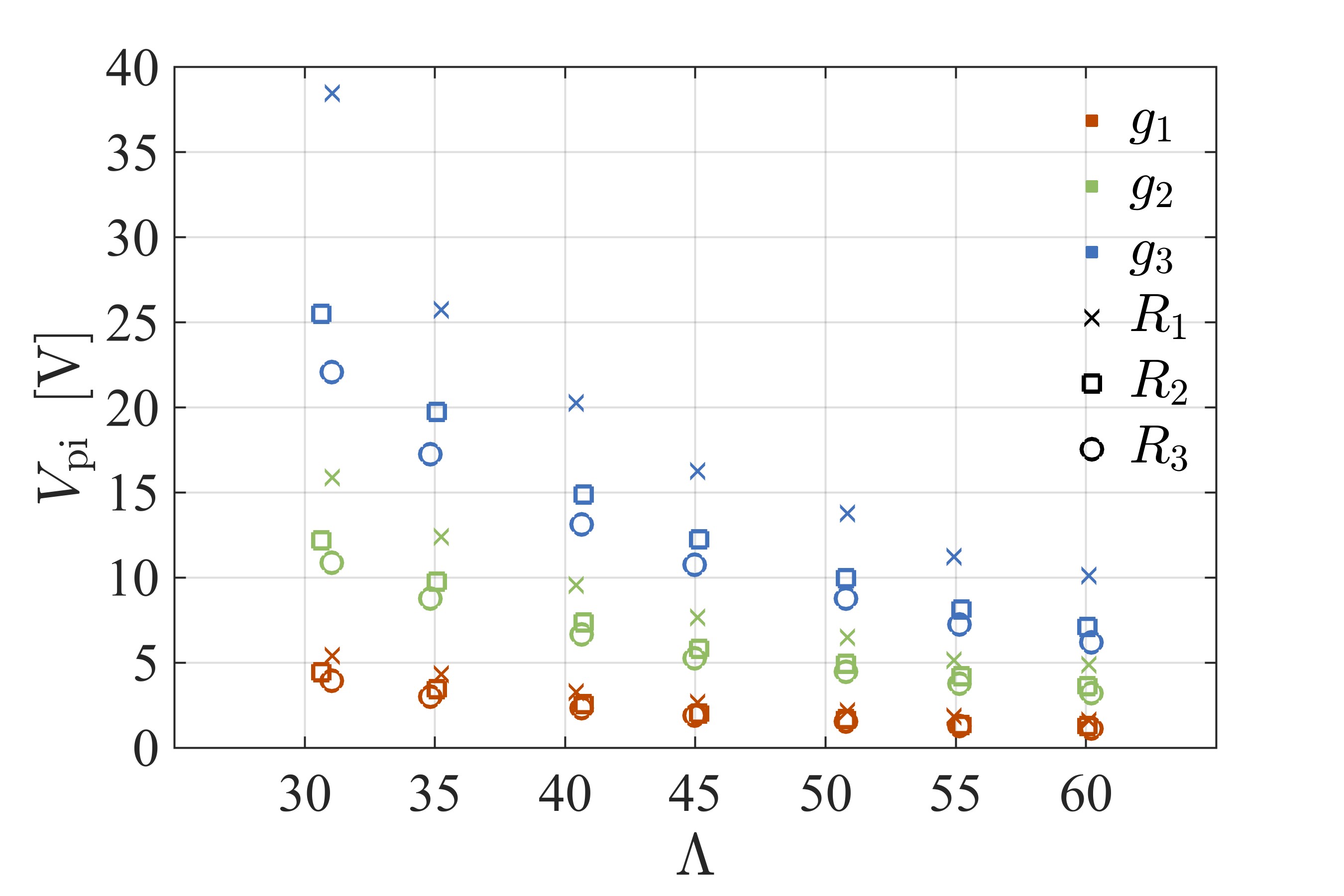}}
\put(0.2,0){\includegraphics[height=5.5cm]{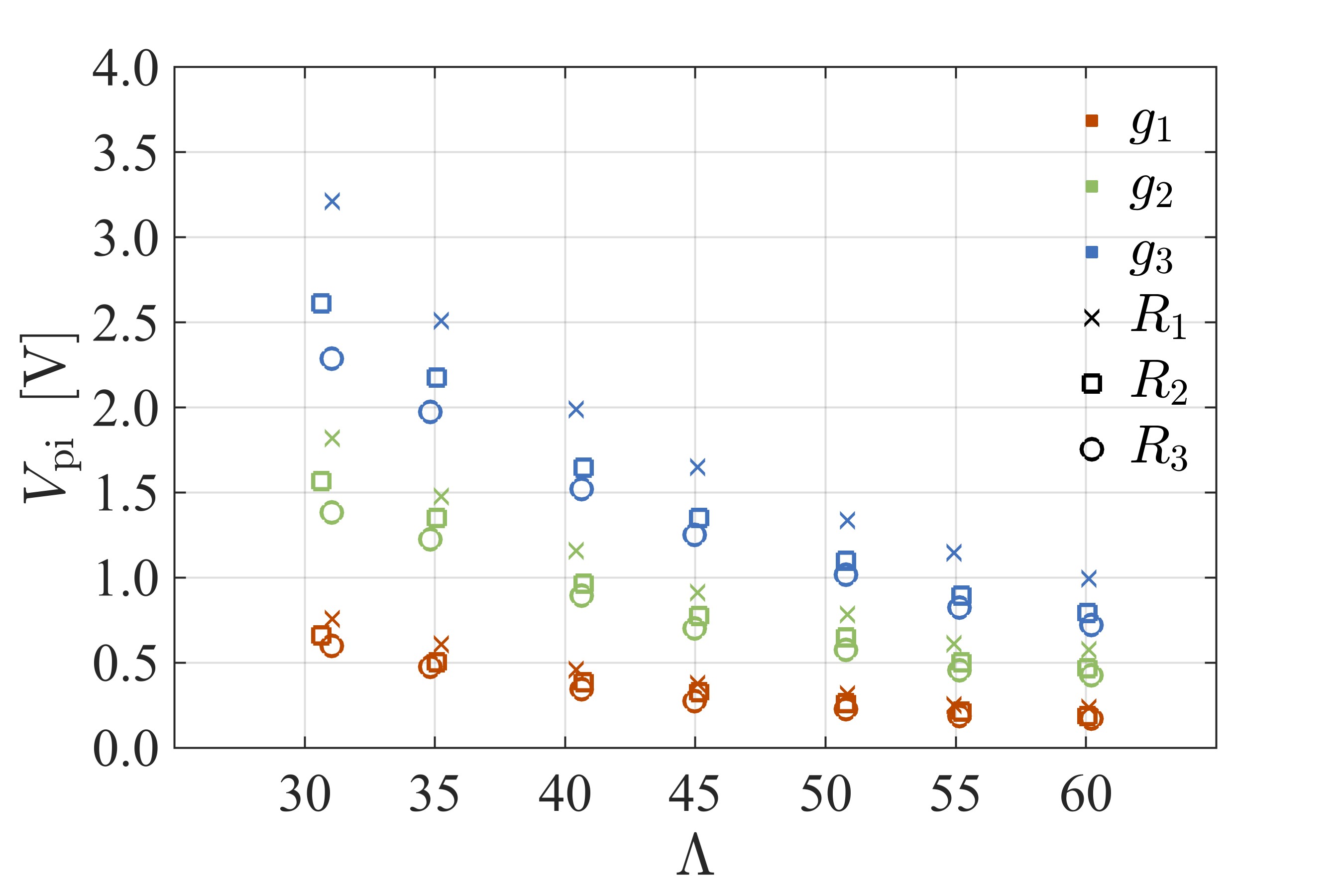}}
\put(-7.7,0){(a)}
\put(0.5,0){(b)}
\end{picture}
\caption{CNT switch: Variation of the pull-in voltage with CNT slenderness ratio $\Lambda$ for different operating gaps under (a) fixed--fixed and (b) fixed--free boundary conditions.} 
\label{parametric study without vdW}
\end{center}
\end{figure}

A parametric study is conducted to investigate the influence of CNT length, operating gap $g$, and boundary conditions on the pull-in voltage $V_{\mathrm{pi}}$ for armchair CNTs with radii $R_1$, $R_2$, and $R_3$, as listed in Table~\ref{tab:CNT_length_slenderness_selected}. The corresponding results are shown in Fig.~\ref{parametric study without vdW}. An increase in the slenderness ratio $\Lambda$ increases the structural compliance of the CNT and consequently reduces $V_{\mathrm{pi}}$. For a fixed slenderness ratio, CNTs with a larger radius also exhibit a lower pull-in voltage, which is attributed to the stronger electrostatic interaction associated with the larger conducting surface and capacitance. CNTs under both fixed--fixed and fixed--free boundary conditions exhibit similar trends in their dependence on the operating gap and slenderness ratio. However, the fixed--free configuration exhibits approximately one order of magnitude lower pull-in voltages owing to its greater structural compliance.

The above results illustrate the influence of geometry, boundary conditions, and electrode spacing on the switching response. The fixed--fixed boundary condition possess greater structural stiffness and therefore generate larger elastic restoring forces during unloading than the corresponding fixed--free boundary condition. Variations in CNT length and radius similarly alter the balance between electrostatic attraction and structural resistance. The electrode gap plays an equally important role. A smaller initial gap increases the electrostatic coupling and reduces the pull-in voltage, enabling low-voltage operation. However, it simultaneously increases the likelihood of contact formation and amplifies the influence of short-range adhesion, for example fixed-free CNTs~1 and 2 stick to the ground plane at zero voltage. Conversely, larger gaps generally reduce the risk of adhesion-induced failure but require higher operating voltages, which may increase the likelihood of irreversible structural damage, potentially resulting from Joule heating-induced thermal degradation. In summary the slenderness ratio $\Lambda$, should not be the sole criteria of how compliant the structures is to the electrostatic loading in voltage applied switch operation. For example for the same switch boundary condition, CNT~1 works and CNT~2 fails due to adhesion, despite almost the same $\Lambda$. Hence, the electrode gap and boundary condition, radius, and length, all directly influence the actuation voltage, hysteresis width, contact stability, and overall device reliability.

\section{Conclusions}\label{sec. 6}
This work presented a electromechanical contact model for investigating the nonlinear switching behavior of electrostatically actuated CNTs in the presence of van der Waals interactions. The novelty of the formulation lies in BE--FE IGA discretization, singular charge density field approximation and its utilisation in the coupled system. A central finding is that an accurate electrostatic description requires separate treatment of the singularity of the boundary-integral kernel and the physical edge singularity of the surface charge density. While the former is effectively handled through the Duffy transformation, the latter must be accounted for in the approximation of the charge field itself. Incorporating the expected edge behavior through a singularly weighted basis, together with Chebyshev quadrature in the longitudinal direction, substantially improves the convergence of the electrostatic solution compared to regular higher-order collocation formulation. The results therefore highlight the importance of treating the charge density as a field with its own approximation requirements rather than relying solely on refinement of the underlying geometric discretization.

The coupled simulations further show that the switching response is governed by the competition between electrostatic attraction, elastic restoring forces, and short-range van der Waals interactions. Variations in CNT geometry, electrode gap, and boundary conditions alter this balance and consequently affect the onset of pull-in and the subsequent post-instability behavior. In particular, the calculations demonstrate that pull-in voltage alone is insufficient to characterize the operational behavior of a CNT switch. The evolution after pull-in, the formation of contact, and the ability of the CNT to detach during unloading are equally important. Depending on the relative strength of elastic recovery and surface adhesion, the system can exhibit either reversible switching with pull-off or adhesion-induced permanent stiction.

Taken together, these observations demonstrate that the electrostatic discretization and the post-contact mechanics are both essential for a reliable continuum description of CNT-based NEMS switches. The proposed formulation provides a unified means of resolving charge redistribution, large structural deformation, electrostatic instability, contact, and surface interactions within the same computational framework, and enables systematic assessment of the geometric and physical parameters controlling switching and vdW stiction. A natural extension of the present work is toward concurrent multiscale formulations, similar in spirit to \citet{Dequesnes2004}, in which atomistic descriptions are introduced in regions of strongly localized deformation while computationally efficient continuum descriptions are retained elsewhere.

\section*{CRediT authorship contribution statement} 
\textbf{Gourav Yadav}: Writing – review and editing, writing – original
draft, formal analysis, validation, investigation, visualization, methodology, conceptualization. \textbf{Roger A. Sauer}:
Writing – review and editing, supervision, methodology, conceptualization. \textbf{Shakti S. Gupta}: Writing – review and editing, supervision, methodology, conceptualization. 

\section*{Declaration of competing interest}
The authors declare no known competing financial or personal interests that could have influenced the work reported in this paper.

\section*{Data availability}
The data supporting the findings of this study are contained within the article. Published molecular dynamics results used for comparison are available from the cited references.

\section*{Acknowledgements}
Gourav Yadav gratefully acknowledges the financial support received from IIT Kanpur, India, and Ruhr University Bochum, Germany, during the course of this research.

\bibliographystyle{unsrtnat}
\bibliography{Interacting_CNT_corrected_v3-2_bold_volume}

@article{Dequesnes2004,
  author       = {Dequesnes, M and Tang, Z and Aluru, NR},
  title        = {Static and dynamic analysis of carbon nanotube-based switches},
  journal      = {J. Eng. Mater. Technol.},
  year         = {2004},
volume = {{\bf  126}},
  number       = {3},
  pages        = {230--237},
  publisher    = {American Society of Mechanical Engineers (ASME)},
}

@article{Keblinski2002,
  author       = {Keblinski, P and Nayak, SK and Zapol, P and Ajayan, PM},
  title        = {Charge Distribution and Stability of Charged Carbon Nanotubes},
  journal      = {Phys. Rev. Lett.},
  year         = {2002},
volume = {{\bf  89}},
  number       = {25},
}

@article{Bianchi2020,
  author       = {Bianchi, G and Radi, E},
  title        = {Analytical estimates of the pull-in voltage for carbon nanotubes considering tip-charge concentration and intermolecular forces},
  journal      = {Meccanica},
  year         = {2020},
volume = {{\bf  55}},
  number       = {1},
  pages        = {193--209},
  publisher    = {Springer},
  month        = jan,
}

@article{Bornassi2017,
  author       = {Bornassi, S and Haddadpour, H},
  title        = {Nonlocal vibration and pull-in instability analysis of electrostatic carbon-nanotube based {NEMS} devices},
  journal      = {Sens. Actuators A Phys.},
  year         = {2017},
volume = {{\bf  266}},
  pages        = {185--196},
  publisher    = {Elsevier B.V.},
  month        = oct,
}

@article{Mokhalingam2024charge,
  author       = {Mokhalingam, A and Dalal, IS and Gupta, SS},
  title        = {Mechanical response of {van der Waals} and charge coupled carbon nanotubes},
  journal      = {Model. Simul. Mater. Sci. Eng.},
  year         = {2024},
volume = {{\bf  32}},
  number       = {3},
  publisher    = {Institute of Physics},
  month        = apr,
}

@article{Khivrich2019,
  author       = {Khivrich, I and Clerk, AA and Ilani, S},
  title        = {Nanomechanical pump–probe measurements of insulating electronic states in a carbon nanotube},
  journal      = {Nat. Nanotechnol.},
  year         = {2019},
volume = {{\bf  14}},
  number       = {2},
  pages        = {161--167},
  publisher    = {Nature Publishing Group},
  month        = feb,
}

@article{Ke2005a,
  author       = {Ke, CH and Pugno, N and Peng, B and Espinosa, HD},
  title        = {Experiments and modeling of carbon nanotube-based {NEMS} devices},
  journal      = {J. Mech. Phys. Solids},
  year         = {2005},
volume = {{\bf  53}},
  number       = {6},
  pages        = {1314--1333},
  month        = jun,
}

@article{Ke2005b,
  author       = {Ke, C and Espinosa, HD and Pugno, N},
  title        = {Numerical analysis of nanotube based {NEMS} devices - Part {II}: Role of finite kinematics, stretching and charge concentrations},
  journal      = {J. Appl. Mech.},
  year         = {2005},
volume = {{\bf  72}},
  number       = {5},
  pages        = {726--731},
  month        = sep,
}

@article{Farokhi2018,
  author       = {Farokhi, H and Païdoussis, MP and Misra, AK},
  title        = {Nonlinear behaviour of cantilevered carbon nanotube resonators based on a new nonlinear electrostatic load model},
  journal      = {J. Sound Vib.},
  year         = {2018},
volume = {{\bf  419}},
  pages        = {604--629},
  publisher    = {Academic Press},
  month        = apr,
}

@article{SeyyedFakhrabadi2014,
  author       = {Fakhrabadi, MMS and Rastgoo, A and Ahmadian, MT},
  title        = {Size-dependent instability of carbon nanotubes under electrostatic actuation using nonlocal elasticity},
  journal      = {Int. J. Mech. Sci.},
  year         = {2014},
volume = {{\bf  80}},
  pages        = {144--152},
  month        = mar,
}

@misc{Li2008,
  author       = {Li, C and Thostenson, ET and Chou, TW},
  title        = {Sensors and actuators based on carbon nanotubes and their composites: A review},
  journal      = {Compos. Sci. Technol.},
  year         = {2008},
volume = {{\bf  68}},
  number       = {6},
  pages        = {1227--1249},
  month        = may,
}

@article{Fakhrabadi2014,
  author       = {Fakhrabadi, MMS and Rastgoo, A and Ahmadian, MT},
  title        = {Non-linear behaviors of carbon nanotubes under electrostatic actuation based on strain gradient theory},
  journal      = {Int. J. Non-Linear Mech.},
  year         = {2014},
volume = {{\bf  67}},
  pages        = {236--244},
  publisher    = {Elsevier Ltd},
}

@article{SeyyedFakhrabadi2015,
  author       = {Fakhrabadi, MMS},
  title        = {Size effects on nanomechanical behaviors of nanoelectronics devices based on consistent couple-stress theory},
  journal      = {Int. J. Mech. Sci.},
  year         = {2015},
volume = {{\bf  92}},
  pages        = {146--153},
  publisher    = {Elsevier Ltd},
}

@article{Loh2012,
  author       = {Loh, OY and Espinosa, HD},
  title        = {Nanoelectromechanical contact switches},
  journal      = {Nat. Nanotechnol.},
  year         = {2012},
volume = {{\bf  7}},
  number       = {5},
  pages        = {283--295},
  publisher    = {Nature Publishing Group},
}

@article{Akita2001,
  author       = {Akita, S and Nakayama, Y and Mizooka, S and Takano, Y and Okawa, T and Miyatake, Y and Yamanaka, S and Tsuji, M and Nosaka, T},
  title        = {Nanotweezers consisting of carbon nanotubes operating in an atomic force microscope},
  journal      = {Appl. Phys. Lett.},
  year         = {2001},
volume = {{\bf  79}},
  number       = {11},
  pages        = {1691--1693},
  month        = sep,
}

@article{kim1999nanotube,
  author       = {Kim, P and Lieber, CM},
  title        = {Nanotube nanotweezers},
  journal      = {Science},
  year         = {1999},
volume = {{\bf  286}},
  number       = {5447},
  pages        = {2148--2150},
  publisher    = {American Association for the Advancement of Science},
}

@article{dequesnes2002calculation,
  author       = {Dequesnes, M and Rotkin, SV and Aluru, NR},
  title        = {Calculation of pull-in voltages for carbon-nanotube-based nanoelectromechanical switches},
  journal      = {Proc. SPIE},
  year         = {2002},
volume = {{\bf  13}},
  number       = {1},
  pages        = {120},
  publisher    = {IOP publishing},
}

@article{girifalco2000carbon,
  author       = {Girifalco, LA and Hodak, M and Lee, RS},
  title        = {Carbon nanotubes, buckyballs, ropes, and a universal graphitic potential},
  journal      = {Phys. Rev. B},
  year         = {2000},
volume = {{\bf  62}},
  number       = {19},
  pages        = {13104},
  publisher    = {APS},
}

@article{rajski2019coupled,
  author       = {Rajski, MP and Harmel, M and Sauer, RA},
  title        = {A coupled isogeometric boundary element and finite element method for electro-mechanical interaction},
  journal      = {PAMM},
  year         = {2019},
volume = {{\bf  19}},
  number       = {1},
  pages        = {e201900457},
  publisher    = {Wiley Online Library},
}

@article{torbati2022coupling,
  author       = {Torbati, M and Mozaffari, K and Liu, L and Sharma, P},
  title        = {Coupling of mechanical deformation and electromagnetic fields in biological cells},
  journal      = {Rev. Mod. Phys.},
  year         = {2022},
volume = {{\bf  94}},
  number       = {2},
  pages        = {025003},
  publisher    = {APS},
}

@article{li2006electrostatic,
  author       = {Li, C and Chou, TW},
  title        = {Electrostatic charge distribution on single-walled carbon nanotubes},
  journal      = {Appl. Phys. Lett.},
  year         = {2006},
volume = {{\bf  89}},
  number       = {6},
  publisher    = {AIP Publishing},
}

@book{thomson1872reprint,
  author       = {Thomson, W},
  title        = {Reprint of papers on electrostatics and magnetism},
  year         = {1872},
  publisher    = {Cambridge University Press},
}

@article{sauer2013computational,
  author       = {Sauer, RA and De Lorenzis, L},
  title        = {A computational contact formulation based on surface potentials},
  journal      = {Comput. Methods Appl. Mech. Eng.},
  year         = {2013},
volume = {{\bf  253}},
  pages        = {369--395},
  publisher    = {Elsevier},
}

@article{Mukherjee2005,
  author       = {Mukherjee, S and Bao, Z and Roman, M and Aubry, N},
  title        = {Nonlinear mechanics of {MEMS} plates with a total {L}agrangian approach},
  journal      = {Comput. Struct.},
  year         = {2005},
volume = {{\bf  83}},
  number       = {10-11 SPEC. ISS.},
  pages        = {758--768},
  month        = apr,
}

@article{Batra2007,
  author       = {Batra, RC and Porfiri, M and Spinello, D},
  title        = {Review of modeling electrostatically actuated microelectromechanical systems},
  journal      = {VTT Symp.},
  year         = {2007},
volume = {{\bf  16}},
  number       = {6},
  month        = dec,
}

@article{Mukherjee2013,
  author       = {Mukherjee, S and Liu, Y},
  title        = {The boundary element method},
  journal      = {Int. J. Comput. Methods},
  year         = {2013},
volume = {{\bf  10}},
  number={6},
  pages={1350037},
}

@misc{Liu2011,
  author       = {Liu, YJ and Mukherjee, S and Nishimura, N and Schanz, M and Ye, W and Sutradhar, A and Pan, E and Dumont, NA and Frangi, A and Saez, A},
  title        = {Recent advances and emerging applications of the boundary element method},
  journal      = {Appl. Mech. Rev.},
  year         = {2011},
volume = {{\bf  64}},
  number       = {3},
}

@misc{Zhang2014,
  author       = {Zhang, WM and Yan, H and Peng, ZK and Meng, G},
  title        = {Electrostatic pull-in instability in {MEMS/NEMS}: A review},
  journal      = {Sens. Actuators A Phys.},
  year         = {2014},
volume = {{\bf  214}},
  pages        = {187--218},
  publisher    = {Elsevier B.V.},
  month        = aug,
}

@article{Das2009,
  author       = {Das, K and Batra, RC},
  title        = {Pull-in and snap-through instabilities in transient deformations of microelectromechanical systems},
  journal      = {J. Micromech. Microeng.},
  year         = {2009},
volume = {{\bf  19}},
  number       = {3},
}

@article{ruehli2003efficient,
  author       = {Ruehli, AE and Brennan, PA},
  title        = {Efficient capacitance calculations for three-dimensional multiconductor systems},
  journal      = {IEEE Trans. Microw. Theory Techn.},
  year         = {2003},
volume = {{\bf  21}},
  number       = {2},
  pages        = {76--82},
  publisher    = {IEEE},
}

@article{tilmans2003mems,
  author       = {Tilmans, HAC and De Raedt, W and Beyne, E},
  title        = {{MEMS} for wireless communications:{From} {RF-MEMS} components to {RF-MEMS-SiP}},
  journal      = {J. Micromech. Microeng.},
  year         = {2003},
volume = {{\bf  13}},
  number       = {4},
  pages        = {S139},
  publisher    = {IOP Publishing},
}

@inproceedings{gupta1997pull,
  author       = {Gupta, RK and Senturia, SD},
  title        = {Pull-in time dynamics as a measure of absolute pressure},
  booktitle    = {Proceedings of the 10th Annual International Workshop on Micro Electro Mechanical Systems ({MEMS} 1997)},
  year         = {1997},
  pages        = {290--294},
  organization = {IEEE},
}

@article{hung2002generating,
  author       = {Hung, ES and Senturia, SD},
  title        = {Generating efficient dynamical models for microelectromechanical systems from a few finite-element simulation runs},
  journal      = {J. Microelectromech. Syst.},
  year         = {2002},
volume = {{\bf  8}},
  number       = {3},
  pages        = {280--289},
  publisher    = {IEEE},
}

@article{gabbay2000computer,
  author       = {Gabbay, LD and Mehner, JE and Senturia, SD},
  title        = {Computer-aided generation of nonlinear reduced-order dynamic macromodels. {I}. Non-stress-stiffened case},
  journal      = {J. Microelectromech. Syst.},
  year         = {2000},
volume = {{\bf  9}},
  number       = {2},
  pages        = {262--269},
  publisher    = {IEEE},
}

@article{elata2006dynamic,
  author       = {Elata, D and Bamberger, H},
  title        = {On the dynamic pull-in of electrostatic actuators with multiple degrees of freedom and multiple voltage sources},
  journal      = {J. Microelectromech. Syst.},
  year         = {2006},
volume = {{\bf  15}},
  number       = {1},
  pages        = {131--140},
  publisher    = {IEEE},
}

@article{duong2017new,
  author       = {Duong, TX and Roohbakhshan, F and Sauer, RA},
  title        = {A new rotation-free isogeometric thin shell formulation and a corresponding continuity constraint for patch boundaries},
  journal      = {Comput. Methods Appl. Mech. Eng.},
  year         = {2017},
volume = {{\bf  316}},
  pages        = {43--83},
  publisher    = {Elsevier},
}

@article{wang2016atomic,
  author       = {Wang, J and Sorescu, DC and Jeon, S and Belianinov, A and Kalinin, SV and Baddorf, AP and Maksymovych, P},
  title        = {Atomic intercalation to measure adhesion of graphene on graphite},
  journal      = {Nat. Commun.},
  year         = {2016},
volume = {{\bf  7}},
  number       = {1},
  pages        = {13263},
  publisher    = {Nature Publishing Group UK London},
}

@article{koren2015adhesion,
  author       = {Koren, E and L{\"o}rtscher, E and Rawlings, C and Knoll, AW and Duerig, U},
  title        = {Adhesion and friction in mesoscopic graphite contacts},
  journal      = {Science},
  year         = {2015},
volume = {{\bf  348}},
  number       = {6235},
  pages        = {679--683},
  publisher    = {American Association for the Advancement of Science},
}

@article{yadav2025investigating,
  author       = {Yadav, G and Mokhalingam, A and Sauer, RA and Gupta, SS},
  title        = {Investigating the sliding behavior of graphene nanoribbons},
  journal      = {Carbon},
  year         = {2025},
  pages        = {121056},
  publisher    = {Elsevier},
}

@book{israelachvili2011intermolecular,
  author       = {Israelachvili, JN},
  title        = {Intermolecular and surface forces},
  year         = {2011},
  publisher    = {Academic press},
  edition      = {3rd},
}

@phdthesis{sauer2006,
  author       = {Sauer, RA},
  title        = {An atomic interaction based continuum model for computational multiscale contact mechanics},
  year         = {2006},
  school       = {University of California, Berkeley},
  address      = {Berkeley, CA, USA},
}

@article{ouakad2022snap,
  author       = {Ouakad, HM and {\.Z}ur, KK},
  title        = {On the snap-through buckling analysis of electrostatic shallow arch micro-actuator via meshless {Galerkin} decomposition technique},
  journal      = {Eng. Anal. Bound. Elem.},
  year         = {2022},
volume = {{\bf  134}},
  pages        = {388--397},
  publisher    = {Elsevier},
}

@article{judy2001microelectromechanical,
  author       = {Judy, JW},
  title        = {Microelectromechanical systems ({MEMS}): Fabrication, design and applications},
  journal      = {Smart Mater. Struct.},
  year         = {2001},
volume = {{\bf  10}},
  number       = {6},
  pages        = {1115},
  publisher    = {IOP Publishing},
}

@article{varadan2000microsensors,
  author       = {Varadan, VK and Varadan, VV},
  title        = {Microsensors, microelectromechanical systems ({MEMS}), and electronics for smart structures and systems},
  journal      = {VTT Symp.},
  year         = {2000},
volume = {{\bf  9}},
  number       = {6},
  pages        = {953},
  publisher    = {IOP Publishing},
}

@article{nathanson1967resonant,
  author       = {Nathanson, HC and Newell, WE and Wickstrom, RA and Davis, JR},
  title        = {The resonant gate transistor},
  journal      = {IEEE Trans. Electron Devices},
  year         = {1967},
volume = {{\bf  14}},
  number       = {3},
  pages        = {117--133},
  publisher    = {IEEE},
}

@book{pelesko2002modeling,
  author       = {Pelesko, JA and Bernstein, DH},
  title        = {Modeling {MEMS} and {NEMS}},
  year         = {2002},
  publisher    = {CRC press},
}

@article{krylov2008pull,
  author       = {Krylov, S and Ilic, BR and Schreiber, D and Seretensky, S and Craighead, H},
  title        = {The pull-in behavior of electrostatically actuated bistable microstructures},
  journal      = {J. Micromech. Microeng.},
  year         = {2008},
volume = {{\bf  18}},
  number       = {5},
  pages        = {055026},
  publisher    = {IOP Publishing},
}

@article{nayfeh2007dynamic,
  author       = {Nayfeh, AH and Younis, MI and Abdel-Rahman, EM},
  title        = {Dynamic pull-in phenomenon in {MEMS} resonators},
  journal      = {Nonlinear Dyn.},
  year         = {2007},
volume = {{\bf  48}},
  number       = {1},
  pages        = {153--163},
  publisher    = {Springer},
}

@article{dutta2023monolithic,
  author       = {Dutta, S and Jog, CS},
  title        = {A monolithic finite element-based strategy for solving fluid structure interaction problems coupled with electrostatics},
  journal      = {Comput. Fluids},
  year         = {2023},
volume = {{\bf  264}},
  pages        = {105966},
  publisher    = {Elsevier},
}

@article{dutta2024monolithic,
  author       = {Dutta, S and Jog, CS},
  title        = {Monolithic finite element modeling of compressible fluid-structure-electrostatics interactions in {MEMS} devices},
  journal      = {Int. J. Numer. Methods Fluids},
  year         = {2024},
volume = {{\bf  96}},
  number       = {12},
  pages        = {2006--2050},
  publisher    = {Wiley Online Library},
}

@article{mokhalingam2024continuum,
  author       = {Mokhalingam, A and Gupta, SS and Sauer, RA},
  title        = {Continuum contact model for friction between graphene sheets that accounts for surface anisotropy and curvature},
  journal      = {Phys. Rev. B},
  year         = {2024},
  volume       = {{\bf 109}},
  number       = {3},
  pages        = {035435},
  publisher    = {APS},
}

@article{Brenner1990,
  author       = {Brenner, DW},
  title        = {Empirical potential for hydrocarbons for use in simulating the chemical vapor deposition of diamond films},
  journal      = {Phys. Rev. B},
  year         = {1990},
  volume       = {{\bf 42}},
  number       = {15},
  pages        = {9458},
  publisher    = {APS},
}

@book{jackson2012classical,
  author       = {Jackson, JD},
  title        = {Classical electrodynamics},
  year         = {2012},
  publisher    = {John Wiley \& Sons},
}

@book{hayt2006engineering,
  author       = {Hayt, WH and Buck, JA and others},
  title        = {Engineering electromagnetics},
  year         = {2006},
  publisher    = {New York},
}

@article{senturia2002computer,
  author       = {Senturia, SD and Harris, RM and Johnson, BP and Kim, S and Nabors, K and Shulman, MA and White, JK},
  title        = {A computer-aided design system for microelectromechanical systems ({MEMCAD})},
  journal      = {J. Microelectromech. Syst.},
  year         = {2002},
volume = {{\bf  1}},
  number       = {1},
  pages        = {3--13},
  publisher    = {IEEE},
}

@article{vu20123,
  author       = {Vu, DK and Steinmann, P},
  title        = {On {3-D} coupled {BEM}--{FEM} simulation of nonlinear electro-elastostatics},
  journal      = {Comput. Methods Appl. Mech. Eng.},
  year         = {2012},
volume = {{\bf  201}},
  pages        = {82--90},
  publisher    = {Elsevier},
}

@article{pamunuwa2022theory,
  author       = {Pamunuwa, D and Worsey, E and Reynolds, JD and Seward, D and Chong, HMH and Rana, S},
  title        = {Theory, design, and characterization of nanoelectromechanical relays for stiction-based non-volatile memory},
  journal      = {J. Microelectromech. Syst.},
  year         = {2022},
volume = {{\bf  31}},
  number       = {2},
  pages        = {283--291},
  publisher    = {IEEE},
}

@article{batra2022analysis,
  author       = {Batra, RC and Sircar, A},
  title        = {Analysis of stiction in nanoelectromechanical systems using molecular dynamics simulations and continuum theory},
  journal      = {J. Elast.},
  year         = {2022},
volume = {{\bf  151}},
  number       = {1},
  pages        = {143--157},
  publisher    = {Springer},
}

@article{wagner2013switch,
  author       = {Wagner, TJW and Vella, D},
  title        = {Switch on, switch off: {Stiction} in nanoelectromechanical switches},
  journal      = {Proc. SPIE},
  year         = {2013},
volume = {{\bf  24}},
  number       = {27},
  pages        = {275501},
  publisher    = {IOP Publishing},
}

@article{duffy1982quadrature,
  author       = {Duffy, MG},
  title        = {Quadrature over a pyramid or cube of integrands with a singularity at a vertex},
  journal      = {SIAM J. Numer. Anal.},
  year         = {1982},
volume = {{\bf  19}},
  number       = {6},
  pages        = {1260--1262},
  publisher    = {SIAM},
}

@article{botha2013family,
  author       = {Botha, MM},
  title        = {A family of augmented {Duffy} transformations for near-singularity cancellation quadrature},
  journal      = {IEEE Trans. Antennas Propag.},
  year         = {2013},
volume = {{\bf  61}},
  number       = {6},
  pages        = {3123--3134},
  publisher    = {IEEE},
}

@article{mousavi2010generalized,
  author       = {Mousavi, SE and Sukumar, N},
  title        = {Generalized {Duffy} transformation for integrating vertex singularities},
  journal      = {Comput. Mech.},
  year         = {2010},
volume = {{\bf  45}},
  number       = {2},
  pages        = {127--140},
  publisher    = {Springer},
}

@article{harmel2023new,
  author       = {Harmel, M and Sauer, RA},
  title        = {New hybrid quadrature schemes for weakly singular kernels applied to isogeometric boundary elements for {3D} {S}tokes flow},
  journal      = {Eng. Anal. Bound. Elem.},
  year         = {2023},
volume = {{\bf  153}},
  pages        = {172--200},
  publisher    = {Elsevier},
}

@article{hughes2005isogeometric,
  author       = {Hughes, TJR and Cottrell, JA and Bazilevs, Y},
  title        = {Isogeometric analysis: {CAD}, finite elements, {NURBS}, exact geometry and mesh refinement},
  journal      = {Comput. Methods Appl. Mech. Eng.},
  year         = {2005},
volume = {{\bf  194}},
  number       = {39-41},
  pages        = {4135--4195},
  publisher    = {Elsevier},
}

@book{liu2009fast,
  author       = {Liu, Y},
  title        = {Fast multipole boundary element method: theory and applications in engineering},
  year         = {2009},
  publisher    = {Cambridge university press},
}

@book{brebbia1978boundary,
  author       = {Brebbia, CA},
  title        = {The Boundary Element Method for Engineers},
  year         = {1978},
  publisher    = {Pentech Press},
  address      = {London},
}

@article{sirtori1979general,
  author       = {Sirtori, S},
  title        = {General stress analysis method by means of integral equations and boundary elements},
  journal      = {Meccanica},
  year         = {1979},
volume = {{\bf  14}},
  number       = {4},
  pages        = {210--218},
  publisher    = {Springer},
}

@book{beer2020isogeometric,
  author       = {Beer, G and Marussig, B and Duenser, C},
  title        = {The isogeometric boundary element method},
  year         = {2020},
  publisher    = {Springer},
}

@article{jackson2000charge,
  author       = {Jackson, JD},
  title        = {Charge density on thin straight wire, revisited},
  journal      = {Am. J. Phys.},
  year         = {2000},
volume = {{\bf  68}},
  number       = {9},
  pages        = {789--799},
}

@article{simmons1963generalized,
  author       = {Simmons, JG},
  title        = {Generalized formula for the electric tunnel effect between similar electrodes separated by a thin insulating film},
  journal      = {J. Appl. Phys.},
  year         = {1963},
volume = {{\bf  34}},
  number       = {6},
  pages        = {1793--1803},
  publisher    = {American Institute of Physics},
}

@article{akkerman2007electron,
  author       = {Akkerman, HB and Naber, RCG and Jongbloed, B and van Hal, PA and Blom, PWM and de Leeuw, DM and de Boer, B},
  title        = {Electron tunneling through alkanedithiol self-assembled monolayers in large-area molecular junctions},
  journal      = {Proc. Natl. Acad. Sci. U.S.A.},
  year         = {2007},
volume = {{\bf  104}},
  number       = {27},
  pages        = {11161--11166},
  publisher    = {National Academy of Sciences},
}

@article{niroui2015tunneling,
  author       = {Niroui, F and Wang, AI and Sletten, EM and Song, Y and Kong, J and Yablonovitch, E and Swager, TM and Lang, JH and Bulovic, V},
  title        = {Tunneling nanoelectromechanical switches based on compressible molecular thin films},
  journal      = {ACS Nano},
  year         = {2015},
volume = {{\bf  9}},
  number       = {8},
  pages        = {7886--7894},
  publisher    = {ACS Publications},
}

@inproceedings{lee20093,
  author       = {Lee, JO and Kim, MW and Ko, SD and Kang, HO and Bae, WH and Kang, MH and Kim, KN and Yoo, DE and Yoon, JB},
  title        = {3-terminal nanoelectromechanical switching device in insulating liquid media for low voltage operation and reliability improvement},
  booktitle    = {2009 IEEE International Electron Devices Meeting (IEDM)},
  year         = {2009},
  pages        = {1--4},
  organization = {IEEE},
}

@article{rueckes2000carbon,
  author       = {Rueckes, T and Kim, K and Joselevich, E and Tseng, GY and Cheung, CL and Lieber, CM},
  title        = {Carbon nanotube-based non-volatile random access memory for molecular computing},
  journal      = {Science},
  year         = {2000},
volume = {{\bf  289}},
  number       = {5476},
  pages        = {94--97},
  publisher    = {American Association for the Advancement of Science},
}

@article{sun2014low,
  author       = {Sun, J and Wang, W and Muruganathan, M and Mizuta, H},
  title        = {Low pull-in voltage graphene electromechanical switch fabricated with a polymer sacrificial spacer},
  journal      = {Appl. Phys. Lett.},
  year         = {2014},
volume = {{\bf  105}},
  number       = {3},
  publisher    = {AIP Publishing},
}

@article{kim2013ultra,
  author       = {Kim, MW and Song, YH and Yang, HH and Yoon, JB},
  title        = {An ultra-low voltage {MEMS} switch using stiction-recovery actuation},
  journal      = {J. Micromech. Microeng.},
  year         = {2013},
volume = {{\bf  23}},
  number       = {4},
  pages        = {045022},
  publisher    = {IOP Publishing},
}

@article{rana2020nanoelectromechanical,
  author       = {Rana, S and Mouro, J and Bleiker, SJ and Reynolds, JD and Chong, HMH and Niklaus, F and Pamunuwa, D},
  title        = {Nanoelectromechanical relay without pull-in instability for high-temperature non-volatile memory},
  journal      = {Nat. Commun.},
  year         = {2020},
volume = {{\bf  11}},
  number       = {1},
  pages        = {1181},
  publisher    = {Nature Publishing Group UK London},
}

@article{ding2012cmos,
  author       = {Ding, L and Zhang, Z and Liang, S and Pei, T and Wang, S and Li, Y and Zhou, W and Liu, J and Peng, LM},
  title        = {{CMOS}-based carbon nanotube pass-transistor logic integrated circuits},
  journal      = {Nat. Commun.},
  year         = {2012},
volume = {{\bf  3}},
  number       = {1},
  pages        = {677},
  publisher    = {Nature Publishing Group UK London},
}

@article{auricchio2010isogeometric,
  author       = {Auricchio, F and Da Veiga, LB and Hughes, TJR and Reali, A and Sangalli, G},
  title        = {Isogeometric collocation methods},
  journal      = {Math. Models Methods Appl. Sci.},
  year         = {2010},
volume = {{\bf  20}},
  number       = {11},
  pages        = {2075--2107},
  publisher    = {World Scientific},
}

@article{ong2005three,
  author       = {Ong, ET and Lim, KM},
  title        = {Three-dimensional singular boundary elements for corner and edge singularities in potential problems},
  journal      = {Eng. Anal. Bound. Elem.},
  year         = {2005},
volume = {{\bf  29}},
  number       = {2},
  pages        = {175--189},
  publisher    = {Elsevier},
}

@article{lesnic1994treatment,
  author       = {Lesnic, D and Elliott, L and Ingham, DB},
  title        = {Treatment of singularities in exterior fluid domains with corners using the boundary element method},
  journal      = {Comput. Fluids},
  year         = {1994},
volume = {{\bf  23}},
  number       = {6},
  pages        = {817--827},
  publisher    = {Elsevier},
}

@article{martinez1984use,
  author       = {Martinez, J and Dominguez, J},
  title        = {On the use of quarter-point boundary elements for stress intensity factor computations},
  journal      = {Int. J. Numer. Methods Eng.},
  year         = {1984},
volume = {{\bf  20}},
  number       = {10},
  pages        = {1941--1950},
  publisher    = {Wiley Online Library},
}

@article{jia1989three,
  author       = {Jia, ZH and Shippy, DJ and Rizzo, FJ},
  title        = {Three-dimensional crack analysis using singular boundary elements},
  journal      = {Int. J. Numer. Methods Eng.},
  year         = {1989},
volume = {{\bf  28}},
  number       = {10},
  pages        = {2257--2273},
  publisher    = {Wiley Online Library},
}

@article{yadav2026survey,
  title={A survey of interlayer interaction models for graphene and other {2D} materials},
  author={Yadav, G and Gupta, SS and Sauer, RA},
  journal={Adv. Mater. Interfaces},
  pages={e70553},
  year={2026},
volume = {{\bf  13}},
number = {13},
  publisher={Wiley Online Library}
}

@article{ong2005accurate,
  title={An accurate singular boundary element for two-dimensional problems in potential theory with corner singularities},
  author={Teo OE and Lee, KH and Lim, KM},
  journal={Int. J. Comput. Methods Eng. Sci. Mech.},
  volume={{\bf 6}},
  number={4},
  pages={251--260},
  year={2005},
  publisher={Taylor \& Francis}
}

@article{il2017memristive,
  title={Memristive switching mechanism of vertically aligned carbon nanotubes},
  author={Il'ina, MV and Il'in, OI and Blinov, YF and Smirnov, VA and Kolomiytsev, AS and Fedotov, AA and Konoplev, BG and Ageev, OA},
  journal={Carbon},
  volume={{\bf 123}},
  pages={514--524},
  year={2017},
  publisher={Elsevier}
}

@article{ya2016strain,
  title={Strain relaxation and resonance of carbon nanotube forests under electrostatic loading},
  author={$\text{Ya'akobovitz}$, A and Bedewy, M and Rao, A and Hart, AJ},
  journal={{\bf Carbon}},
  volume={96},
  pages={250--258},
  year={2016},
  publisher={Elsevier}
}

@article{sani2012using,
  title={Using bent carbon nanotubes for the fabrication of electromechanical switches},
  author={Sani, A and Darbari, S and Abdi, Y and Arzi, E},
  journal={{ \bf Carbon}},
  volume={50},
  number={10},
  pages={3635--3640},
  year={2012},
  publisher={Elsevier}
}

@article{li2012vertically,
  title={Vertically aligned carbon nanotube field-effect transistors},
  author={Li, J and Zhao, C and Wang, Q and Zhang, Q and Wang, Z and Zhang, XX and Abutaha, AI and Alshareef, HN},
  journal={Carbon},
  volume={{\bf 50}},
  number={12},
  pages={4628--4632},
  year={2012},
  publisher={Elsevier}
}

@article{griffiths1996charge,
  title={Charge density on a conducting needle},
  author={Griffiths, DJ and Li, Y},
  journal={Am. J. Phys.},
  volume={{\bf 64}},
  number={6},
  pages={706--714},
  year={1996},
  publisher={AIP Publishing}
}

@article{ciftja2018coulomb,
  title={Coulomb potential and energy of a uniformly charged cylindrical shell},
  author={Ciftja, O and Batle, J},
  journal={J. Electrost.},
  volume={{\bf 96}},
  pages={45--48},
  year={2018},
  publisher={Elsevier}
}

@article{sauer2017theoretical,
  title={On the theoretical foundations of thin solid and liquid shells},
  author={Sauer, RA and Duong, TX},
  journal={Math. Mech. Solids},
  volume={{\bf 22}},
  number={3},
  pages={343--371},
  year={2017},
  publisher={SAGE Publications, Sage UK: London, England}
}

@article{sauer2014computational,
  title={A computational formulation for constrained solid and liquid membranes considering isogeometric finite elements},
  author={Sauer, RA and Duong, TX and Corbett, CJ},
  journal={Comput. Methods Appl. Mech. Eng.},
  volume={{ \bf 271}},
  pages={48--68},
  year={2014},
  publisher={Elsevier}
}

@article{GHAFFARI201837,
title = {A new shell formulation for graphene structures based on existing ab-initio data},
author = {Ghaffari, R and Duong, TX and Sauer, RA},
journal = {Int. J. Solids Struct.},
volume = {{\bf 135}},
pages = {37-60},
year = {2018},
issn = {0020-7683}
}

\end{document}